\documentclass[12pt]{article}
\usepackage{geometry}
\usepackage{amsmath}
\usepackage{amssymb}
\usepackage{amsfonts}
\usepackage{amsthm}
\usepackage{amscd}
\usepackage{bbm}
\usepackage{mathrsfs}
\usepackage{bm}

\usepackage{graphicx}
\usepackage{color}
\usepackage{float}
\usepackage{indentfirst} 
\usepackage{fancyhdr}
\usepackage[numbers,sort&compress]{natbib}
\usepackage{hyperref}
\usepackage{caption}
\usepackage{subcaption}
\usepackage{tikz}
\usetikzlibrary{arrows.meta, decorations.markings}
\tikzset{>=Stealth}
\theoremstyle{plain}
\newtheorem{theorem}{Theorem}[section]
\newtheorem{lemma}[theorem]{Lemma}
\newtheorem{proposition}[theorem]{Proposition}
\theoremstyle{definition}

\theoremstyle{remark}

\begin{document}
	\date{}

\title{Temporally modulated nonlinear waves of the generalized massive Thirring model: A complete classification and global reconstruction}

\author{Xiyang Xie$^1$\thanks{Xiyang Xie and Si Li contributed equally to this work},  Si Li$^1$\footnotemark[1], Lei Liu$^2$\thanks{Corresponding
		author. E-mail:
		liueli@126.com}
	\\
	\\{\em 1.Department of Mathematics and Physics, and}\\
	{\em Hebei Key Laboratory of Physics and Energy Technology, North}\\
	{\em China Electric Power University, Baoding 071003, China} \\ 
	{\em 2. College of Mathematics and Statistics, and}\\
    {\em Key Laboratory of Nonlinear Analysis and its Applications, Ministry of Education,}\\
    {\em Chongqing University, Chongqing 401331, China}	}

\maketitle 		
	
	\begin{abstract}
		This paper studies  the initial-value problem of the generalized massive
		Thirring model with self-phase modulation,  in the class
		of fields sharing a common spatial phase factor, with given initial complex amplitudes on the entire real line.
		Using the conserved total intensity and Hamiltonian, we reduce the system to a scalar second-order initial-value problem for the intensity difference. 
		By classifying the roots of the polynomial energy curve,  we construct a variety of nonlinear wave
		solutions, including elliptic-function and
		sinusoidal solutions, plane waves, anharmonic periodic waves, and time-localized exponential and algebraic dark solitons.
		This global reconstruction extends across turning points and isolated
		amplitude zeros, yielding the unique global solution of the system even
		when one field component vanishes initially. The numerical simulations have shown 
		excellent agreement between the analytical and numerical solutions.  We show that  time-localized exponential dark solitons exist if and only if the plane wave exhibits zero-wavenumber-gain modulational instability. We also establish a necessary and sufficient condition for the existence of  time-localized algebraic dark
		solitons at the instability threshold.
	\end{abstract}
	\vspace{3mm}
	
	\newcommand\keywords[1]{\textbf{Keywords}: #1}
	
	
	\newpage
	
	\section{Introduction}
	\label{sec:introduction}
	Nonlinear waves have long been a hot research topic in nonlinear optics,
	Bose--Einstein condensates, plasma physics, and fluid dynamics~\cite{AblowitzSegur1981,ZakharovOstrovsky2009,zakharov2009it,Dudley2014,Kamchatnov}. 
	Lots of the earlier studies focused on spatially localized solutions whose amplitudes
	decay at infinity, such as bright solitons~\cite{AblowitzSegur1981}. In recent years, however,
	nondecaying solutions supported by nonzero or periodic backgrounds have
	attracted increasing attention~\cite{Biondini2017,KedzioraEtAl2014,ChenPelinovsky2018mKdV,ChenPelinovskyWhite2020}. Compared with spatially decaying solutions,
	these waves often exhibit considerably richer and more complex dynamics
	because their evolution is strongly influenced by the background, phase
	coherence, and modulational instability (MI)~\cite{Dudley2014}. Representative examples include dark
	solitons, breathers, rogue waves, and periodic elliptic waves~\cite{Dudley2014,ChenPelinovskyWhite2020,ChenPelinovsky2018mKdV,PrinariEtAl2006}.
	Although these nonlinear waves are studied primarily within 
	integrable nonlinear models, they provide important insights into nonlinear interactions in complex chaotic wave fields~\cite{Dudley2014}.

	Additionally, the diversity of nonlinear phenomena can be further enhanced by coherent
	coupling in multicomponent systems~\cite{SunEtAl2021,liu2023rw}. Incoherent coupling
	acts mainly through the component intensities. Coherent coupling involves
	the complex amplitudes and their relative phases, thereby enabling energy exchange between the components. Consequently,
	coherently coupled systems may exhibit some more interesting dynamics such as MI, ultra-high
	peak rogue waves, and time-localized solitons~\cite{SunEtAl2021,LiuSunMalomedKevrekidis2023,liu2023rw,PanEtAl2023}. These
	features are particularly relevant to counterpropagating waves near the Bragg
	resonance of a periodic Kerr medium~\cite{PanEtAl2023}. 
	
	Motivated by these, in this paper, we study the generalized massive Thirring model (MTM) with self-phase modulation,
	which combines linear coherent coupling with cross- and self-phase modulation~\cite{Thirring1958,KaupNewell1977,Hesketh2015,AcevesWabnitz1989,DeRossiContiTrillo1998}. 
	In normalized laboratory coordinates, the system takes the form
	\begin{subequations}
		\label{eq:lab-system}
		\begin{align}
			\mathrm{i}Q_{1,t}+\mathrm{i}Q_{1,x}
			&+Q_2+\bigl(|Q_2|^2+\gamma|Q_1|^2\bigr)Q_1=0,\\
			\mathrm{i}Q_{2,t}-\mathrm{i}Q_{2,x}
			&+Q_1+\bigl(|Q_1|^2+\gamma|Q_2|^2\bigr)Q_2=0,
		\end{align}
	\end{subequations}
	where $Q_1(x,t)$ and $Q_2(x,t)$ are complex-valued fields,
	and the subscripts $x$ and $t$ denote the partial derivatives with respect to the normalized
	spatial and temporal coordinates.
	The real parameter $\gamma$ measures the strength of
	self-phase modulation relative to cross-phase modulation.  	
	System~\eqref{eq:lab-system} describes the
	interaction of counterpropagating waves near the Bragg
	resonance of a periodic Kerr medium.  
	When $\gamma=0$, System~\eqref{eq:lab-system} recovers the
	classical integrable MTM, which originates in relativistic field
	theory~\cite{Thirring1958,KaupNewell1977}, whereas $\gamma=1/2$ gives the conventional
	coupled-mode model for Kerr fiber Bragg
	gratings~\cite{DeRossiContiTrillo1998,DegasperisWabnitzAceves2015}.
	
	When $\gamma=0$, the soliton solutions of the classical integrable MTM have been constructed by the Coleman correspondence
	between the MTM and sine-Gordon models, together with the
	inverse scattering transform of the latter~\cite{Orfanidis1976}.
	The quasi-periodic solutions have been obtained in terms
	of Riemann theta functions~\cite{Date1978}.
	More recently,  a tau-function formulation has been developed, and bright solitons, dark solitons and breathers
	have been derived through the bilinear method~\cite{ChenFeng2023}.
	An algebraic double-soliton solution was obtained by
	coalescing the velocities of two algebraic solitons~\cite{HanHePelinovsky2024}. The
	spectral stability of standing periodic waves was analyzed  in detail~\cite{CuiPelinovsky2025}.
	The time-localized exponential dark solitons have been shown to arise from zero-wavenumber-gain MI~\cite{LiuSunMalomedKevrekidis2023}.
	When $\gamma=1/2$, exact periodic wave solutions were constructed for the
	Kerr-nonlinear fiber Bragg-grating model using elliptic functions~\cite{ChowEtAl2008}.
	Via a dynamical-systems approach,  explicit parametric representations of bounded
	stationary-wave solutions have been derived~\cite{FuLi2017}.

	Motivated by time-localized solitons in the integrable case, we consider 
    the initial value problem for System~\eqref{eq:lab-system} with 
	\begin{equation}
		\label{eq:pde-initial-data}
		Q_j(x,0)=r_{j0}\mathrm e^{\mathrm i(ax+\Phi_{j0})},
		\qquad
		r_{j0}\geq0,\quad \Phi_{j0}\in\mathbb R,
		\qquad j=1,2
	\end{equation}
	where $a\in\mathbb R$ is a fixed spatial wavenumber.
	If $r_{10}r_{20}\neq0$, $\Phi_{10}=\Phi_{20}$ and
	\begin{equation*}
	\label{planewavecondition}
	a
	=
	\frac{1}{2}\left[
	\frac{r_{20}}{r_{10}}
	-\frac{r_{10}}{r_{20}}
	+(1-\gamma)(r_{20}^2-r_{10}^2)
	\right],
	\end{equation*}
	the initial condition~\eqref{eq:pde-initial-data} gives a plane-wave solution of System~\eqref{eq:lab-system}. In other cases, 
	such initial conditions can give rise to different dynamical phenomena that, to our knowledge, have not been studied before.
	Excluding the trivial case $Q_1(x,0)=Q_2(x,0)=0$, we allow at most one of the amplitudes $r_{j0}$ to vanish.
	
	Since System~\eqref{eq:lab-system} is semilinear symmetric hyperbolic with locally Lipschitz nonlinearities, 
	uniqueness of bounded classical solutions follows from a weighted energy estimate and Grönwall's inequality. 
	It is shown that for the initial condition~\eqref{eq:pde-initial-data}, we can obtain the temporal dynamics of solutions
	for System~\eqref{eq:lab-system} in the form
	\begin{equation}
		\label{eq:carrier-ansatz}
		Q_j(x,t)=q_j(t)\mathrm e^{\mathrm iax},
		\qquad j=1,2,
	\end{equation}
	where $q_j(t)$ is a complex function, which is independent of $x$.
	
	The paper aims to determine the evolution dynamics
	arising from initial data and give a complete classification of solutions for
	all possible cases.
	To recover the full complex-field solutions, we need to determine
	continuation through turning points and reconstruct the
	phases consistently with the initial data.
	Even when one component vanishes initially in~\eqref{eq:pde-initial-data}, 
	different types of dynamics can occur.
	
	The paper is organized as follows:
	In Sec.~\ref{sec:carrier-hamiltonian}, we will rewrite the initial value problem~\eqref{eq:pde-initial-data}  of System~\eqref{eq:lab-system}
	as a reduced ordinary differential equation (ODE)  system, establish its conserved quantities, and formulate
	the scalar initial-value problem. The nondegenerate elliptic regime is considered in 
	Sec.~\ref{sec:real-admissibility}. The global Weierstrass representation of the scalar
	solution and the corresponding global complex fields under the
	regularity assumptions are reconstructed. 
	Scalar dynamics in the quadratic and multiple-root regimes, and various explicit complex-field solutions are analyzed in 
	Sec.~\ref{sec:degenerate-dynamics}.
	Reconstruction through zeros of the complex fields is extended in 
	Sec.~\ref{sec:boundary-contacts}. Section~\ref{sec:zwg-temporal-localization} establishes a connection between zero-wavenumber-gain MI and time-localized soliton solutions.
    Section~\ref{sec:conclusions} will present our conclusions.

	\section{Conserved quantities and scalar intensity difference equation}
	\label{sec:carrier-hamiltonian}
	In this section, we will derive the reduced system from
	Eq.~\eqref{eq:lab-system}, establish its Hamiltonian
	structure, and reduce its dynamics to a scalar
	initial-value problem for the intensity difference.
	
	\subsection{Reduced ODE system and conserved quantities}
	\label{subsec:carrier-reduction}
	\label{subsec:hamiltonian-u1}
	
	Substituting Eq.~\eqref{eq:carrier-ansatz} into
	Eq.~\eqref{eq:lab-system}, we obtain the following reduced complex ODE system
	\begin{subequations}
		\label{eq:carrier-ode}
		\begin{align}
			q_{1,t}
			&=-\mathrm{i}a q_1+\mathrm{i}q_2
			+\mathrm{i}\bigl(|q_2|^2+\gamma |q_1|^2\bigr)q_1,\\
			q_{2,t}
			&=\mathrm{i}a q_2+\mathrm{i}q_1
			+\mathrm{i}\bigl(|q_1|^2+\gamma |q_2|^2\bigr)q_2.
		\end{align}
	\end{subequations}
	Initial Data~\eqref{eq:pde-initial-data} correspond to
	\begin{equation}
		\label{eq:initial-complex-data}
		q_j(0)=r_{j0}\mathrm e^{\mathrm i\Phi_{j0}},
		\qquad
		r_{j0}\geq0,\quad \Phi_{j0}\in\mathbb R,
		\qquad j=1,2.
	\end{equation}
     We exclude the trivial solution by assuming $r_{10}^2+r_{20}^2>0$.
     If $r_{j0}=0$, the value of $\Phi_{j0}$ is arbitrary and has no
     effect on the solution.
      
	Treating $q_j$ and $\overline{q_j}$ as independent variables, we write
	System~\eqref{eq:carrier-ode} in the complex Hamiltonian form as
	\begin{equation*}
		\label{eq:complex-hamilton-equations}
		\mathrm{i}q_{j,t}
		=\frac{\partial\mathcal{H}}{\partial\overline{q_j}},
		\qquad j=1,2,
	\end{equation*}
	with
	\begin{equation*}
		\label{eq:full-hamiltonian}
		\begin{aligned}
			\mathcal{H}={}&
			a\bigl(|q_1|^2-|q_2|^2\bigr)
			-\bigl(\overline{q_1}q_2+\overline{q_2}q_1\bigr)
			-|q_1|^2|q_2|^2-\frac{\gamma}{2}
			\bigl(|q_1|^4+|q_2|^4\bigr).
		\end{aligned}
	\end{equation*}
	In particular, $\mathcal H$ is conserved and $\mathcal H$ is invariant
	under the common phase rotation
	\begin{equation*}
		\label{eq:u1-action}
		(q_1,q_2)\longmapsto
		\bigl(
		\mathrm{e}^{\mathrm{i}\chi}q_1,
		\mathrm{e}^{\mathrm{i}\chi}q_2
		\bigr),
		\qquad \chi\in\mathbb{R}.
	\end{equation*}
	Direct differentiation shows that the total intensity
	\begin{equation}
		\label{eq:total-intensity}
		I=|q_1|^2+|q_2|^2
	\end{equation}
	is conserved. The right-hand side of Eq.~\eqref{eq:carrier-ode} is polynomial
	in the real and imaginary parts of $q_1$ and $q_2$, so the
	initial-value problem has a unique local real-analytic solution.
	Conservation of $I$ gives $|q_j(t)|\le\sqrt{I}$ for $j=1,2$,
	so this solution extends to all $t\in\mathbb R$.
	
	The reduced system~\eqref{eq:carrier-ode} is Liouville
	integrable for arbitrary $a,\gamma\in\mathbb R$.
	Indeed, it is a Hamiltonian system with two degrees of
	freedom and admits two conserved quantities $I$ and
	$\mathcal H$ in involution, i.e.,
	\[
	\{I,\mathcal H\}=0,
	\]
	where $\{\cdot,\cdot\}$ is the Poisson bracket. To verify their functional independence, we consider
	\[
	\Delta=
	\begin{vmatrix}
		\displaystyle\frac{\partial I}{\partial\overline q_1}
		&
		\displaystyle\frac{\partial I}{\partial\overline q_2}
		\\[3mm]
		\displaystyle\frac{\partial\mathcal H}
		{\partial\overline q_1}
		&
		\displaystyle\frac{\partial\mathcal H}
		{\partial\overline q_2}
	\end{vmatrix}.
	\]
	A direct calculation gives
	\[
	\Delta=q_2^2-q_1^2-
	\bigl[2a+(1-\gamma)(|q_1|^2-|q_2|^2)\bigr]q_1q_2.
	\]
   In particular, $\Delta\neq0$ whenever exactly one of the two components vanishes.
    Since $\Delta$ is a nonzero polynomial in the real and
     imaginary parts of $q_1$ and $q_2$, the two first
    integrals are functionally independent on an open dense
     subset of $\mathbb C^2$.
		
	In this paper, instead of the Hamiltonian $\mathcal{H}$,
	we use the conserved quantity
	\begin{equation}
		\label{eq:HtoC-invariant}
		C:=-\frac12\mathcal H-\frac{1+\gamma}{8}I^2.
	\end{equation}
	
    \subsection{Scalar intensity difference equation for $D(t)$}
	\label{subsec:quartic-reduction}
	
	For Initial Data~\eqref{eq:initial-complex-data} and $t\geq0$,
	we can write 
	\begin{equation}
		\label{eq:polar-decomposition}
		q_j(t)=r_j(t)\mathrm e^{\mathrm i\phi_j(t)},
		\qquad r_j(t)\geq0,\qquad j=1,2,
	\end{equation}
	where real functions $r_j(t)=|q_j(t)|$ and $\phi_j(t)$ denote
	the envelope amplitude and phase of the $j$-th mode, respectively. 
	
	We respectively introduce the intensity difference and the phase difference  as
	\begin{equation}\label{define_D_delta}
	D(t)=r_1^2(t)-r_2^2(t), \ \ \delta(t)=\phi_2(t)-\phi_1(t).
	\end{equation}
	Then we have	
	\begin{equation}
		\label{eq:amplitudes-from-ID}
		r_1^2=\frac{I+D}{2},
		\qquad
		r_2^2=\frac{I-D}{2},
		\qquad
		r_1r_2=\frac12\sqrt{I^2-D^2}.
	\end{equation}
	
	For any open interval $J$, on which both components are
	nonzero, we have $|D|<I$ for $t\in J$.
	Substituting Eq.~\eqref{eq:polar-decomposition} into
	Eq.~\eqref{eq:carrier-ode} and separating the real and imaginary parts,
	we obtain
	\begin{subequations}
		\label{eq:amplitude-phase-system}
		\begin{alignat}{2}
			r_{1,t}
			&=-r_2\sin\delta,
			&\qquad r_{2,t}
			&=r_1\sin\delta,
			\label{eq:amplitude-phase-system-amplitudes}\\
			\phi_{1,t}
			&=-a+\frac{r_2}{r_1}\cos\delta
			+r_2^2+\gamma r_1^2,
			&\qquad \phi_{2,t}
			&=a+\frac{r_1}{r_2}\cos\delta
			+r_1^2+\gamma r_2^2.
			\label{eq:amplitude-phase-system-phases}
		\end{alignat}
	\end{subequations}
	
	Using Eq.~\eqref{eq:amplitude-phase-system}, we obtain the following system of real ODEs
	\begin{subequations}
		\label{eq:reduced-D-delta-system}
		\begin{align}
			D_t
			&=-4r_1r_2\sin\delta,
			\label{eq:reduced-D-delta-system-a}\\
			\delta_t
			&=2a+(1-\gamma)D+\frac{D}{r_1r_2}\cos\delta,
			\label{eq:reduced-D-delta-system-b}
		\end{align}
	\end{subequations}
	which is closed for $D$ and $\delta$ for fixed $I$.                 	
	
	To derive a scalar equation for $D(t)$ which only depends on the
	initial data,  via
	Eq.~\eqref{eq:carrier-ode}, we have
	\begin{equation}\label{define_DDT}
	D_t=-4\operatorname{Im}(\overline{q_1}q_2),\qquad
	(\overline{q_1}q_2)_t=\mathrm iD+\mathrm i\bigl(2a+(1-\gamma)D\bigr)\overline{q_1}q_2.
    \end{equation}
	Substituting the Hamiltonian $\mathcal{H}$ into Eq.~\eqref{eq:HtoC-invariant} gives
	\begin{equation}
		\label{eq:cosine-energy-relation}
		C=-\frac a2D-\frac{1-\gamma}{8}D^2+\operatorname{Re}(\overline{q_1}q_2).
	\end{equation}
	We set
		\begin{equation}
		\label{eq:cosine-energy-relation}
		F(D):=\operatorname{Re}(\overline{q_1}q_2)=C+\frac a2D+\frac{1-\gamma}{8}D^2.
	\end{equation}
	Then
	\[
	\overline{q_1}q_2=F(D)-\frac{\mathrm i}{4}D_t.
	\]
	Thus 
	$$
	F(D)^2+\frac{1}{16}D_t^2=|q_1q_2|^2=\frac{I^2-D^2}{4},
	$$
	or equivalently
	\begin{equation}
		\label{eq:quartic-first-integral}
		\begin{aligned}
			P_4(D):=D_t^2={}&-\frac{(1-\gamma)^2}{4}D^4
			-2a(1-\gamma)D^3\\
			&-4\bigl(1+a^2+(1-\gamma)C\bigr)D^2
			-16aCD+4I^2-16C^2.
		\end{aligned}
	\end{equation}
	ODE~\eqref{eq:quartic-first-integral} only depends on the conserved quantities $I$, $C$.
	For given $I$ and $C$, the energy curve $P_4(D)$ is a real quartic polynomial when $\gamma\neq1$ and a real quadratic polynomial when $\gamma=1$.
	
	By Expressions~\eqref{define_DDT}, we get
	$D_{tt}=-4\operatorname{Im} (\overline{q_1}q_2)_t$, or
	\begin{equation}
		\label{eq:D-second-order-direct}
		D_{tt}=\frac12P_{4,D}(D)
		=-4D-4\bigl(2a+(1-\gamma)D\bigr)F(D).
	\end{equation}

	For the initial data~\eqref{eq:initial-complex-data}, we set 
	$$
	\delta_0=\delta(0)=\Phi_{20}-\Phi_{10},\qquad D_0=D(0).
	$$
	The conserved quantities $I$, $C$ and the initial data of Eq.~\eqref{eq:quartic-first-integral} or Eq.~\eqref{eq:D-second-order-direct} are, respectively,
	\begin{subequations}
		\label{eq:scalar-data-from-complex-data}
		\begin{align}
			I&=r_{10}^2+r_{20}^2,\qquad
			C=
			-\frac{a}{2}D_0
			-\frac{1-\gamma}{8}D_0^2+r_{10}r_{20}\cos\delta_0,
			\label{eq:scalar-data-from-complex-data-a}\\
			D_0&=r_{10}^2-r_{20}^2,\qquad
			D_{0,t}=-4r_{10}r_{20}\sin\delta_0,
			\label{eq:scalar-data-from-complex-data-b}
		\end{align}
	\end{subequations}
	where $I>0$ and $|D_0|\le I$.
    The polynomial right-hand side in Eq.~\eqref{eq:D-second-order-direct}
	ensures uniqueness of the scalar solution.
	In particular, when $D_0=\pm I$, we have $r_{10}r_{20}=0$. Then 
	$$F(D_0)=D_{0,t}=0, \qquad
	D_{tt}(0)=\mp 4I\ne0.
	$$
	Thus $D_0$ is a simple root of $P_4(D)=0$ and the evolution starts at
	a turning point. Reconstruction of the fields through such points
	is treated in Sec.~\ref{sec:boundary-contacts}.

	\section{Nondegenerate elliptic dynamics with $|D(t)|<I$}
	\label{sec:real-admissibility}
	
	In this section, for $t\geq0$ we assume
	\begin{equation}
		\label{eq:quartic-nondegeneracy-assumptions}
		 |D(t)|<I, \qquad \gamma\neq1,\qquad
		\operatorname{Disc}(P_4)\neq0,
	\end{equation}
	where $\operatorname{Disc}(P_4)$ denotes the discriminant
	of the equation $P_4(D)=0$, which is independent of $t$.  Under these assumptions, \(P_4\) is a quartic polynomial with four distinct roots, 
	and Eq.~\eqref{eq:quartic-first-integral} can be integrated by inverting an elliptic integral. 
	Both component amplitudes $r_1(t)$ and $r_2(t)$ remain bounded away from zero.
	
	We then construct a Weierstrass representation for
	the solution of Eq.~\eqref{eq:D-second-order-direct}
	with initial data~\eqref{eq:scalar-data-from-complex-data-b}.
	Finally, we reconstruct the corresponding global
	complex fields satisfying Eq.~\eqref{eq:lab-system}
	with the Initial Data~\eqref{eq:pde-initial-data}.
	
	\subsection{Global well-posedness of Eq.~\eqref{eq:D-second-order-direct} with $|D(t)|<I$}
	\label{subsec:nondegenerate-root-configurations}
	\label{subsec:branch-selection}
	\label{subsec:global-scalar-orbit}
	Writing the polynomial in Eq.~\eqref{eq:quartic-first-integral} as
	\begin{equation}
		\label{eq:quartic-polynomial}
		P_4(\eta)=4(I^2-\eta^2)-16F(\eta)^2,
		\qquad \eta\in\mathbb R,
	\end{equation}
	we see that all real roots of $P_4(D)=0$ lie in the interval $[-I,I]$. Therefore, we have the following proposition.
	\begin{proposition}
		\label{prop:root-alternatives}
		Under Assumptions~\eqref{eq:quartic-nondegeneracy-assumptions},  when the initial data $D_0$ are selected,
		the roots of $P_4$ and the range of values of $D(t)$
		fall into exactly one of the following two cases:
		\begin{enumerate}
			\item 
			 $P_4$ has two simple real roots
			$e_1<e_2$ and a pair of nonreal conjugate roots.
			The range of values of $D(t)$ is $[e_1,e_2]$:
			\begin{equation}
				\label{eq:two-real-root-positive-set}
				\{\eta\in\mathbb R:P_4(\eta)\geq0\}
				=[e_1,e_2]\subset(-I,I).
			\end{equation}
			\item 
			$P_4$ has four simple real roots
			$e_1<e_2<e_3<e_4$, and
			\begin{equation}
				\label{eq:four-real-root-positive-set}
				\{\eta\in\mathbb R:P_4(\eta)\geq0\}
				=[e_1,e_2]\cup[e_3,e_4]\subset[-I,I].
			\end{equation}
			The range $D(\mathbb R)\subset(-I,I)$ is either
			$[e_1,e_2]$ or $[e_3,e_4]$, depending on the initial value $D_0$.
		\end{enumerate}
	\end{proposition}
	Among all possible intervals listed above, 
	let \(\mathcal B_0=[e_-,e_+]\subset(-I,I)\) denote the unique interval containing the initial value \(D_0\),
	where the endpoints $e_\pm$ are turning points, with
	$D_t=0$ and $D_{tt}\neq0$.
	
	In the phase plane, let $\eta$ denote the value of $D(t)$ and
	$p$ its time derivative, i.e., $p=\pm\sqrt{P_4(\eta)}$. We define
    the closed curve
	\[
	\Gamma_{\mathcal B_0}
	=\bigl\{(\eta,p)\in\mathbb R^2:
	\eta\in[e_-,e_+],\ p^2=P_4(\eta)\bigr\}.
	\]

	\begin{theorem}
		\label{thm:global-scalar-orbit}
		Under Assumptions
		\eqref{eq:quartic-nondegeneracy-assumptions},
		the unique global real-analytic solution of
		Eq.~\eqref{eq:D-second-order-direct}
		with initial data $(D_0,D_{0,t})\in\Gamma_{\mathcal B_0}$
		has range and fundamental period
		\begin{equation*}
			\label{eq:scalar-period-integral}
			D(\mathbb R)=[e_-,e_+],\qquad
			T_D=2\int_{e_-}^{e_+}
			\frac{\mathrm d\eta}{\sqrt{P_4(\eta)}}<\infty.
		\end{equation*}
		The trajectory $(D(t),D_t(t))$ traverses
		$\Gamma_{\mathcal B_0}$ exactly once per period.
	\end{theorem}
	
	\begin{proof}
		The right-hand side of
		Eq.~\eqref{eq:D-second-order-direct} is polynomial in $D$
		and hence locally Lipschitz and real analytic.
		The local existence and uniqueness theorem therefore
		gives a unique solution near $t=0$ with the scalar initial data $(D_0,D_{0,t})$, and the analyticity theorem ensures that
		this solution is real analytic with respect to time.
	    Along any solution of~\eqref{eq:D-second-order-direct}, the quantity
	    \(D_t^2-P_4(D)\) is constant. Since
	    \((D_0,D_{0,t})\in\Gamma_{\mathcal B_0}\), this constant is zero.
	    Thus the phase trajectory lies on the energy curve
	    \(p^2=P_4(\eta)\) and, by continuity, stays in the connected component
	    \(\Gamma_{\mathcal B_0}\) containing its initial point.
	    Since this component is compact, the ODE continuation theorem
	    implies that the unique solution exists for all \(t\in\mathbb R\).
		
		Since $p\neq0$ for $\eta\in(e_-,e_+)$ and
		$P_{4,D}(e_\pm)\neq0$, the partial derivatives
		\[
		\frac{\partial}{\partial\eta}\bigl(p^2-P_4(\eta)\bigr)
		=-P_{4,D}(\eta),
		\qquad
		\frac{\partial}{\partial p}\bigl(p^2-P_4(\eta)\bigr)
		=2p
		\]
		do not vanish simultaneously on $\Gamma_{\mathcal B_0}$.
		The implicit function theorem therefore shows that
		the branches $p=\pm\sqrt{P_4(\eta)}$ join smoothly
		to form a simple closed curve.
		The phase point moves with velocity
		\[
		\frac{\mathrm d}{\mathrm dt}(D,D_t)
		=\left(D_t,\frac12P_{4,D}(D)\right),
		\]
		which is nonzero everywhere on $\Gamma_{\mathcal B_0}$.
		By compactness, the magnitude of this velocity has
		a positive lower bound, so the trajectory traverses
		the entire curve in finite time.
		Since Eq.~\eqref{eq:D-second-order-direct} is autonomous,
		uniqueness for its initial-value problem implies that
		the motion repeats periodically upon returning
		to the same phase point.
		Thus $D(\mathbb R)=[e_-,e_+]$, and the fundamental period
		is the time for one complete traversal:
		\[
		T_D=2\int_{e_-}^{e_+}
		\frac{\mathrm d\eta}{\sqrt{P_4(\eta)}}<\infty.
		\]
	\end{proof}

	\subsection{Global Weierstrass representation of Eq.~\eqref{eq:D-second-order-direct}}
	\label{subsec:quartic-to-weierstrass}
	\label{sec:weierstrass-representation}
	\label{subsec:weierstrass-initial-data}
	\label{subsec:weierstrass-global-validity}
	To obtain an explicit representation of \(D(t)\)
	in Theorem~\ref{thm:global-scalar-orbit}, we transform
	Eq.~\eqref{eq:quartic-first-integral} into Weierstrass normal form.
    If \(D_0\) is an endpoint of
	\(\mathcal B_0=[e_-,e_+]\), we take \(e=D_0\).
	If \(D_0\) lies in the interior of \(\mathcal B_0\), we choose either endpoint $e\in\{e_-,e_+\}$.
	
	Since \(e\) is a simple root of \(P_4\), by the transform
    \begin{equation}\label{eq:quartic-cubic-transformation}
	W=\beta+\frac{\alpha}{\eta-e},\qquad
	Y=-\frac{\alpha p}{(\eta-e)^2},
    \end{equation}
	we can reduce the quartic curve \(p^2=P_4(\eta)\) to a cubic form as
	$$
	Y^2=Q(W)=4W^3-g_2W-g_3,
	$$
	where
	\begin{align*}
      \alpha&=\frac{P_{4,D}(e)}4,\qquad
     \beta=\frac{P_{4,DD}(e)}{24},\\
	  g_2&=12\beta^2-\frac{\alpha}{6}P_{4,D}^{(3)}(e),\\
      g_3&=-8\beta^3+\frac{\alpha\beta}{6}P_{4,DDD}(e)-\frac{\alpha^2}{24}P_{4,DDDD}(e),
	\end{align*}
	and \(\alpha\ne0\).
	\begin{lemma}
		\label{lem:quartic-to-cubic}
		The transformation~\eqref{eq:quartic-cubic-transformation}
		defines a birational equivalence between the quartic curve
		\(p^2=P_4(\eta)\) and the Weierstrass cubic \(Y^2=Q(W)\).
		The cubic is nonsingular, with \(\operatorname{Disc}(Q)=16(g_2^3-27g_3^2)\ne0\).
		Along a phase trajectory \((\eta,p)=(D,D_t)\), we have \(Y=W_t\)
		wherever \(D\ne e\).
	\end{lemma}
	
	\begin{proof}
		Expanding \(P_4(\eta)\) about its root \(e\) and collecting powers
		of \(W=\beta+\alpha/(\eta-e)\) gives
		\begin{equation}
			\label{eq:Q-P4-identity}
			Q\!\left(\beta+\frac{\alpha}{\eta-e}\right)
			=\frac{\alpha^2P_4(\eta)}{(\eta-e)^4},
			\qquad \eta\ne e.
		\end{equation}
		Thus \(p^2=P_4(\eta)\) implies \(Y^2=Q(W)\). Because \(W\ne\beta\),
		the inverse transformation is
		\[
		\eta=e+\frac{\alpha}{W-\beta},\qquad
		p=-\frac{\alpha Y}{(W-\beta)^2}.
		\]
		Both transformations are rational, which proves the birational
		equivalence. Along a phase trajectory, differentiating \(W\)
		with respect to \(t\) gives \(W_t=Y\).
		
		Since \(\operatorname{Disc}(P_4)\ne0\), the other three roots of \(P_4(\eta)\) are simple.  
		The transformation~\eqref{eq:quartic-cubic-transformation} maps them to three distinct roots of \(Q(W)\). Hence \(g_2^3-27g_3^2\ne0\).
		\end{proof}
		Besides, letting \(\eta\to\infty\) in \eqref{eq:Q-P4-identity}
		gives
		\begin{equation}
			\label{eq:Q-at-beta}
			Q(\beta)=-\frac{(1-\gamma)^2\alpha^2}{4}<0.
		\end{equation}
	
	Let $\wp(u)=\wp(u;g_2,g_3)$ be the Weierstrass elliptic function
	associated with the nonsingular cubic in
	Lemma~\ref{lem:quartic-to-cubic}, with period lattice
	\[
	\Lambda=\{2m\omega_1+2n\omega_2:m,n\in\mathbb Z\},
	\]
	where $2\omega_1,2\omega_2$ are fundamental periods
	linearly independent over $\mathbb R$.
	By the Weierstrass uniformization theorem
	\cite{Silverman2009}, the parametrization
	\[
	W=\wp(u),\qquad Y=\wp'(u)
	\]
	induces a bijection between the complex torus $\mathbb C/\Lambda$
	and the nonsingular projective cubic. Here $[u]=u+\Lambda$ denotes
	the equivalence class of $u$ modulo the period lattice $\Lambda$.
	Under this correspondence, $[0]$ maps to the point at infinity.
	Hence every finite point is associated with a unique class
	$[u]\ne[0]$.
	
	If \(D_0\) is an endpoint of \(\mathcal B_0\), our choice \(e=D_0\)
	maps the initial point to the point at infinity on the cubic,
	so we take \(u_0=0\).
	
	If \(D_0\) lies in the interior of \(\mathcal B_0\), we choose
	\(u_0\) to satisfy
	\begin{equation}
		\label{eq:u0-initial-matching}
		\bigl(\wp(u_0),\wp'(u_0)\bigr)
		=
		\left(
		\beta+\frac{\alpha}{D_0-e},
		-\frac{\alpha D_{0,t}}{(D_0-e)^2}
		\right).
	\end{equation}
	The uniformization theorem determines \(u_0\) uniquely modulo
	\(\Lambda\).
	
	\begin{theorem}
		\label{thm:explicit-weierstrass-orbit}
		Under the hypotheses of Theorem~\ref{thm:global-scalar-orbit},
		let \(e\) and \(u_0\) be chosen as above, and write \(u=u_0+t\).
		The unique global real-analytic solution of
		Eq.~\eqref{eq:D-second-order-direct} with 
		initial data $(D_0,D_{0,t})$ is given for all \(t\in\mathbb R\) as
		\begin{subequations}
			\label{eq:global-weierstrass-solution}
			\begin{align}
				D(t)
				&=
				\begin{cases}
					e+\dfrac{\alpha}{\wp(u)-\beta},
					& u\notin\Lambda,\\[2mm]
					e,  & u\in\Lambda,
				\end{cases}
				\label{eq:global-weierstrass-D}\\[2mm]
				D_t(t)
				&=
				\begin{cases}
					-\dfrac{\alpha\wp'(u)}{[\wp(u)-\beta]^2},
					& u\notin\Lambda,\\[2mm]
					0,  & u\in\Lambda.
				\end{cases}
				\label{eq:global-weierstrass-Dt}
			\end{align}
		\end{subequations}
	\end{theorem}
	
	\begin{proof}
		Using Eq.~\eqref{eq:Q-P4-identity} and the identities
		\[
		\wp'(u)^2=Q(\wp(u)),
		\qquad
		\wp''(u)=\frac12Q'(\wp(u)),
		\]
		we obtain
		\begin{equation*}
			\label{eq:weierstrass-scalar-certificates}
			D_t^2=P_4(D),
			\qquad
			D_{tt}=\frac12P_{4,D}(D).
		\end{equation*}
		
		We next show that these expressions are real-valued
		and extend analytically to all real times.
		Since $g_2,g_3\in\mathbb R$, we have
		\[
		\wp(\bar u)=\overline{\wp(u)},
		\qquad
		\wp'(\bar u)=\overline{\wp'(u)}.
		\]
		For $D_0\in(e_-,e_+)$, the real matching data in
		Eq.~\eqref{eq:u0-initial-matching} imply that
		$u_0$ and $\bar u_0$ represent the same point
		on the cubic. Hence, we derive that $\bar u_0-u_0\in\Lambda$.
		For real $t$ away from the poles, periodicity gives
		\[
		\overline{\wp(u_0+t)}
		=\wp(\bar u_0+t)
		=\wp(u_0+t),
		\]
		and the same argument applies to $\wp'$.
		Thus, both $\wp(u_0+t)$ and $\wp'(u_0+t)$ are real.
		For endpoint initial data, this conclusion follows
		from $u_0\in\Lambda$ and the reality of
		$\wp(t)$ and $\wp'(t)$ for real $t$ away from the poles.
		If $\wp(u_0+t)=\beta$ at a real time away from
		the poles, Eq.~\eqref{eq:Q-at-beta} would give
		\[
		\wp'(u_0+t)^2=Q(\beta)<0,
		\]
		contradicting the reality of $\wp'(u_0+t)$.
		Therefore, one can obtain
		\[
		\wp(u_0+t)-\beta\neq0
		\qquad
		\text{for }t\in\mathbb R
		\text{ with }u_0+t\notin\Lambda.
		\]
		
		It remains to consider times $t_*$ with
		$u_0+t_*\in\Lambda$.
		Set $s=t-t_*$. Periodicity and the Laurent
		expansions give
		\[
		\begin{aligned}
			\wp(u_0+t_*+s)
			&=\wp(s)=s^{-2}+O(s^2),\\
			\wp'(u_0+t_*+s)
			&=\wp'(s)=-2s^{-3}+O(s),
		\end{aligned}
		\qquad s\to0.
		\]
		Substituting these expansions into
		Eqs.~\eqref{eq:global-weierstrass-D}
		and~\eqref{eq:global-weierstrass-Dt}, we obtain
		\[
		D(t_*+s)=e+\alpha s^2+O(s^4),
		\qquad
		D_t(t_*+s)=2\alpha s+O(s^3).
		\]
		Hence $D$ and $D_t$ extend analytically across $t_*$,
		with
		\begin{equation}
			\label{eq:lattice-turning-data}
			D(t_*)=e,\qquad
			D_t(t_*)=0,\qquad
			D_{tt}(t_*)=2\alpha=\frac12P_{4,D}(e).
		\end{equation}
		Therefore $D$ is real-valued and real analytic
		on $\mathbb R$.
		By continuity, $D_t^2=P_4(D)$ and
		$D_{tt}=\tfrac12P_{4,D}(D)$ also hold at every
		$t_*$ with $u_0+t_*\in\Lambda$.
		
		Finally, we verify the initial conditions:
		For $D_0\in(e_-,e_+)$, evaluating
		Eqs.~\eqref{eq:global-weierstrass-D}
		and~\eqref{eq:global-weierstrass-Dt} at $t=0$
		and using Eq.~\eqref{eq:u0-initial-matching},
		we obtain $D(0)=D_0$ and $D_t(0)=D_{0,t}$.	
		For endpoint initial data, $D(0)=D_0$ and
		$D_t(0)=D_{0,t}$ follow immediately from
		Eq.~\eqref{eq:lattice-turning-data} with $e=D_0$
		and $t_*=0$.
		By uniqueness, the function in
		Eq.~\eqref{eq:global-weierstrass-D} coincides with
		the global scalar solution in
		Theorem~\ref{thm:global-scalar-orbit}.
	\end{proof}

	\subsection{Global reconstruction of the complex fields with $|D(t)|<I$}
	
	In this section,  the complex fields associated with the
	elliptic solution obtained above are reconstructed.
	The reconstruction is formulated for general nondegenerate  
	regimes and also applies in the quadratic and multiple-root
	regimes.
	
	Let \(D\) satisfy
	Eqs.~\eqref{eq:quartic-first-integral}
	and~\eqref{eq:D-second-order-direct} with the initial data
	in Eq.~\eqref{eq:scalar-data-from-complex-data-b}, and assume that \(|D(t)|<I\) for all \(t\in\mathbb R\). By Eqs.~\eqref{eq:amplitudes-from-ID} and~\eqref{eq:amplitude-phase-system-phases},
	we have
	\begin{equation}
		\label{eq:section5-amplitudes}
		r_1(t)=\sqrt{\frac{I+D(t)}{2}},
		\qquad
		r_2(t)=\sqrt{\frac{I-D(t)}{2}},
	\end{equation}
	and the derivatives of phases are rewritten as
	\begin{subequations}
		\label{eq:phase-velocity-functions}
		\begin{align}
			\varpi_1(D)
			&=-a+\frac{2F(D)}{I+D}
			+\frac{I-D}{2}
			+\gamma\frac{I+D}{2},
			\label{eq:phase-velocity-1}\\
			\varpi_2(D)
			&=a+\frac{2F(D)}{I-D}
			+\frac{I+D}{2}
			+\gamma\frac{I-D}{2}.
			\label{eq:phase-velocity-2}
		\end{align}
	\end{subequations}
	We define the fields 
		\begin{equation}
		\label{eq:candidate-reconstructed-carriers}
		q_j(t)=r_j(t)\mathrm e^{\mathrm i\phi_j(t)},
		\qquad j=1,2,
	\end{equation}
	with
	\begin{equation}
		\label{eq:global-phase-quadratures}
		\phi_j(t)
		=\Phi_{j0}+\int_0^t
		\varpi_j(D(\tau))\,\mathrm d\tau.
	\end{equation}

	\begin{theorem}
		\label{thm:global-complex-reconstruction}
		Let \(D\) be a real solution of
		\eqref{eq:quartic-first-integral} and
		\eqref{eq:D-second-order-direct} on \(\mathbb R\), with
		\(I,C,D_0,D_{0,t}\) determined by the given initial
		data through~\eqref{eq:scalar-data-from-complex-data}.
		Suppose that \(|D(t)|<I\) for all \(t\in\mathbb R\). Then the functions $q_j$
		defined by Eqs.~\eqref{eq:section5-amplitudes},
		\eqref{eq:global-phase-quadratures}, and
		\eqref{eq:candidate-reconstructed-carriers}
		give the unique global solution of
		Eq.~\eqref{eq:carrier-ode}
		with the initial data~\eqref{eq:initial-complex-data}.
		Consequently,
		\begin{equation}
			\label{eq:reconstructed-laboratory-fields}
			Q_j(x,t)=q_j(t)\mathrm e^{\mathrm iax},
			\qquad j=1,2,
		\end{equation}
		gives a global solution of
		Eq.~\eqref{eq:lab-system}.
	\end{theorem}

\begin{proof}
	Let \((\widehat q_1,\widehat q_2)\) be the unique global solution of
	\eqref{eq:carrier-ode} with the given initial data, whose
	existence and uniqueness were established in
	Sec.~\ref{subsec:carrier-reduction}. By the scalar reduction,
	\[
	\widehat D(t):=|\widehat q_1(t)|^2-|\widehat q_2(t)|^2
	\]
	satisfies \eqref{eq:D-second-order-direct} with initial data
	\(\widehat D(0)=D_0\) and \(\widehat D_t(0)=D_{0,t}\).
	Uniqueness for this scalar initial-value problem gives
	\(\widehat D(t)=D(t)\) for all \(t\in\mathbb R\).
	
	Conservation of \(I\) now gives
	\[
	|\widehat q_1(t)|^2=\frac{I+D(t)}2,\qquad
	|\widehat q_2(t)|^2=\frac{I-D(t)}2.
	\]
	Since \(|D(t)|<I\) for all \(t\), both components
	are nonzero on \(\mathbb R\). We may therefore write
	\(\widehat q_j=r_j e^{\mathrm i\widehat\phi_j}\), where \(r_j\)
	is given by \eqref{eq:section5-amplitudes} and
	\(\widehat\phi_j(0)=\Phi_{j0}\).
	The phase equations \eqref{eq:amplitude-phase-system-phases},
	in the form \eqref{eq:phase-velocity-functions}, give
	\[
	\widehat\phi_{j,t}(t)=\varpi_j(D(t)),\qquad j=1,2.
	\]
	Integrating from \(0\) to \(t\) yields
	\(\widehat\phi_j(t)=\phi_j(t)\) by
	\eqref{eq:global-phase-quadratures}. Thus the reconstructed
	fields \(q_j=r_j e^{\mathrm i\phi_j}\) coincide with
	\(\widehat q_j\) on \(\mathbb R\).
	The substitution \(Q_j(x,t)=q_j(t)e^{\mathrm i ax}\) then gives
	the solution of \eqref{eq:lab-system}.
\end{proof}
	
	For the Weierstrass solution in
	Theorem~\ref{thm:explicit-weierstrass-orbit},
	the range condition holds with $\mathcal B_0=[e_-,e_+]$.
	Theorem~\ref{thm:global-complex-reconstruction}
	therefore yields the global complex-field solutions
	\begin{equation*}
		\label{eq:full-weierstrass-quadrature-solution}
		Q_j(x,t)
		=\sqrt{\frac{I+(-1)^{j-1}D(t)}{2}}\,
		\exp\!\left[
		\mathrm i\left(
		ax+\Phi_{j0}
		+\int_0^t\varpi_j(D(s))\,\mathrm ds
		\right)
		\right],
		\qquad j=1,2,
	\end{equation*}
	of Eq.~\eqref{eq:lab-system}, where $D$ is given by
	Eq.~\eqref{eq:global-weierstrass-D}.
	The corresponding intensities are independent of $x$ and satisfy
	\begin{subequations}
		\label{eq:weierstrass-modal-intensities}
		\begin{align}
			|Q_1(x,t)|^2
			&=\frac{I+e}{2}
			+\frac{\alpha}{2[\wp(u_0+t)-\beta]},
			\label{eq:weierstrass-modal-intensity-1}\\
			|Q_2(x,t)|^2
			&=\frac{I-e}{2}
			-\frac{\alpha}{2[\wp(u_0+t)-\beta]}.
			\label{eq:weierstrass-modal-intensity-2}
		\end{align}
	\end{subequations}
	At instants satisfying $u_0+t\in\Lambda$, the intensities
	extend real-analytically and take the values $(I+e)/2$ and
	$(I-e)/2$, respectively.
	It is noticed that both intensities are $T_D$-periodic.

\begin{figure}[H]
		\centering
		\begin{minipage}[b]{0.495\linewidth}
			\centering
			\includegraphics[width=\linewidth]{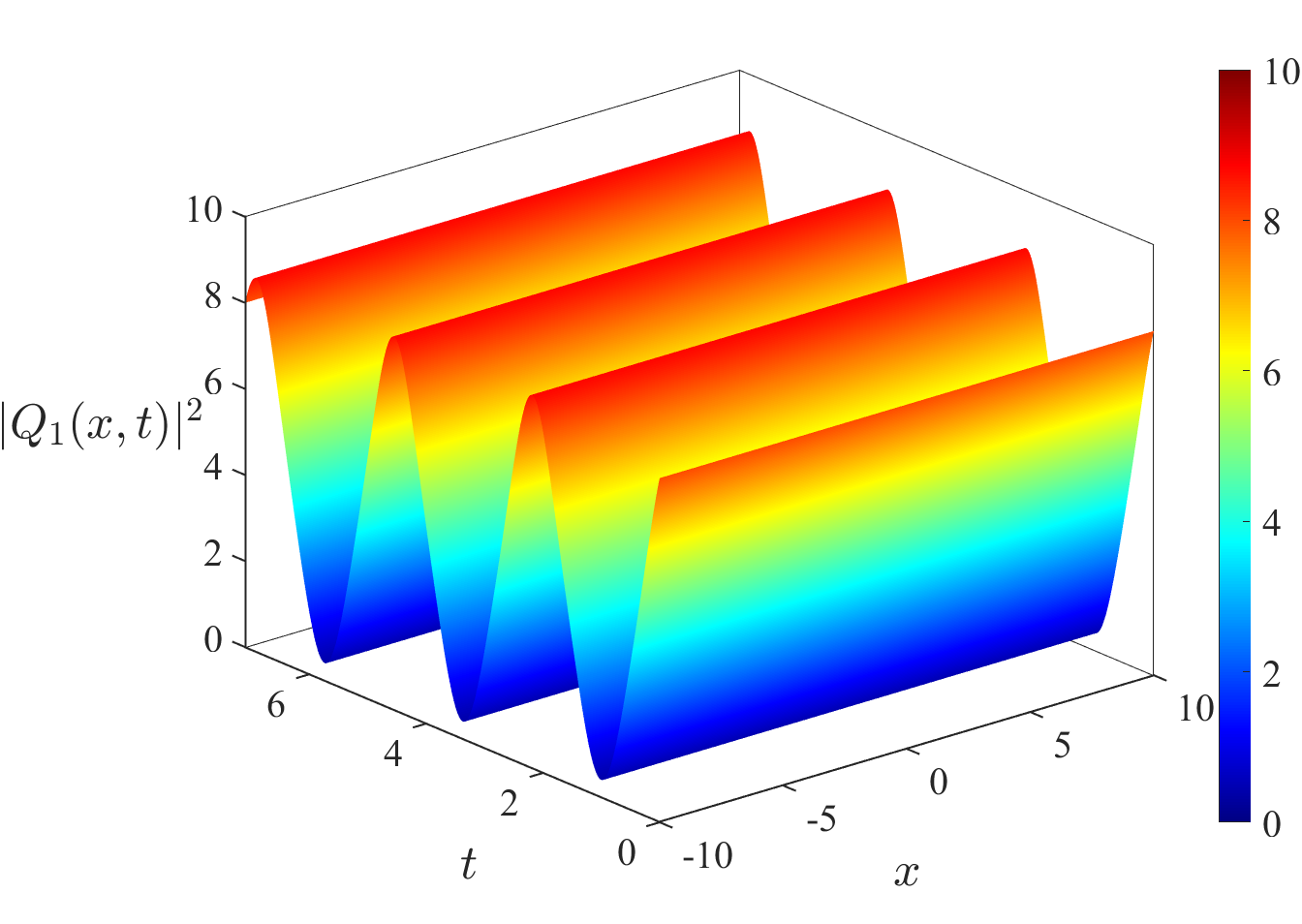}
		\end{minipage}
		\hfill
		\begin{minipage}[b]{0.495\linewidth}
			\centering
			\includegraphics[width=\linewidth]{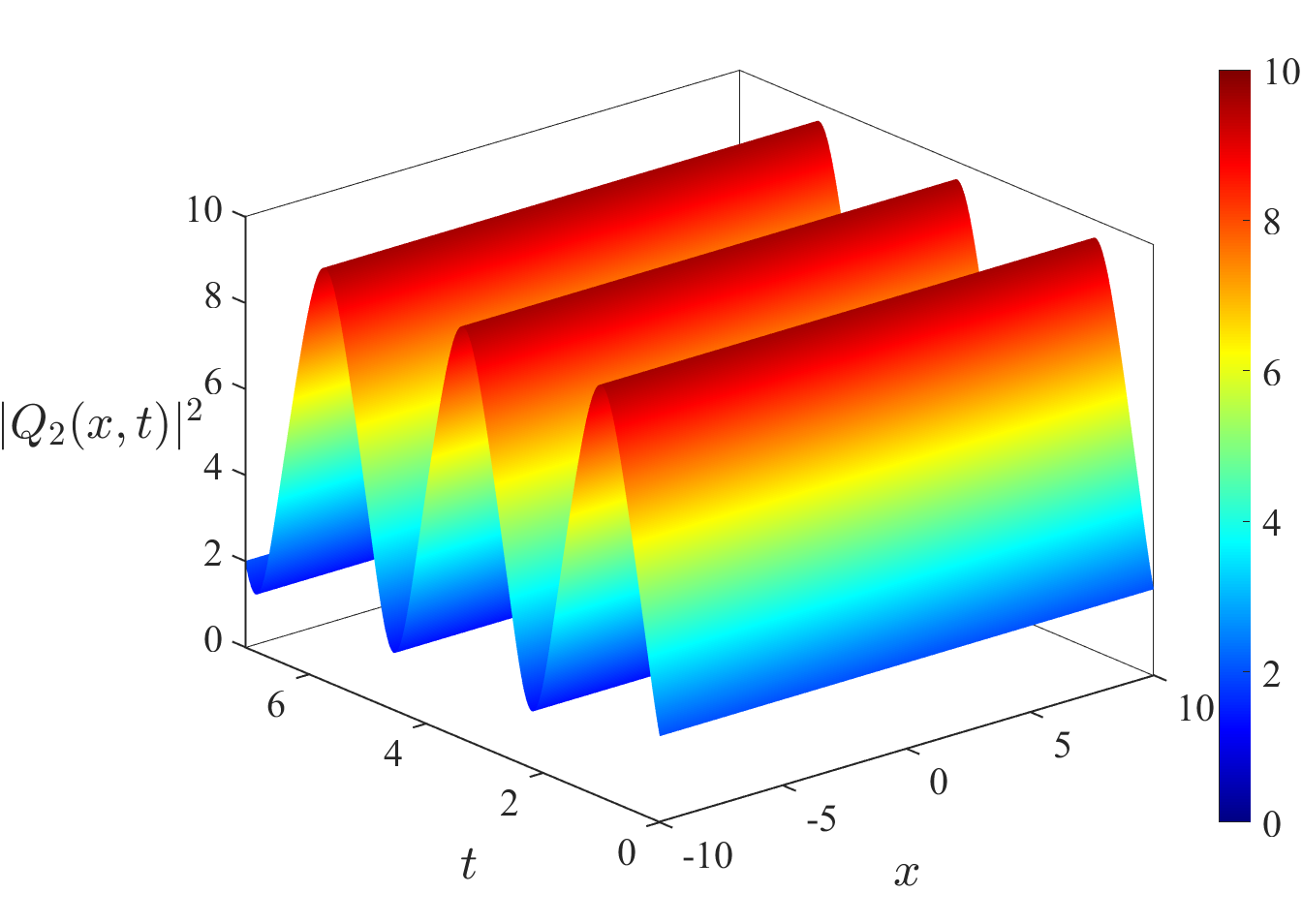}
		\end{minipage}
		\caption{
			The nondegenerate elliptic function solution by Eq.~\eqref{eq:weierstrass-modal-intensities} under Assumptions
			\eqref{eq:quartic-nondegeneracy-assumptions}. The initial data are
			$Q_1(x,0)=2\sqrt{2}\mathrm e^{\mathrm iax}$ and
			$Q_2(x,0)=\sqrt{2}\,\mathrm e^{\mathrm i\pi/3}\mathrm e^{\mathrm iax}$,
			with $a=\frac25$ and $\gamma=\frac12$.}
		\label{fig:case1-intensities}
	\end{figure}

\begin{figure}[H]
		\centering
		\includegraphics[width=0.85\linewidth,height=6cm]{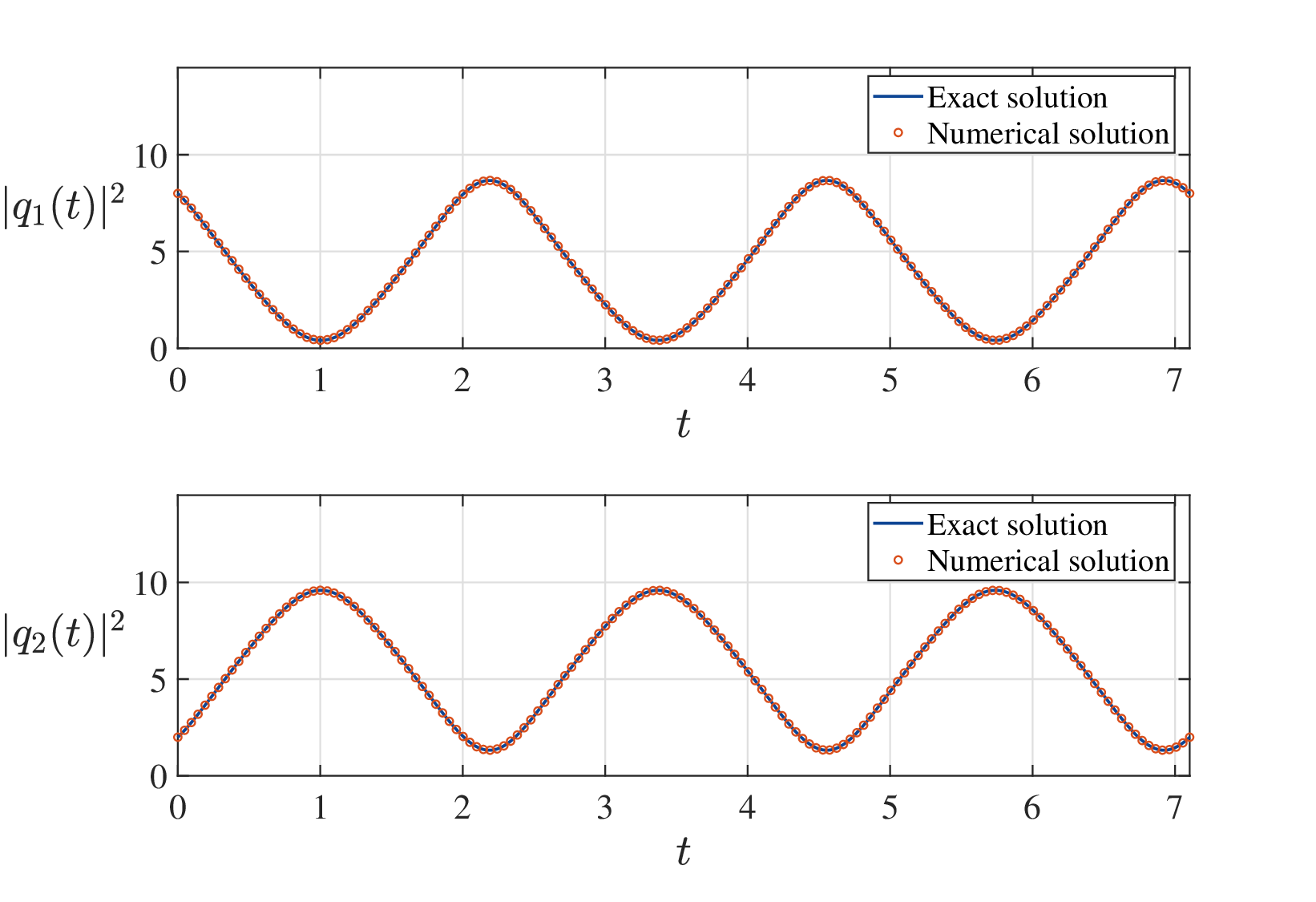}
		\caption{
		Comparison of exact and numerical intensities using the same
		parameters and initial data as in Fig.~\ref{fig:case1-intensities}.
		Solid curves show the exact intensities from Eq.~\eqref{eq:weierstrass-modal-intensities}, and open circles show the numerical intensities obtained by integrating Eq.~\eqref{eq:carrier-ode}.}
		\label{fig:case1-comparison}
	\end{figure}

	For example, we choose the parameters $a=\frac25$, $\gamma=\frac12$,	$r_{10}=2\sqrt{2}$,
	$r_{20}=\sqrt{2}$,  $\Phi_{10}=0$ and $\Phi_{20}=\pi/3$.
	For these parameters, $P_4$ has two simple real roots
	\[
	e_-\approx-9.180892,\qquad
	e_+\approx7.346343,\qquad
	[e_-,e_+]\subset(-10,10),
	\]
	and a pair of nonreal conjugate roots.
	The initial value $D_0=6$ selects the
	periodic branch on $\mathcal B_0=[e_-,e_+]$.
	In Fig.~\ref{fig:case1-intensities},  
	the elliptic function solution of Eq.~\eqref{eq:lab-system} with complementary
	oscillations of the intensities is presented.
	Both component intensities of the solution are independent of $x$.
	Fig.~\ref{fig:case1-comparison} shows the agreement
	between the analytical intensities in
	Eq.~\eqref{eq:weierstrass-modal-intensities}
	and the numerical solution of
	Eq.~\eqref{eq:carrier-ode} with the same initial data.  To accurately solve System~\eqref{eq:lab-system} or
	System~\eqref{eq:carrier-ode}, we employ the fourth-order Runge--Kutta method
	for time integration with a sufficiently small time step.
	
	\section{Quadratic and multiple-root dynamics with $|D(t)|<I$}
	\label{sec:degenerate-dynamics}
	We now consider the quadratic regime $\gamma=1$ and
	the multiple-root regimes for $\gamma\neq1$, 
	constructing explicit scalar solutions of Eq.~\eqref{eq:D-second-order-direct} and reconstructing
	the corresponding complex fields of Eq.~\eqref{eq:lab-system}.
	Initial Data~\eqref{eq:initial-complex-data}
	determine $I,C,D_0,D_{0,t}$ via
	Eq.~\eqref{eq:scalar-data-from-complex-data}, and 
	 the reconstruction assumes
	$D(\mathbb R)\subset K\subset(-I,I)$
	for some compact interval $K$.
	\subsection{The quadratic regime \texorpdfstring{$\gamma=1$}{gamma=1} with $|D(t)|<I$} 
	\label{subsec:gamma-one-quadratic-regime}
	For $\gamma=1$, set $\kappa=\sqrt{1+a^2}$. Then 
	Eqs.
	\eqref{eq:quartic-first-integral}
	and~\eqref{eq:D-second-order-direct} reduce to
	\begin{subequations}
		\label{eq:gamma-one-scalar-system}
		\begin{align}
			D_t^2
			&=4\left[
			I^2-\frac{4C^2}{\kappa^2}
			-\kappa^2\left(D+\frac{2aC}{\kappa^2}\right)^2
			\right],
			\label{eq:gamma-one-quadratic-curve}\\
			D_{tt}
			&=-4\kappa^2D-8aC,
			\label{eq:gamma-one-harmonic-equation}
		\end{align}
	\end{subequations}
	while the initial compatibility condition gives
	\begin{equation}
		\label{eq:gamma-one-M-compatibility}
		\frac{D_{0,t}^2}{4}
		+\kappa^2\left(D_0+\frac{2aC}{\kappa^2}\right)^2
		=I^2-\frac{4C^2}{\kappa^2}\geq0.
	\end{equation}
	
	The unique global real-analytic solution of
	Eq.~\eqref{eq:gamma-one-harmonic-equation}
	with $D_0$ and $D_{0,t}$ is
	\begin{equation}
		\label{eq:gamma-one-D-solution}
		D(t)
		=-\frac{2aC}{\kappa^2}
		+\left(D_0+\frac{2aC}{\kappa^2}\right)\cos(2\kappa t)
		+\frac{D_{0,t}}{2\kappa}\sin(2\kappa t).
	\end{equation}
	Using Eq.~\eqref{eq:gamma-one-M-compatibility},
	we verify that Eq.~\eqref{eq:gamma-one-D-solution}
	also satisfies Eq.~\eqref{eq:gamma-one-quadratic-curve}.
	Let \(e_-\le e_+\) denote the roots, counted with multiplicity,
	of the quadratic polynomial on the right-hand side
	of~\eqref{eq:gamma-one-quadratic-curve}. Explicitly,
	\[
	e_\pm=\frac{-2aC\pm\sqrt{\kappa^2 I^2-4C^2}}{\kappa^2}.
	\]
	By~\eqref{eq:gamma-one-M-compatibility}, we know \(D(\mathbb R)=[e_-,e_+]\subset(-I,I)\).
	When $4C^2<\kappa^2I^2$, the solution is nonconstant
	with fundamental period $T_D=\pi/\kappa$.
	When $4C^2=\kappa^2I^2$, it reduces to
	$D(t)\equiv-2aC/\kappa^2$.
	
	\begin{theorem}
		\label{thm:gamma-one-complex-solution}
		Suppose that $\gamma=1$ and
		$|D(t)|<I$.
		Then the unique global solution $(q_1,q_2)$ of
		Eq.~\eqref{eq:carrier-ode} with initial data
		\eqref{eq:initial-complex-data} is given by
		\begin{subequations}
			\label{eq:gamma-one-component-solutions}
			\begin{align}
				q_1(t)
				={}&\mathrm e^{\mathrm iIt}
				\left[
				r_{10}\mathrm e^{\mathrm i\Phi_{10}}
				\left(
				\cos(\kappa t)
				-\mathrm i\frac{a}{\kappa}\sin(\kappa t)
				\right)
				+\mathrm i r_{20}\mathrm e^{\mathrm i\Phi_{20}}
				\frac{\sin(\kappa t)}{\kappa}
				\right],
				\label{eq:gamma-one-component-solution-1}\\
				q_2(t)
				={}&\mathrm e^{\mathrm iIt}
				\left[
				\mathrm i r_{10}\mathrm e^{\mathrm i\Phi_{10}}
				\frac{\sin(\kappa t)}{\kappa}
				+r_{20}\mathrm e^{\mathrm i\Phi_{20}}
				\left(
				\cos(\kappa t)
				+\mathrm i\frac{a}{\kappa}\sin(\kappa t)
				\right)
				\right].
				\label{eq:gamma-one-component-solution-2}
			\end{align}
		\end{subequations}
		Consequently,
		\begin{equation}
			\label{eq:reconstructed-laboratory-fields_1}
			Q_j(x,t)=q_j(t)\mathrm e^{\mathrm iax},
			\qquad j=1,2,
		\end{equation}
		give a global solution of Eq.~\eqref{eq:lab-system}.

	\end{theorem}
	\begin{proof}	
	Via Eq.~\eqref{eq:scalar-data-from-complex-data},
		we obtain
		\begin{equation*}
			\label{eq:gamma-one-carrier-intensities}
			|q_1(t)|^2=\frac{I+D(t)}2,
			\qquad
			|q_2(t)|^2=\frac{I-D(t)}2,
		\end{equation*}
		where $D$ is given by
		Eq.~\eqref{eq:gamma-one-D-solution}.
		
		Differentiating
		Eq.~\eqref{eq:gamma-one-component-solutions},
	one can derive
		\begin{equation*}
			\label{eq:gamma-one-profile-phase-identities}
			\begin{aligned}
				\operatorname{Im}\frac{q_{1,t}}{q_1}
				&=I+\frac{2C-aI}{I+D}=\varpi_1(D),\\
				\operatorname{Im}\frac{q_{2,t}}{q_2}
				&=I+\frac{2C+aI}{I-D}=\varpi_2(D),
			\end{aligned}
		\end{equation*}
		where $\varpi_j$ are defined in
		Eq.~\eqref{eq:phase-velocity-functions} with $\gamma=1$.
		Evaluating Eq.~\eqref{eq:gamma-one-component-solutions}
		at $t=0$, we obtain
		$q_j(0)=r_{j0}\mathrm e^{\mathrm i\Phi_{j0}}$, $j=1,2$.
		
		Since $D$ satisfies both Eqs.
		\eqref{eq:gamma-one-quadratic-curve}
		and~\eqref{eq:gamma-one-harmonic-equation}
		with the initial data $(D_0,D_{0,t})$ and has range
		$[e_-,e_+]\subset(-I,I)$,
		Theorem~\ref{thm:global-complex-reconstruction} implies that $q_1$ and $q_2$ give the unique global solution of the reduced system.
		
		Finally, the reduction in
		Sec.~\ref{subsec:carrier-reduction} implies that
		the fields $Q_j$ defined in
		Eq.~\eqref{eq:reconstructed-laboratory-fields_1}
		satisfy Eq.~\eqref{eq:lab-system}.
	\end{proof}
	
\begin{figure}[H]
		\centering
		\begin{minipage}[b]{0.495\linewidth}
			\centering
			\includegraphics[width=\linewidth]{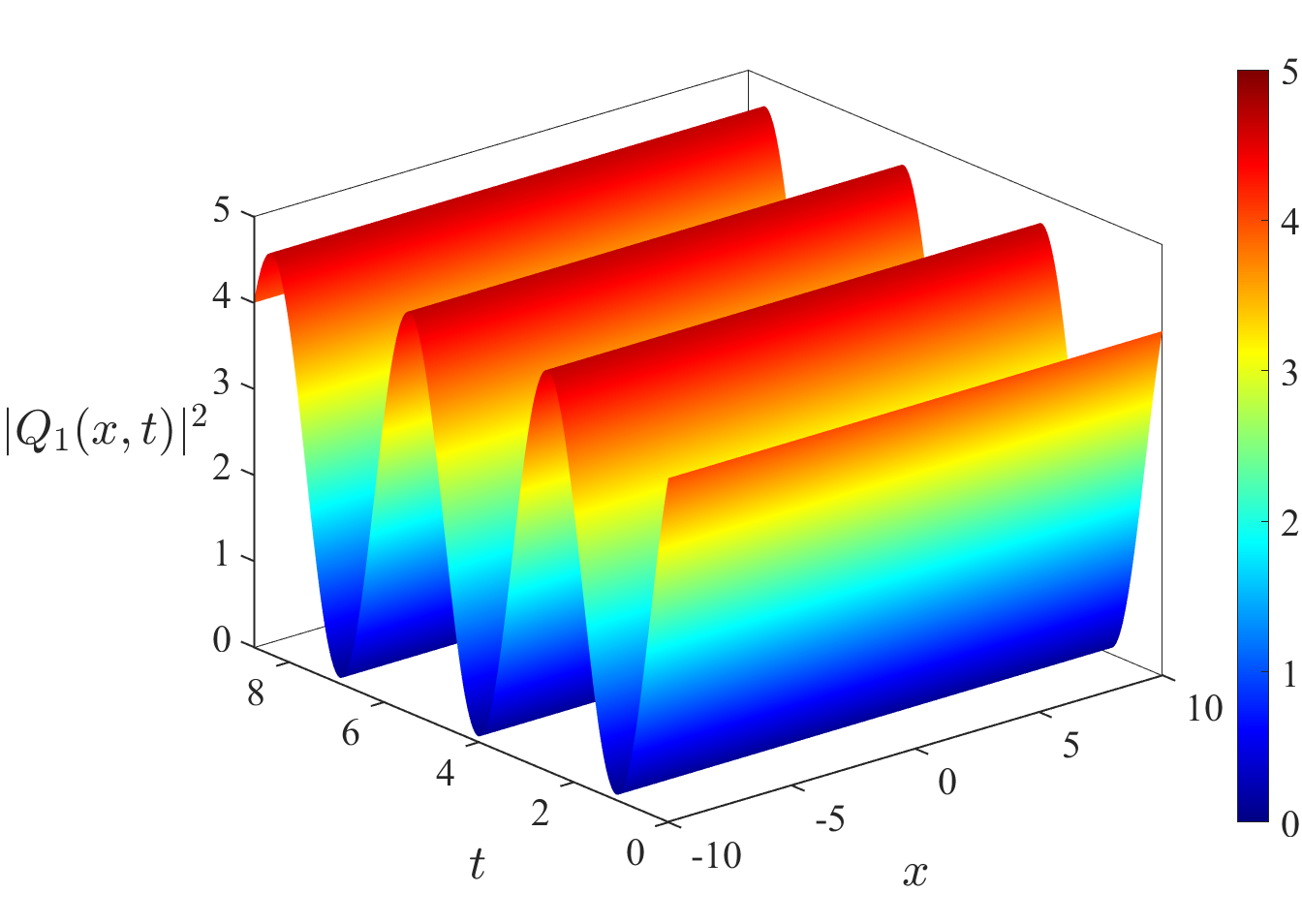}
		\end{minipage}
		\hfill
		\begin{minipage}[b]{0.495\linewidth}
			\centering
			\includegraphics[width=\linewidth]{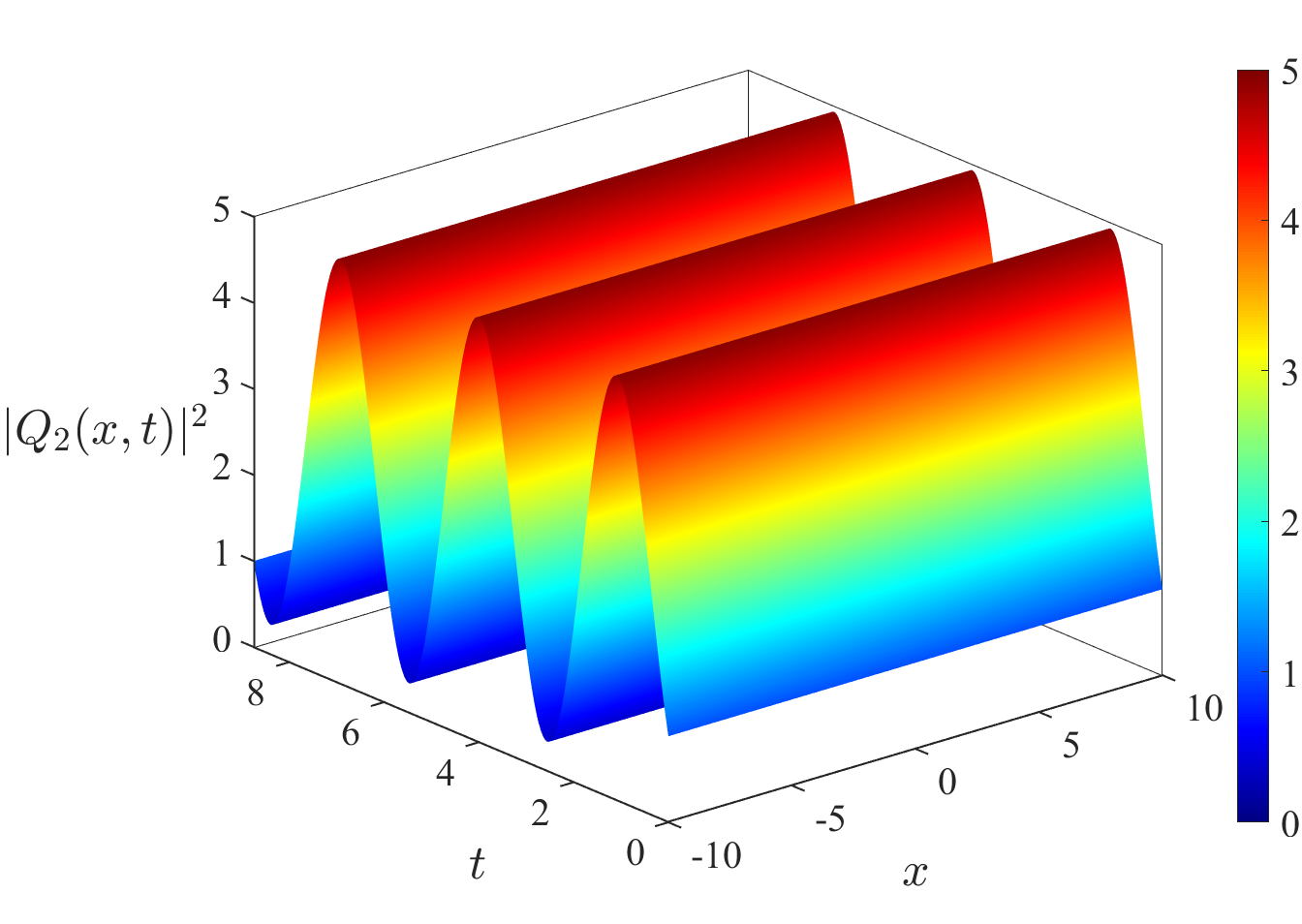}
		\end{minipage}
		\caption{
			The sinusoidal function solution by Eq.~\eqref{eq:gamma-one-component-solutions} with $\gamma=1$.
			The initial data are $Q_{1}(x,0)=2\mathrm e^{\mathrm iax}$ and
			$Q_{2}(x,0)=\mathrm e^{\mathrm i\pi/3}e^{\mathrm iax}$ with $a=\frac25$.
		}
		\label{fig:case2-intensities}
	\end{figure}

\begin{figure}[H]
		\centering
		\includegraphics[width=0.85\linewidth,height=6cm]{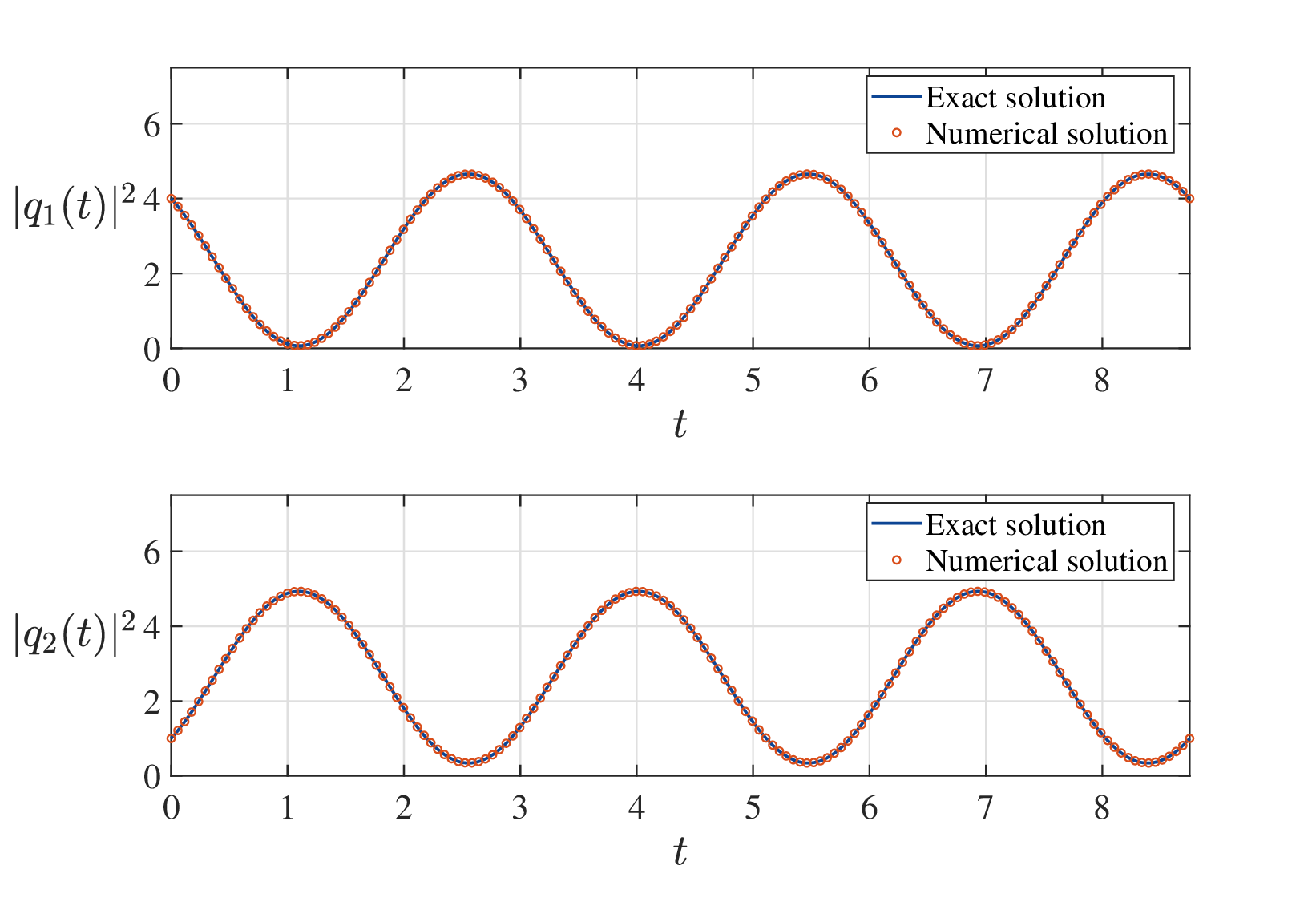}
		\caption{
		Comparison of exact and numerical intensities using the same
			parameters and initial data as in Fig.~\ref{fig:case2-intensities}.
			Solid curves show the exact intensities from Eq.~\eqref{eq:gamma-one-component-solutions}, and open circles show the numerical intensities obtained by integrating Eq.~\eqref{eq:carrier-ode}.
		}
		\label{fig:case2-comparison}
	\end{figure}

	Figure~\ref{fig:case2-intensities} shows the two component intensities, which oscillate sinusoidally with period
	$T_D=5\pi/\sqrt{29}$. Moreover,
	Fig.~\ref{fig:case2-comparison} shows the agreement
	between the analytical solution in
	Eq.~\eqref{eq:gamma-one-component-solutions}
	and the numerical solution of Eq.~\eqref{eq:carrier-ode}
	with the same initial data.

	\subsection{Multiple-root dynamics with $|D(t)|<I$}
	\label{subsec:repeated-root-dynamics}
	Now we assume the case $\gamma\neq1$ and $\operatorname{Disc}(P_4)=0$, so that \(P_4\) has a multiple root.
	If there is a nonreal multiple root, then this root and its conjugate would account for all
	four roots. Since the leading coefficient of $P_4$ is negative, this would
	give \(P_4(\eta)<0\) for all real \(\eta\), contradicting
	\(P_4(D_0)=D_{0,t}^2\ge0\). Hence every multiple root is real.
	Eq.~\eqref{eq:quartic-polynomial} also implies that
	every real multiple root lies in $(-I,I)$.
	In what follows, we will classify the solutions into four different types according
	to the root structure of \(P_4\).
	\subsubsection{Plane-wave solutions}
	\label{subsubsec:multiple-roots-relative-equilibria}	
	Let $D_0=d$ be a real multiple root of $P_4$. Then $D_{0,t}=0$.
	Since $P_4(d)=P_{4,D}(d)=0$, uniqueness for
	Eq.~\eqref{eq:D-second-order-direct} implies
	$D(t)\equiv d$. Using Eqs.~\eqref{eq:quartic-polynomial} and~\eqref{eq:phase-velocity-functions}, we obtain
	\begin{equation}
		\label{eq:multiple-root-common-frequency}
		\varpi_1(d)=\varpi_2(d)=:\Omega_{\mathrm d}
		=\frac{1+\gamma}{2}I
		+\frac{2IF(d)}{I^2-d^2}.
	\end{equation}
	Since $d\in(-I,I)$,
	Theorem~\ref{thm:global-complex-reconstruction} is applied for
	obtaining the unique global solution for
	Eq.~\eqref{eq:carrier-ode} with the given initial data:
	\begin{equation}
		\label{eq:multiple-root-normal-mode}
		q_j(t)=r_{j0}\mathrm e^{\mathrm i(\Phi_{j0}
			+\Omega_{\mathrm d}t)},
		\qquad j=1,2.
	\end{equation}
	The amplitudes of the solution are independent of $t$.
	The corresponding complex fields form a plane-wave solution
	of Eq.~\eqref{eq:lab-system}, given by
	\begin{equation}
		\label{eq:multiple-root-normal-mode-complex-fields}
		Q_j(x,t)=r_{j0}\mathrm e^{\mathrm i
			(ax+\Phi_{j0}+\Omega_{\mathrm d}t)},
		\qquad j=1,2.
	\end{equation}
	
	The above plane-wave solution exists for every real multiple
	root \(d\) of \(P_4\), including double, triple, and quadruple
	roots, provided that \(D_0=d\). In particular, in the following three cases,
 \[
 \begin{aligned}
 	&\text{(i) Two real double roots}\\[2pt]
 	&\qquad P_4(D)
 	=-\frac{(1-\gamma)^2}{4}(D-d_1)^2(D-d_2)^2,
 	\qquad d_1,d_2\in\mathbb R,\quad d_1\neq d_2,
 	\\[6pt]
 	&\text{(ii) One real double root and a pair of conjugate roots}\\[2pt]
 	&\qquad P_4(D)
 	=-\frac{(1-\gamma)^2}{4}(D-d)^2
 	\bigl[(D-\alpha_{\mathrm c})^2+\beta_{\mathrm c}^2\bigr],
 	\qquad d,\alpha_{\mathrm c},\beta_{\mathrm c}\in\mathbb R,
 	\quad\beta_{\mathrm c}\neq0,
 	\\[6pt]
 	&\text{(iii) One quadruple root}\\[2pt]
 	&\qquad P_4(D)
 	=-\frac{(1-\gamma)^2}{4}(D-d)^4,
 	\qquad d\in\mathbb R.
 \end{aligned}
 \]
	we have \(P_4(D)\leq0\) for all \(D\in\mathbb R\). The initial compatibility condition
	\(P_4(D_0)=D_{0,t}^2\geq0\) therefore implies that
	\(D_0\) is necessarily a real multiple root of \(P_4\)
	and \(D_{0,t}=0\).
	Consequently, \(D(t)\equiv D_0\), and only plane-wave
	solutions~\eqref{eq:multiple-root-normal-mode-complex-fields} arise.
	
\begin{figure}[H]
		\centering
		\begin{minipage}[b]{0.495\linewidth}
			\centering
			\includegraphics[width=\linewidth]{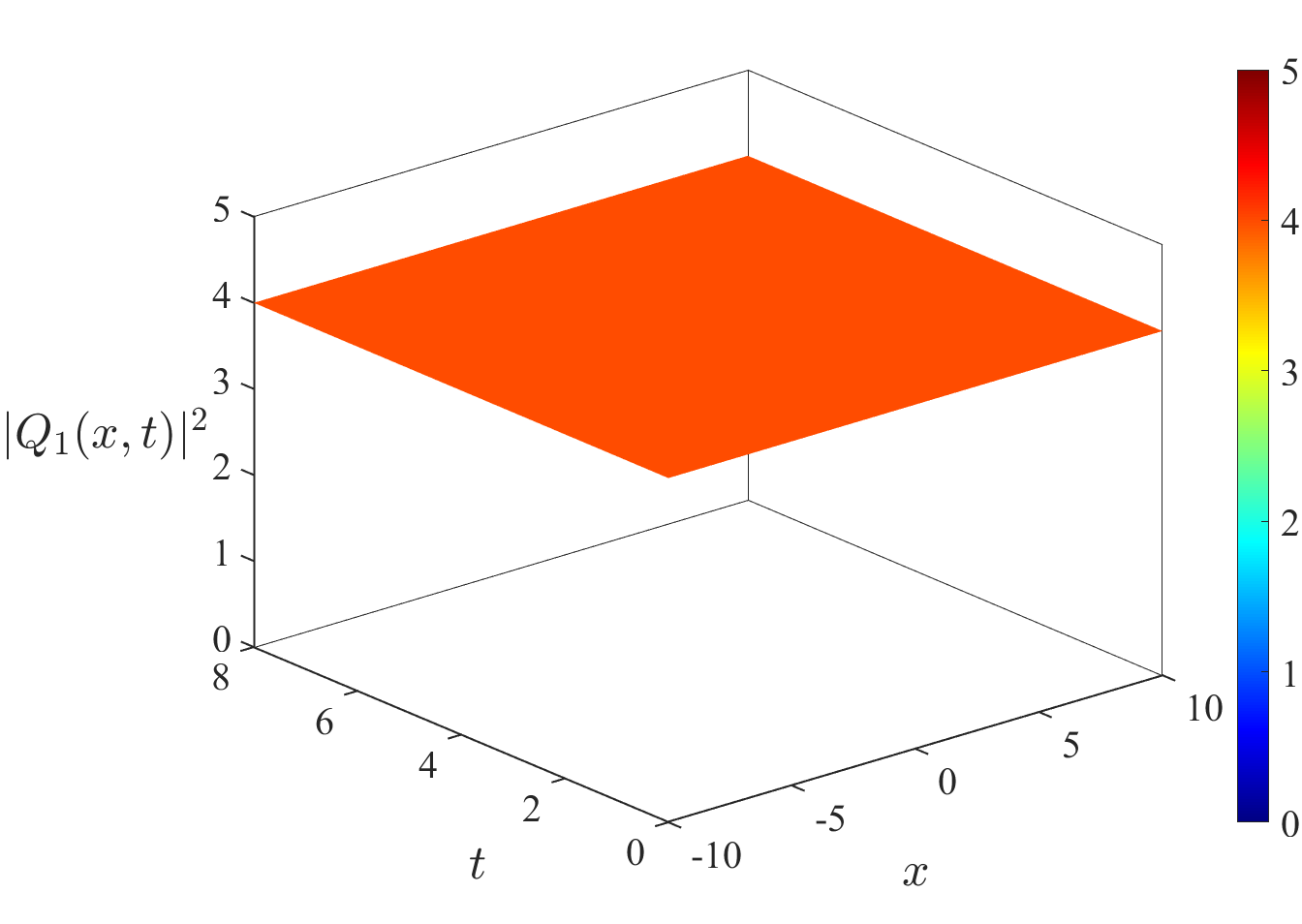}
		\end{minipage}
		\hfill
		\begin{minipage}[b]{0.495\linewidth}
			\centering
			\includegraphics[width=\linewidth]{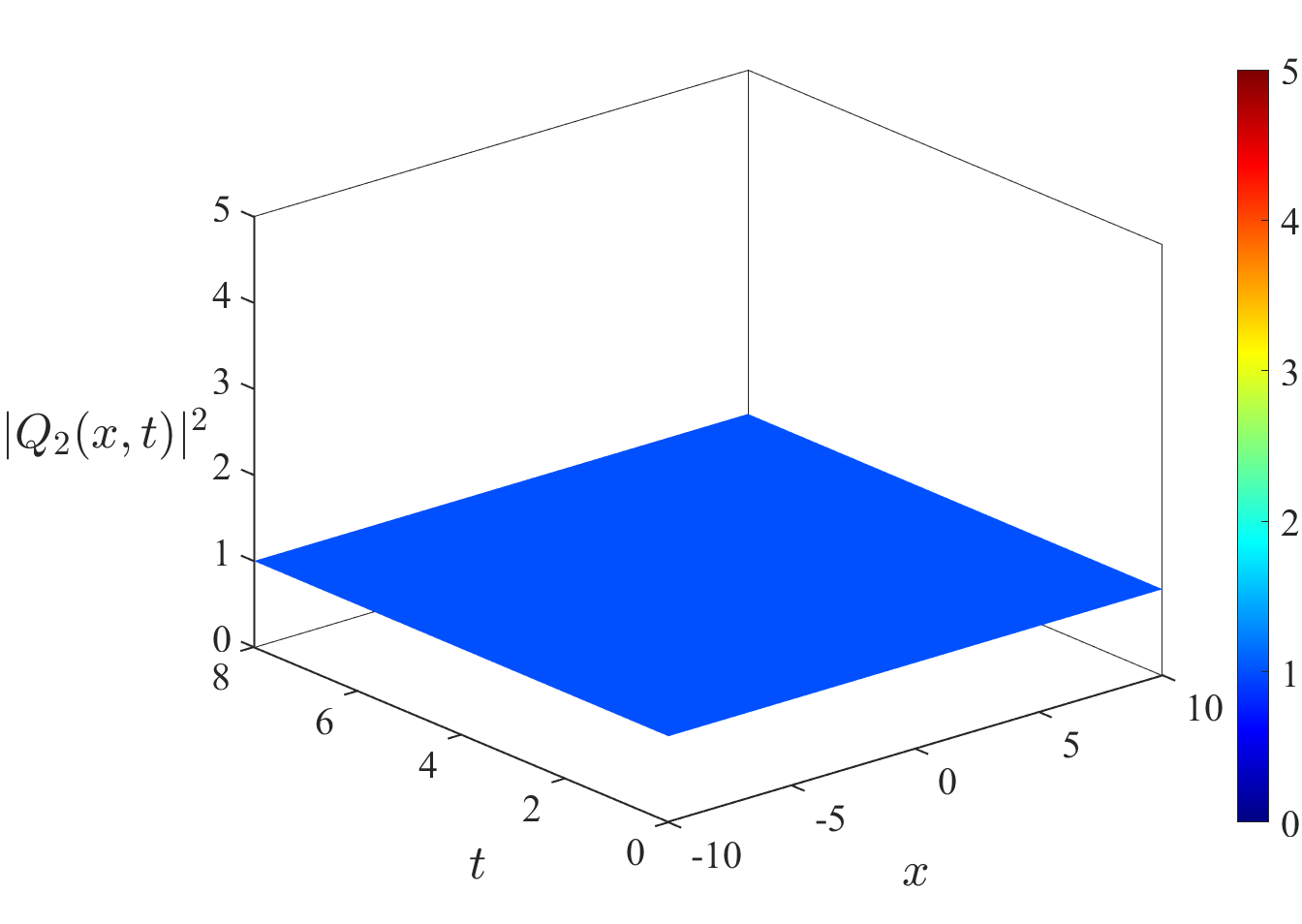}
		\end{minipage}
		\caption{
			The plane-wave solution in Eq.~\eqref{eq:multiple-root-normal-mode-complex-fields} associated with the double root $d=D_0=3$. The initial data are $Q_1(x,0)=2\mathrm e^{\mathrm iax}$ and
			$Q_2(x,0)=\mathrm e^{\mathrm iax}$, 
			with $a=\frac{3}{40}$ and $\gamma=\frac{31}{20}$.
		}
		\label{fig:casee-intensities}
	\end{figure}

	Fig.~\ref{fig:casee-intensities} presents the plane-wave solution of Eq.~\eqref{eq:lab-system}, where
	$P_4$ has a double root $d=3$.
	
	\subsubsection{Anharmonic periodic solutions}
	\label{subsec:double-root-global-reconstruction}
	Suppose that $P_4$ has a real double root $d$, two real
	simple roots $e_-<e_+$ and $d\notin[e_-,e_+]$, i.e.,
	\begin{equation}
		\label{eq:generic-double-root-factorization}
		P_4(\eta)=-\frac{(1-\gamma)^2}{4}
		(\eta-d)^2(\eta-e_-)(\eta-e_+),
		\qquad d\notin[e_-,e_+].
	\end{equation} 
	Excluding the plane-wave solution in Sec.~\ref{subsubsec:multiple-roots-relative-equilibria},
	we assume \(D_0\ne d\).
	The initial compatibility condition \(P_4(D_0)=D_{0,t}^2\geq0\)
	then implies that \(D_0\in[e_-,e_+]\).
	The corresponding solution is an anharmonic periodic solution.
	
    By continuity, the corresponding phase trajectory
    \((D(t),D_t(t))\) lies on the closed curve
    \[
    \Gamma_{\mathrm p}
     =\bigl\{(\eta,p)\in\mathbb R^2:
   e_-\leq\eta\leq e_+,\quad p^2=P_4(\eta)\bigr\}.
     \]
   To derive an explicit solution, we set
	\[
	m=\frac{e_-+e_+}{2},\qquad
	h=\frac{e_+-e_-}{2},\qquad
	R_{\mathrm p}=\sqrt{(d-e_-)(d-e_+)},\qquad
	\omega_{\mathrm p}=\frac{|1-\gamma|}{2}R_{\mathrm p},
	\]
	and introduce
	the transformation
	\[
	X(t)=\frac{1}{h}
	\left(m-d-\frac{R_{\mathrm p}^2}{D(t)-d}\right),
	\]
	which is well defined since \(d\notin[e_-,e_+]\).
	Using \(R_{\mathrm p}^2=(m-d)^2-h^2\) and
	Eq.~\eqref{eq:generic-double-root-factorization},
	we obtain
	\[
	X_t^2=\omega_{\mathrm p}^2(1-X^2).
	\]
	Thus 
	\[
	X(t)=\cos(2\theta(t)),\qquad
	\theta(t)=\theta_0+\frac{\omega_{\mathrm p}t}{2}.
	\]
	The initial angle \(\theta_0\in(-\frac{\pi}{2},\frac{\pi}{2}]\) is then determined
	by the initial data
	\((D_0,D_{0,t})\in\Gamma_{\mathrm p}\), i.e.,
	\begin{equation}
		\label{eq:periodic-initial-angle}
		\cos(2\theta_0)
		=\frac{m-d-R_{\mathrm p}^2/(D_0-d)}{h},
		\qquad
		\sin(2\theta_0)
		=-\frac{R_{\mathrm p}^2D_{0,t}}
		{h\omega_{\mathrm p}(D_0-d)^2}.
	\end{equation}
	
	\begin{theorem}
		\label{thm:double-root-periodic-dynamics}
		Under the above assumptions, the unique global
		real-analytic solution of
		Eq.~\eqref{eq:D-second-order-direct}
		with initial data $(D_0,D_{0,t})\in\Gamma_{\mathrm p}$ is
		\begin{equation}
			\label{eq:periodic-degenerate-solution}
			D(t)
			=d+\frac{R_{\mathrm p}^2}
			{m-d-h\cos\bigl(2\theta(t)\bigr)}.
		\end{equation}
		Its range and fundamental period are
		\[
		D(\mathbb R)=[e_-,e_+],\qquad
		T_{\mathrm p}=\frac{2\pi}{\omega_{\mathrm p}}
		=\frac{4\pi}{|1-\gamma|R_{\mathrm p}}.
		\]
	\end{theorem}
	
	\begin{proof}
		Considering $D_{0,t}^2=P_4(D_0)$ and
		$R_{\mathrm p}^2=(m-d)^2-h^2$, we obtain
		\[
		\left(\frac{m-d-R_{\mathrm p}^2/(D_0-d)}{h}\right)^2
		+
		\left(\frac{R_{\mathrm p}^2D_{0,t}}
		{h\omega_{\mathrm p}(D_0-d)^2}\right)^2
		=1.
		\]
		Thus, Eq.~\eqref{eq:periodic-initial-angle}
		determines $\theta_0$ uniquely modulo $\pi$.
		Since $|m-d|>h$, Eq.~\eqref{eq:periodic-degenerate-solution}
		defines a real-analytic function on $\mathbb R$.
		
		Differentiating Eq.~\eqref{eq:periodic-degenerate-solution},
		we can derive
		\[
		D_t
		=-\frac{h\omega_{\mathrm p}}{R_{\mathrm p}^2}
		(D-d)^2\sin\bigl(2\theta(t)\bigr).
		\]
		Evaluating $D$ and $D_t$ at $t=0$ and using
		Eq.~\eqref{eq:periodic-initial-angle}, we verify
		$D(0)=D_0$ and $D_t(0)=D_{0,t}$.
		Direct substitution shows that \(D_t^2=P_4(D)\).
		Differentiating this identity wherever $D_t\neq0$,
		we obtain $D_{tt}=\tfrac12P_{4,D}(D)$.
		By continuity, this equality across the isolated
		zeros of $D_t$ is extended to all of $\mathbb R$.
		Uniqueness for the second-order initial-value problem
		therefore shows that
		Eq.~\eqref{eq:periodic-degenerate-solution}
		gives the unique global solution with the known
		initial data.
		
		As $\theta$ increases from $0$ to $\pi$, $D$ decreases
		strictly from $e_+$ to $e_-$ and then increases strictly
		back to $e_+$.
		Thus $(D,D_t)$ traverses $\Gamma_{\mathrm p}$ exactly
		once, establishing the stated range and fundamental period.
	\end{proof}

    We now reconstruct the complex fields associated with
    the periodic solution \eqref{eq:periodic-degenerate-solution}.
    Since \(D(\mathbb R)=[e_-,e_+]\), the condition
    \(|D(t)|<I\) implies
    \begin{equation}
    	\label{eq:double-root-periodic-branch-assumptions}
    	[e_-,e_+]\subset(-I,I).
    \end{equation}
    Evaluating Eqs.~\eqref{eq:quartic-polynomial} and
    \eqref{eq:generic-double-root-factorization} at \(D=\pm I\),
    we obtain
    \begin{subequations}
    	\label{eq:double-root-endpoint-identities}
    	\begin{align}
    		64F(-I)^2
    		&=(1-\gamma)^2(I+d)^2(I+e_-)(I+e_+),\\
    		64F(I)^2
    		&=(1-\gamma)^2(I-d)^2(I-e_-)(I-e_+).
    	\end{align}
    \end{subequations}
    Since \(d\in(-I,I)\) and \([e_-,e_+]\subset(-I,I)\),
    it follows that \(F(-I)F(I)\ne0\).
	
	\begin{theorem}
		\label{thm:double-root-carrier-ivp}
		Suppose that the factorization in Eq.~\eqref{eq:generic-double-root-factorization} holds,
		with $(D_0,D_{0,t})\in\Gamma_{\mathrm p}$ and \(|D(t)|<I\).
		Then the unique global solution $(q_1,q_2)$ of
		Eq.~\eqref{eq:carrier-ode} with initial data
		\eqref{eq:initial-complex-data} is given by
		\begin{subequations}
			\label{eq:double-root-initial-value-solution}
			\begin{align}
				q_1(t)
				={}&r_{10}\mathrm e^{\mathrm i(\Phi_{10}
					+\Omega_{\mathrm d}t)}
				\frac{
					\alpha_1\cos\theta(t)
					+\mathrm i\varepsilon_{1,\mathrm p}\beta_1\sin\theta(t)}
				{
					\alpha_0\cos\theta(t)
					+\mathrm i\varepsilon_{0,\mathrm p}\beta_0\sin\theta(t)}
				\frac{
					\alpha_0\cos\theta_0
					+\mathrm i\varepsilon_{0,\mathrm p}\beta_0\sin\theta_0}
				{
					\alpha_1\cos\theta_0
					+\mathrm i\varepsilon_{1,\mathrm p}\beta_1\sin\theta_0},
				\\[2mm]
				q_2(t)
				={}&r_{20}\mathrm e^{\mathrm i(\Phi_{20}
					+\Omega_{\mathrm d}t)}
				\frac{
					\alpha_2\cos\theta(t)
					+\mathrm i\varepsilon_{2,\mathrm p}\beta_2\sin\theta(t)}
				{
					\alpha_0\cos\theta(t)
					-\mathrm i\varepsilon_{0,\mathrm p}\beta_0\sin\theta(t)}
				\frac{
					\alpha_0\cos\theta_0
					-\mathrm i\varepsilon_{0,\mathrm p}\beta_0\sin\theta_0}
				{
					\alpha_2\cos\theta_0
					+\mathrm i\varepsilon_{2,\mathrm p}\beta_2\sin\theta_0},
			\end{align}
		\end{subequations}
		where $\Omega_{\mathrm d}$ is defined in
		Eq.~\eqref{eq:multiple-root-common-frequency},
		\begin{subequations}
			\label{eq:double-root-signs}
			\begin{align}
				\varepsilon_{0,\mathrm p}
				&=\operatorname{sgn}\!\bigl((m-d)(1-\gamma)\bigr),\\
				\varepsilon_{1,\mathrm p}
				&=-\operatorname{sgn}\!\bigl((m-d)F(-I)\bigr),\\
				\varepsilon_{2,\mathrm p}
				&=\operatorname{sgn}\!\bigl((m-d)F(I)\bigr),
			\end{align}
		\end{subequations}
		and the positive coefficients
		\begin{subequations}
			\label{eq:double-root-mobius-coefficients}
			\begin{alignat}{2}
				\alpha_0&=\sqrt{|d-e_-|},
				&\quad
				\beta_0&=\sqrt{|d-e_+|},\\
				\alpha_1&=\sqrt{(I+e_+)|d-e_-|},
				&\quad
				\beta_1&=\sqrt{(I+e_-)|d-e_+|},\\
				\alpha_2&=\sqrt{(I-e_+)|d-e_-|},
				&\quad
				\beta_2&=\sqrt{(I-e_-)|d-e_+|}.
			\end{alignat}
		\end{subequations}
		Consequently,
		\begin{equation}
			\label{eq:reconstructed-laboratory-fields_2}
			Q_j(x,t)=q_j(t)\mathrm e^{\mathrm iax},
			\qquad j=1,2,
		\end{equation}
		gives a global solution of
		Eq.~\eqref{eq:lab-system}.
	\end{theorem}
	\begin{proof}
		For arbitrary $A,B>0$ and $\varepsilon\in\{-1,1\}$,
		we set
		$f(t)=A\cos\theta(t)
		+\mathrm i\varepsilon B\sin\theta(t)$.
		Then
		\[
		|f(t)|^2
		=A^2\cos^2\theta(t)+B^2\sin^2\theta(t)
		\geq\min\{A^2,B^2\}>0.
		\]
		Thus all numerator and denominator factors in
		Eq.~\eqref{eq:double-root-initial-value-solution}
		are nonzero for real $t$, and Eqs.~\eqref{eq:double-root-initial-value-solution} define
		global real-analytic functions. 
		With Eq.~\eqref{eq:double-root-mobius-coefficients},
		we rewrite Eq.~\eqref{eq:periodic-degenerate-solution} as
		\[
		D(t)=
		\frac{
			e_+\alpha_0^2\cos^2\theta(t)
			+e_-\beta_0^2\sin^2\theta(t)}
		{\alpha_0^2\cos^2\theta(t)
			+\beta_0^2\sin^2\theta(t)}.
		\]
		Using this identity and
		$r_{10}^2=(I+D_0)/2$, $r_{20}^2=(I-D_0)/2$,
		we obtain
		\begin{equation*}
			\label{eq:double-root-ivp-intensities}
			|q_1(t)|^2=\frac{I+D(t)}{2},\qquad
			|q_2(t)|^2=\frac{I-D(t)}{2}.
		\end{equation*}
		
		To verify the phase derivatives, we differentiate $f$ and obtain
		\[
		f_t=\frac{\omega_{\mathrm p}}{2}
		\left(
		-A\sin\theta(t)
		+\mathrm i\varepsilon B\cos\theta(t)
		\right). 
		\]
		Hence
		\[
		\operatorname{Im}\frac{f_t}{f}
		=
		\frac{\operatorname{Im}(\overline f\,f_t)}{|f|^2}
		=
		\frac{\varepsilon\omega_{\mathrm p}AB}
		{2\left(
			A^2\cos^2\theta(t)+B^2\sin^2\theta(t)
			\right)}.
		\]
		Combined with Eqs.~\eqref{eq:double-root-endpoint-identities}
		and~\eqref{eq:double-root-signs}, this yields
		\begin{equation*}
			\label{eq:double-root-profile-phase-identities}
			\begin{aligned}
				\operatorname{Im}\frac{q_{1,t}}{q_1}
				&=\Omega_{\mathrm d}-(D-d)
				\left[\frac{2F(-I)}{(I+d)(I+D)}
				+\frac{1-\gamma}{4}\right]
				=\varpi_1(D),\\
				\operatorname{Im}\frac{q_{2,t}}{q_2}
				&=\Omega_{\mathrm d}+(D-d)
				\left[\frac{2F(I)}{(I-d)(I-D)}
				+\frac{1-\gamma}{4}\right]
				=\varpi_2(D),
			\end{aligned}
		\end{equation*}
		where $\varpi_j$ are defined in
		Eq.~\eqref{eq:phase-velocity-functions}.
		Evaluating the formulas at $t=0$, we obtain
		$q_j(0)=r_{j0}\mathrm e^{\mathrm i\Phi_{j0}}$ $(j=1,2)$.
		By Theorem~\ref{thm:double-root-periodic-dynamics},
		$D$ satisfies Eq.~\eqref{eq:D-second-order-direct} with the initial data $(D_0,D_{0,t})$ and has range $[e_-,e_+]\subset(-I,I)$.
		Accordingly, Theorem~\ref{thm:global-complex-reconstruction} implies that $q_1$ and $q_2$ give the unique global solution of the reduced system.
		
		Finally, the reduction in
		Sec.~\ref{subsec:carrier-reduction} implies that
		the fields $Q_j$ defined in
		Eq.~\eqref{eq:reconstructed-laboratory-fields_2}
		satisfy Eq.~\eqref{eq:lab-system}.
	\end{proof}
	
\begin{figure}[H]
		\centering
		\begin{minipage}[b]{0.495\linewidth}
			\centering
			\includegraphics[width=\linewidth]{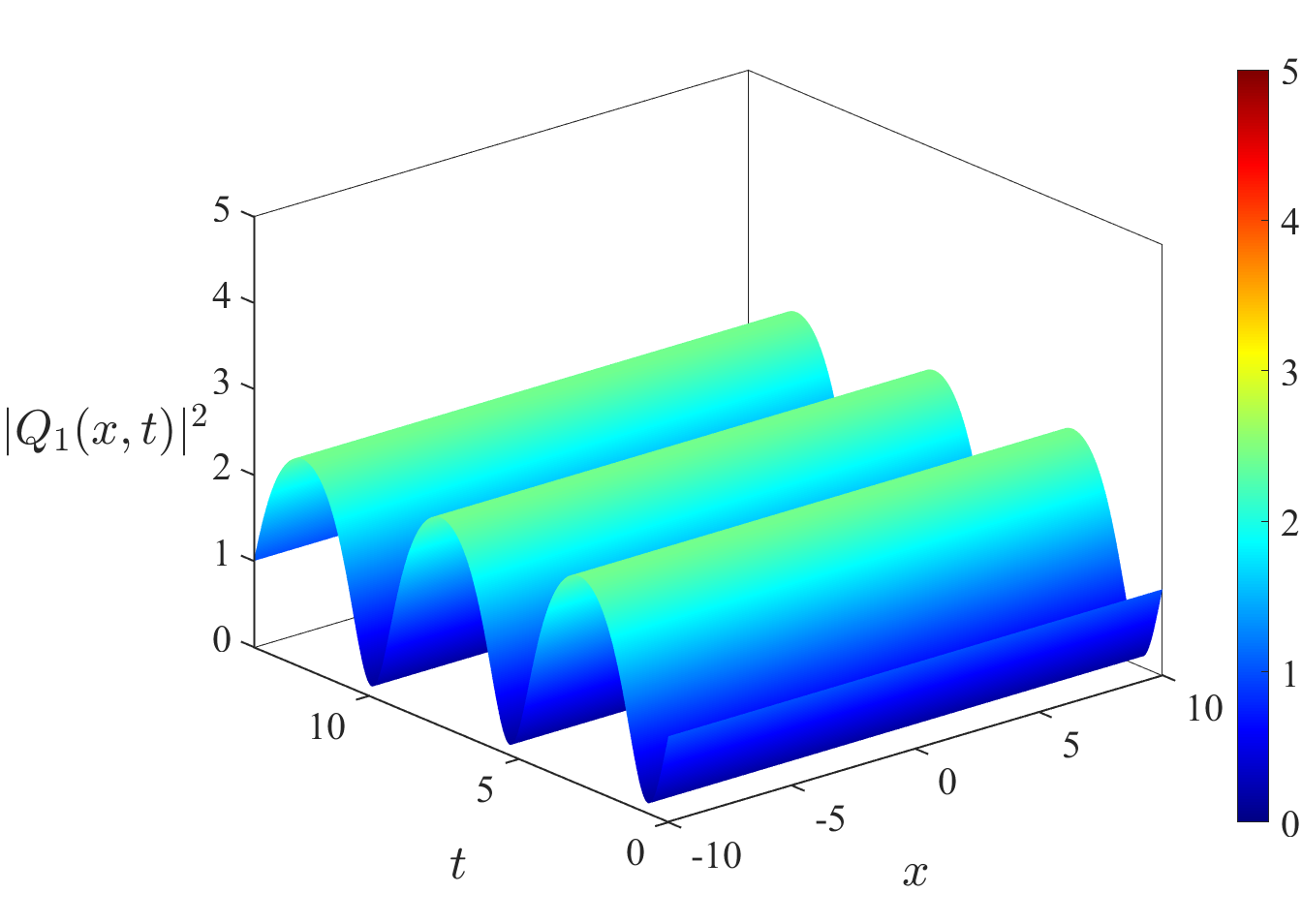}
		\end{minipage}
		\hfill
		\begin{minipage}[b]{0.495\linewidth}
			\centering
			\includegraphics[width=\linewidth]{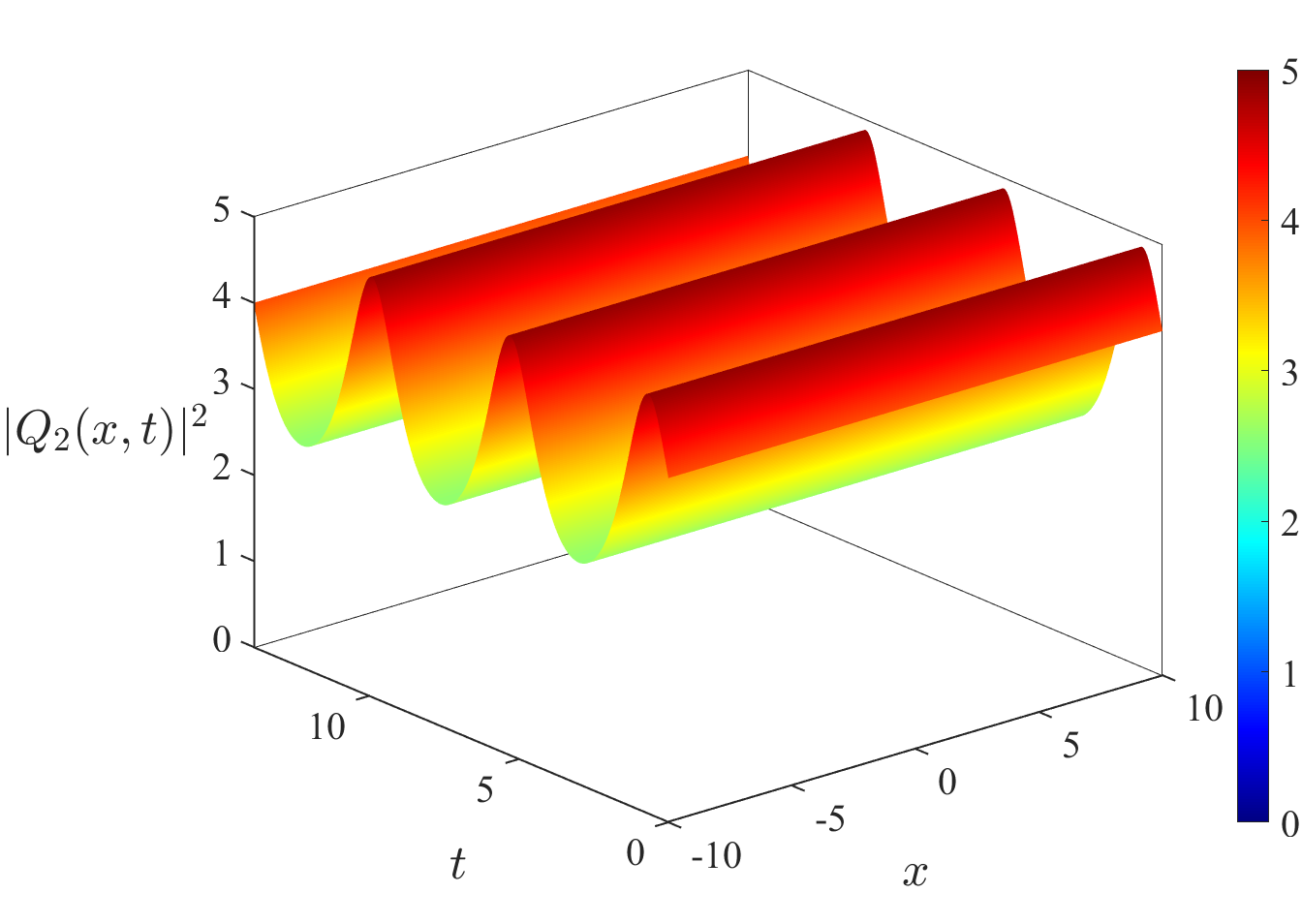}
		\end{minipage}
		\caption{
			The anharmonic periodic solution from Eq.~\eqref{eq:double-root-initial-value-solution}, where the double root $d=3$ satisfies $d>e_+$. The initial data are
			$Q_1(x,0)=\mathrm e^{\mathrm iax}$ and
			$Q_2(x,0)=2\mathrm e^{\mathrm i\arccos(71/80)}\mathrm e^{\mathrm iax}$, 
			with
			$a=\frac{3}{40}$ and $\gamma=\frac{31}{20}$.
		}
		\label{fig:case3-intensities}
	\end{figure}

\begin{figure}[H]
		\centering
		\includegraphics[width=0.85\linewidth,height=6cm]{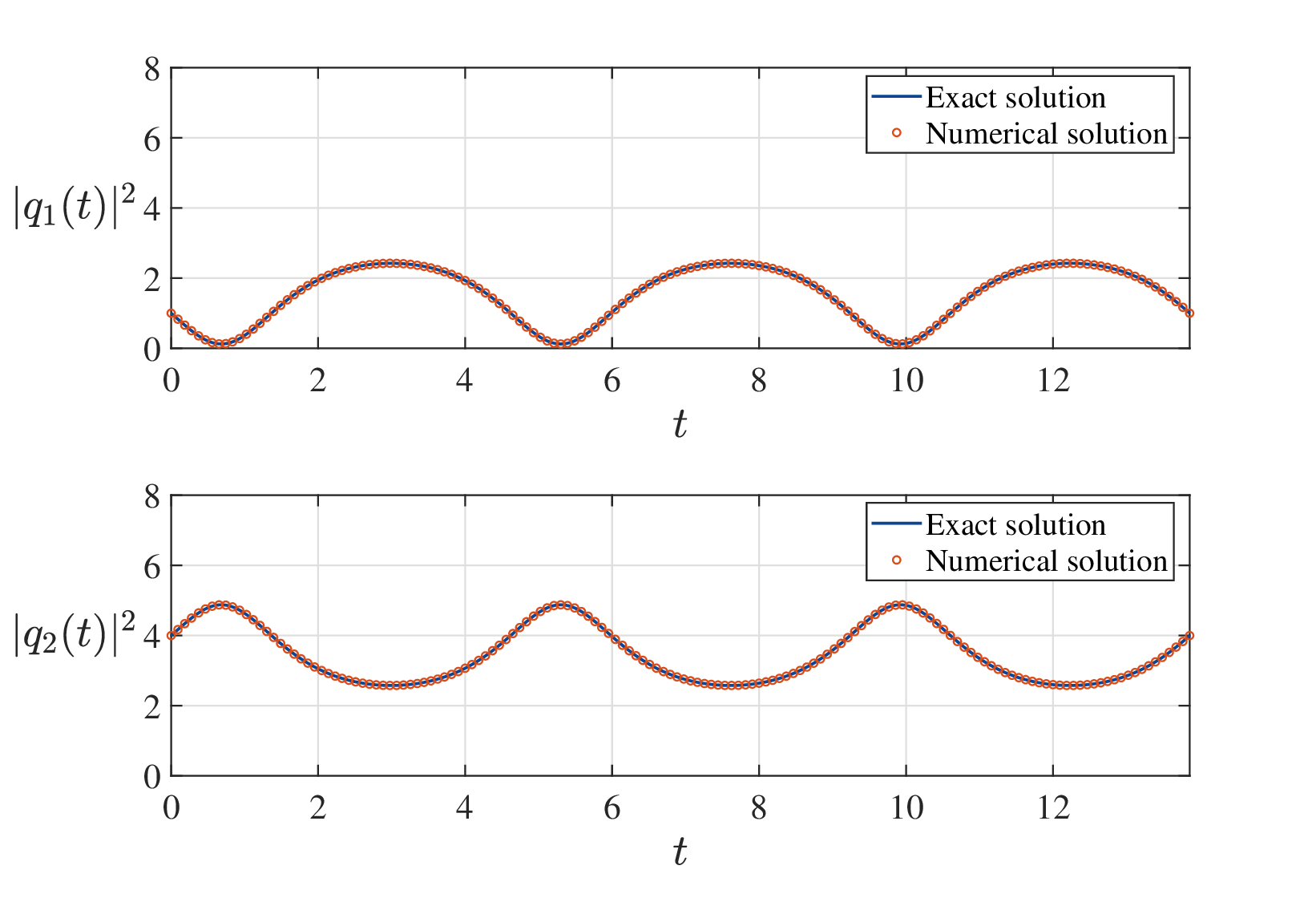}
		\caption{
		Comparison of exact and numerical intensities using the same parameters and initial data as in Fig.~\ref{fig:case3-intensities}.
		Solid curves show the exact intensities obtained from Eq.~\eqref{eq:double-root-initial-value-solution}, and open circles show the numerical intensities obtained by integrating Eq.~\eqref{eq:carrier-ode}.
		}
		\label{fig:case3-comparison}
	\end{figure}

	Fig.~\ref{fig:case3-intensities} presents an anharmonic periodic solution of System~\eqref{eq:lab-system}.
	$P_4$ has a double root $d=3$ and two simple roots
	\[
	e_-=\frac{-27-8\sqrt{10}}{11}
	<e_+=\frac{-27+8\sqrt{10}}{11}.
	\]
	The initial data satisfy $D_0=-3\in(e_-,e_+)$. Fig.~\ref{fig:case3-comparison} compares the analytical
	intensities from Eq.~\eqref{eq:double-root-initial-value-solution}
	with the numerical solution of Eq.~\eqref{eq:carrier-ode}
	for the same initial data. The analytical and numerical solutions agree closely.

	\subsubsection{Time-localized exponential dark soliton solutions}
		In this section, we assume 
		\begin{equation}
			\label{eq:generic-double-root-factorization2}
			P_4(\eta)=-\frac{(1-\gamma)^2}{4}
			(\eta-d)^2(\eta-e_-)(\eta-e_+),
			\qquad d\in(e_-,e_+).
		\end{equation} 
		If $D_0=d$, we obtain the plane-wave solution discussed in
		Sec.~\ref{subsubsec:multiple-roots-relative-equilibria}.
		Compatible initial data $(D_0,D_{0,t})$ with
		$D_0\in[e_-,d)\cup(d,e_+]$ generate time-localized exponential soliton solutions, whose phase-plane trajectories are 
		homoclinic. 
		
		Removing the equilibrium $(d,0)$ from the real energy
		curve $p^2=P_4(\eta)$ leaves two connected components:
		\[
		\begin{aligned}
			\Gamma_+
			&=\bigl\{(\eta,p)\in\mathbb R^2:
			d<\eta\leq e_+,\;
			p^2=P_4(\eta)\bigr\},\\
			\Gamma_-
			&=\bigl\{(\eta,p)\in\mathbb R^2:
			e_-\leq\eta<d,\;
			p^2=P_4(\eta)\bigr\}.
		\end{aligned}
		\]
		We set
		\[
		R_{\mathrm h}=\sqrt{(d-e_-)(e_+-d)},\qquad
		\omega_{\mathrm h}=\frac{|1-\gamma|}{2}R_{\mathrm h},
		\]
		and write $e_1=e_+$ and $e_{-1}=e_-$.
		For $(D_0,D_{0,t})\in\Gamma_\nu$, $\nu\in\{-1,1\}$,
		we define
		\begin{equation}
			\label{eq:homoclinic-initial-coordinate}
			\zeta_0
			=-\frac{(d-e_{-\nu})D_{0,t}}
			{\omega_{\mathrm h}(D_0-d)(D_0-e_{-\nu})},
			\qquad
			\zeta(t)
			=\frac{\zeta_0+\tanh(\omega_{\mathrm h}t/2)}
			{1+\zeta_0\tanh(\omega_{\mathrm h}t/2)}.
		\end{equation}
	\begin{theorem}
		\label{thm:double-root-homoclinic-dynamics}
		Under the above assumptions, the unique global
		real-analytic solutions of
		Eq.~\eqref{eq:D-second-order-direct}
		with initial data $(D_0,D_{0,t})\in\Gamma_\nu$ are
		\begin{subequations}
			\label{eq:double-root-homoclinic-solutions}
			\begin{align}
				D_+(t)
				&=d+\frac{R_{\mathrm h}^2(1-\zeta(t)^2)}
				{(d-e_-)+(e_+-d)\zeta(t)^2},
				\qquad \nu=1,
				\label{eq:right-homoclinic-solution}\\
				D_-(t)
				&=d-\frac{R_{\mathrm h}^2(1-\zeta(t)^2)}
				{(e_+-d)+(d-e_-)\zeta(t)^2},
				\qquad \nu=-1.
				\label{eq:left-homoclinic-solution}
			\end{align}
		\end{subequations}
		These solutions have ranges
		\[
		D_+(\mathbb R)=(d,e_+],\qquad
		D_-(\mathbb R)=[e_-,d).
		\]
		Both orbits are homoclinic to $(d,0)$:
		\[
		\lim_{t\to\pm\infty}
		\bigl(D_\nu(t),D_{\nu,t}(t)\bigr)=(d,0).
		\]
		Moreover,
		\begin{equation}
			\label{eq:homoclinic-exponential-rate}
			|D_\nu(t)-d|\sim
			\frac{4R_{\mathrm h}^2}{e_+-e_-}
			\begin{cases}
				\dfrac{1-\zeta_0}{1+\zeta_0}
				\mathrm e^{-\omega_{\mathrm h}t},
				& t\to+\infty,\\[2mm]
				\dfrac{1+\zeta_0}{1-\zeta_0}
				\mathrm e^{\omega_{\mathrm h}t},
				& t\to-\infty.
			\end{cases}
		\end{equation}
	\end{theorem}
	
	\begin{proof}
		Using $D_{0,t}^2=P_4(D_0)$ in
		Eq.~\eqref{eq:homoclinic-initial-coordinate},
		we get $|\zeta_0|<1$.
		Hence $\zeta$ is real analytic on $\mathbb R$, with $|\zeta(t)|<1$.
		Since $e_-<d<e_+$, the denominators in
		Eq.~\eqref{eq:double-root-homoclinic-solutions}
		are positive, so $D_\nu$ is real analytic on $\mathbb R$.
		Evaluating Eq.~\eqref{eq:double-root-homoclinic-solutions}
		at $t=0$ and using
		Eq.~\eqref{eq:homoclinic-initial-coordinate}
		and $D_{0,t}^2=P_4(D_0)$,
		we obtain $D_\nu(0)=D_0$. 
		Differentiating Eq.~\eqref{eq:double-root-homoclinic-solutions},
		we obtain
		\begin{equation}
			\label{eq:homoclinic-scalar-derivative}
			D_{\nu,t}
			=-\omega_{\mathrm h}\zeta
			\frac{(D_\nu-d)(D_\nu-e_{-\nu})}
			{d-e_{-\nu}},
		\end{equation}
		which gives $D_{\nu,t}(0)=D_{0,t}$.
		By direct substitution, it is verified that
		$D_{\nu,t}^{\,2}=P_4(D_\nu)$.
		Differentiating this identity wherever $D_{\nu,t}\neq0$,
		we obtain $D_{\nu,tt}=\tfrac12P_{4,D}(D_\nu)$.
		By continuity, this equality across the isolated
		zero of $D_{\nu,t}$ is extended to all of $\mathbb R$.
		Uniqueness for the second-order initial-value problem
		therefore shows that
		Eq.~\eqref{eq:double-root-homoclinic-solutions}
		gives the unique global solution with the given
		initial data.
		
		As $\zeta$ increases strictly from $-1$ to $1$,
		we obtain the stated ranges from
		Eq.~\eqref{eq:double-root-homoclinic-solutions}.
		Taking $t\to\pm\infty$ in
		Eqs.~\eqref{eq:double-root-homoclinic-solutions}
		and~\eqref{eq:homoclinic-scalar-derivative}, we have
		\[
		(D_\nu(t),D_{\nu,t}(t))\to(d,0),
		\]
		and thus both orbits are homoclinic to $(d,0)$.
		
		Finally, using Eq.~\eqref{eq:homoclinic-initial-coordinate},
		we get
		\[
		1-\zeta(t)^2
		=
		\frac{(1-\zeta_0^2)
			\operatorname{sech}^2(\omega_{\mathrm h}t/2)}
		{\bigl(1+\zeta_0\tanh(\omega_{\mathrm h}t/2)\bigr)^2}.
		\]
		Substituting this identity into
		Eq.~\eqref{eq:double-root-homoclinic-solutions}
		and noting that both denominators tend to $e_+-e_-$
		as $t\to\pm\infty$,
		we obtain Expression~\eqref{eq:homoclinic-exponential-rate}.
	\end{proof}
	
	For the reconstruction of the homoclinic solutions
	in Theorem~\ref{thm:double-root-homoclinic-dynamics}, we consider
     $(D_0,D_{0,t})\in\Gamma_+\cup\Gamma_-$, set
	$\nu=\operatorname{sgn}(D_0-d)\in\{-1,1\}$, and 
    let $D=D_\nu$ be defined by Eq.~\eqref{eq:double-root-homoclinic-solutions}.
	
	\begin{theorem}
		\label{thm:homoclinic-double-root-carrier-ivp}
		Suppose that the factorization in Eq.~\eqref{eq:generic-double-root-factorization2} holds,
		with $(D_0,D_{0,t})\in\Gamma_+\cup\Gamma_-$ and \(|D(t)|<I\).
		Then the unique global solution $(q_1,q_2)$ of
		Eq.~\eqref{eq:carrier-ode} with initial data
		\eqref{eq:initial-complex-data} is given by
		\begin{subequations}
			\label{eq:homoclinic-carrier-solution}
			\begin{align}
				q_1(t)
				={}&r_{10}\mathrm e^{\mathrm i(\Phi_{10}
					+\Omega_{\mathrm d}t)}
				\frac{
					\alpha_{1,\nu}
					+\mathrm i\varepsilon_{1,\nu}\beta_{1,\nu}\zeta(t)}
				{
					\alpha_{0,\nu}
					+\mathrm i\varepsilon_{0,\nu}\beta_{0,\nu}\zeta(t)}
				\frac{
					\alpha_{0,\nu}
					+\mathrm i\varepsilon_{0,\nu}\beta_{0,\nu}\zeta_0}
				{
					\alpha_{1,\nu}
					+\mathrm i\varepsilon_{1,\nu}\beta_{1,\nu}\zeta_0},
				\\[2mm]
				q_2(t)
				={}&r_{20}\mathrm e^{\mathrm i(\Phi_{20}
					+\Omega_{\mathrm d}t)}
				\frac{
					\alpha_{2,\nu}
					+\mathrm i\varepsilon_{2,\nu}\beta_{2,\nu}\zeta(t)}
				{
					\alpha_{0,\nu}
					-\mathrm i\varepsilon_{0,\nu}\beta_{0,\nu}\zeta(t)}
				\frac{
					\alpha_{0,\nu}
					-\mathrm i\varepsilon_{0,\nu}\beta_{0,\nu}\zeta_0}
				{
					\alpha_{2,\nu}
					+\mathrm i\varepsilon_{2,\nu}\beta_{2,\nu}\zeta_0},
			\end{align}
		\end{subequations}
		with
		\begin{equation}
			\label{eq:homoclinic-carrier-asymptotic-intensities}
			\lim_{t\to\pm\infty}|q_1(t)|^2=\frac{I+d}{2},
			\qquad
			\lim_{t\to\pm\infty}|q_2(t)|^2=\frac{I-d}{2},
		\end{equation}
		where $\Omega_{\mathrm d}$ is defined in
		Eq.~\eqref{eq:multiple-root-common-frequency} and
		\begin{equation}
			\label{eq:homoclinic-signs}
			\varepsilon_{0,\nu}=\nu\,\operatorname{sgn}(1-\gamma),\qquad
			\varepsilon_{1,\nu}=-\nu\,\operatorname{sgn}F(-I),\qquad
			\varepsilon_{2,\nu}=\nu\,\operatorname{sgn}F(I),
		\end{equation}
		together with the following coefficients
		\begin{equation}
			\label{eq:homoclinic-mobius-coefficients}
			\begin{aligned}
				\alpha_{0,\nu}
				&=\sqrt{|e_{-\nu}-d|},
				&
				\beta_{0,\nu}
				&=\sqrt{|e_\nu-d|},\\
				\alpha_{1,\nu}
				&=\sqrt{(I+e_\nu)|e_{-\nu}-d|},
				&
				\beta_{1,\nu}
				&=\sqrt{(I+e_{-\nu})|e_\nu-d|},\\
				\alpha_{2,\nu}
				&=\sqrt{(I-e_\nu)|e_{-\nu}-d|},
				&
				\beta_{2,\nu}
				&=\sqrt{(I-e_{-\nu})|e_\nu-d|}.
			\end{aligned}
		\end{equation}
		Consequently,
		\begin{equation}
			\label{eq:reconstructed-laboratory-fields_3}
			Q_j(x,t)=q_j(t)\mathrm e^{\mathrm iax},
			\qquad j=1,2,
		\end{equation}
		gives a global solution for
		Eq.~\eqref{eq:lab-system}.
	\end{theorem}
	
\begin{figure}[H]
		\centering
		\begin{minipage}[b]{0.495\linewidth}
			\centering
			\includegraphics[width=\linewidth]{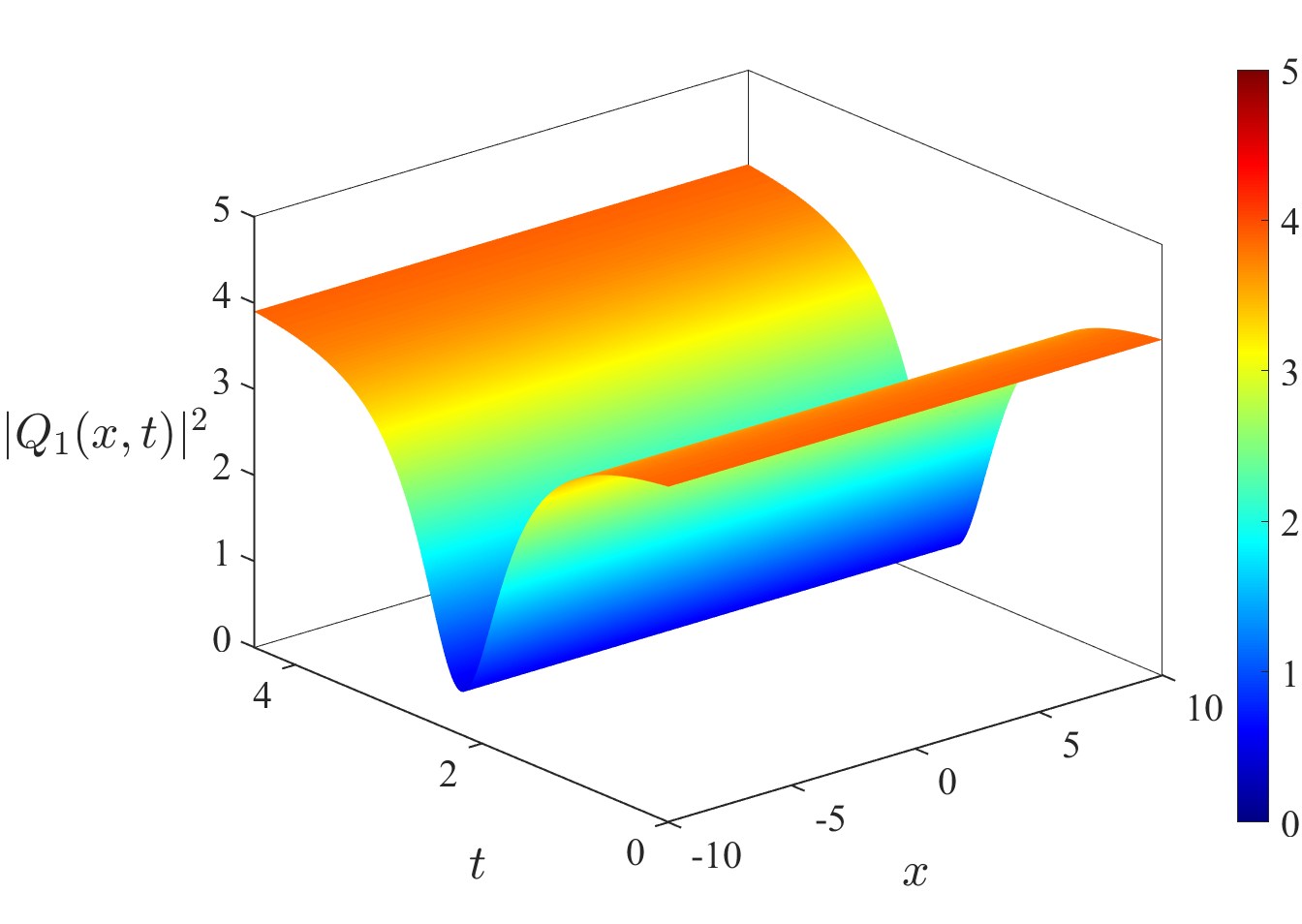}
		\end{minipage}
		\hfill
		\begin{minipage}[b]{0.495\linewidth}
			\centering
			\includegraphics[width=\linewidth]{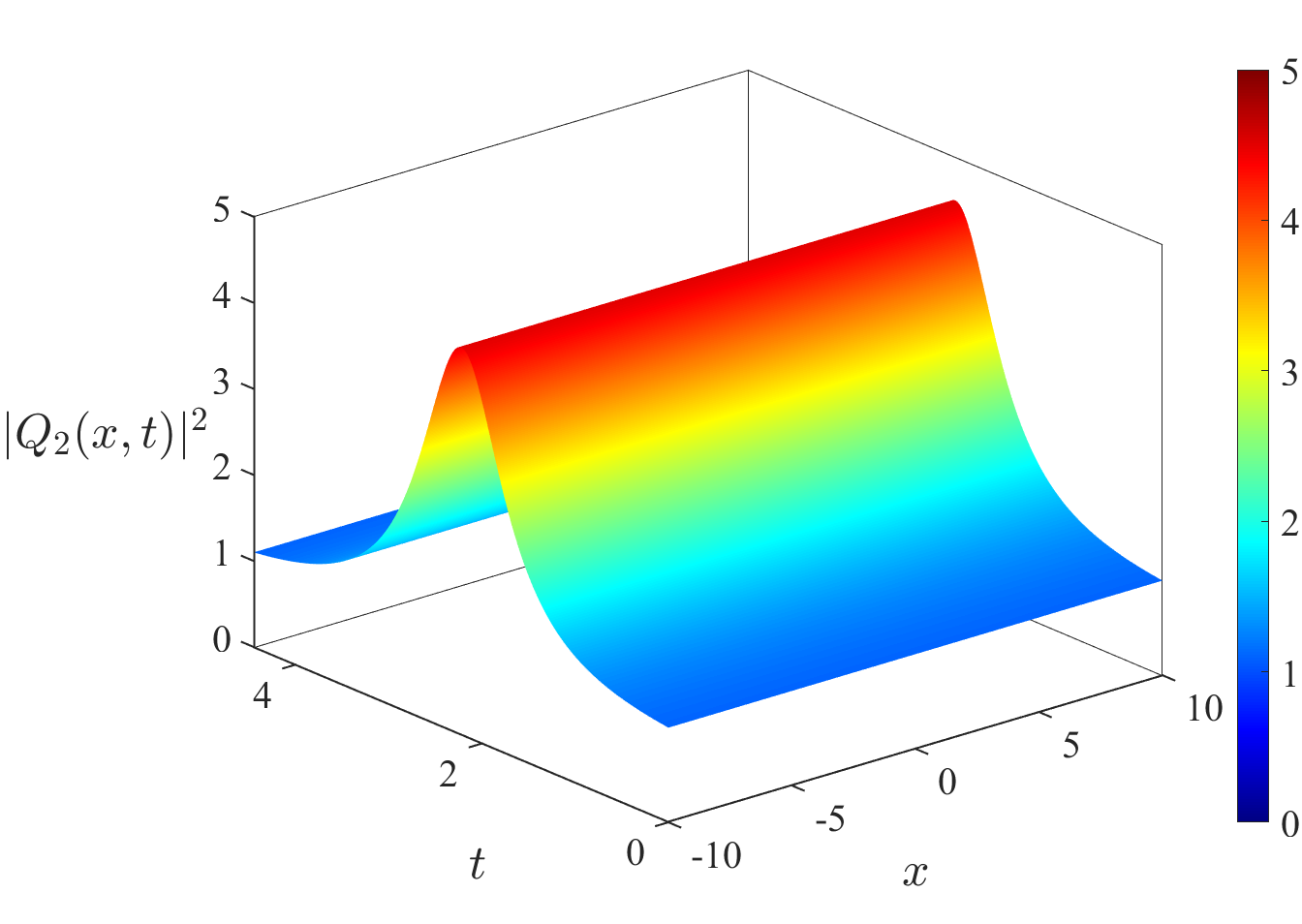}
		\end{minipage}
		\caption{
			The time-localized exponential dark soliton solution obtained from Eq.~\eqref{eq:homoclinic-carrier-solution} with $\nu=-1$. The initial data are
		    $Q_1(x,0)=\sqrt{39/10}\,\mathrm e^{\mathrm iax}$ and
			$Q_2(x,0)=\sqrt{11/10}\,
			\mathrm e^{\mathrm i\arctan(\sqrt{51}/207)}\mathrm e^{\mathrm iax}$,
			with $a=\frac34$ and $\gamma=2$.
		}
		\label{fig:case4-intensities}
	\end{figure}

\begin{figure}[H]
		\centering
		\includegraphics[width=0.85\linewidth,height=6cm]{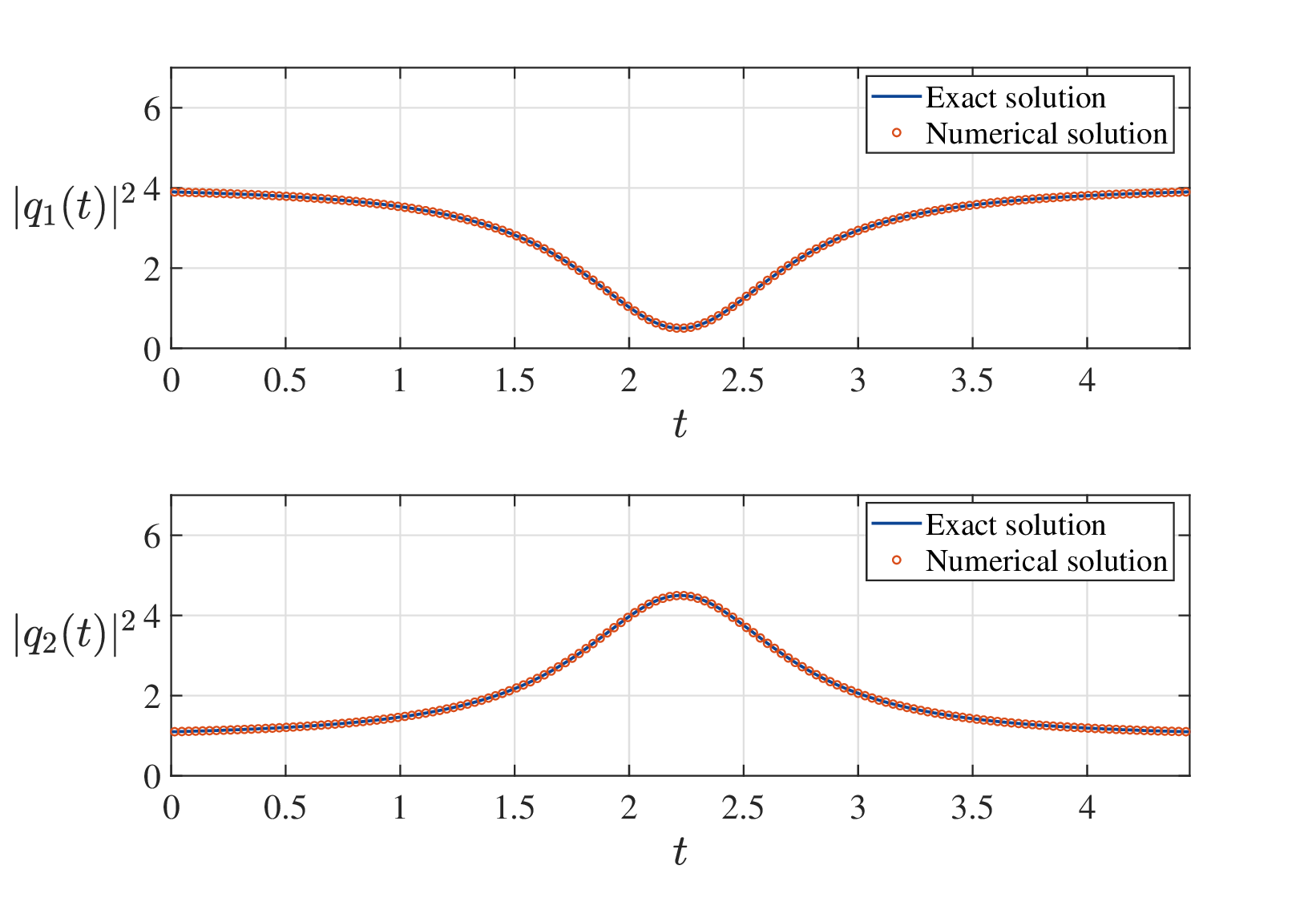}
		\caption{
			Comparison of exact and numerical intensities using the same parameters and initial data as in Fig.~\ref{fig:case4-intensities}.
			Solid curves show the exact intensities obtained from Eq.~\eqref{eq:homoclinic-carrier-solution} with $\nu=-1$, and open circles show the numerical intensities obtained by integrating Eq.~\eqref{eq:carrier-ode}.
		}
		\label{fig:case4-comparison}
	\end{figure}

	\begin{proof}
		Since $e_\nu\in(-I,I)$ and $e_{-\nu}\in[-I,I]$,
		Eq.~\eqref{eq:homoclinic-mobius-coefficients} gives
		\[
		\alpha_{j,\nu}>0,\qquad \beta_{j,\nu}\geq0,
		\qquad j=0,1,2.
		\]
		Since $\zeta$ is real analytic on $\mathbb R$ and
		\[
		|A+\mathrm i\varepsilon B\zeta|^2
		=A^2+\varepsilon^2 B^2\zeta^2>0
		\]
		for $A>0$, $B\geq0$ and
		$\varepsilon\in\{-1,0,1\}$,
		Eq.~\eqref{eq:homoclinic-carrier-solution}
		defines global real-analytic functions
		$q_1$ and $q_2$ on $\mathbb R$.
		With the coefficients in
		Eq.~\eqref{eq:homoclinic-mobius-coefficients},
		we rewrite Eq.~\eqref{eq:double-root-homoclinic-solutions} as
		\begin{equation}
			\label{eq:homoclinic-weighted-scalar-solution}
				D(t)
				=\frac{e_\nu\alpha_{0,\nu}^2
					+e_{-\nu}\beta_{0,\nu}^2\zeta(t)^2}
				{\alpha_{0,\nu}^2+\beta_{0,\nu}^2\zeta(t)^2}=d+\nu\frac{R_{\mathrm h}^2(1-\zeta(t)^2)}
				{\alpha_{0,\nu}^2+\beta_{0,\nu}^2\zeta(t)^2}.
		\end{equation}
		Using Eq.~\eqref{eq:homoclinic-mobius-coefficients}
		and the initial relations
		$r_{10}^2=(I+D_0)/2$, $r_{20}^2=(I-D_0)/2$,
		one can obtain
		\begin{equation}
			\label{eq:homoclinic-carrier-intensities}
			|q_1(t)|^2=\frac{I+D(t)}{2},\qquad
			|q_2(t)|^2=\frac{I-D(t)}{2}.
		\end{equation}
		
		To verify the phase derivatives, we use the identity
	\[
	\operatorname{Im}
	\frac{\mathrm i\varepsilon B\zeta_t}
	{A+\mathrm i\varepsilon B\zeta}
	=
	\frac{\varepsilon AB\zeta_t}
	{A^2+\varepsilon^2B^2\zeta^2},
	\]
	 where $\zeta_t=\frac{\omega_{\mathrm h}}2(1-\zeta^2)$.
		Applying this identity to
		Eq.~\eqref{eq:homoclinic-carrier-solution}
		and using Eqs.~\eqref{eq:homoclinic-weighted-scalar-solution},
		\eqref{eq:homoclinic-signs} and
		\eqref{eq:double-root-endpoint-identities},
		we obtain
		\begin{equation*}
			\label{eq:homoclinic-profile-phase-identities}
			\begin{aligned}
				\operatorname{Im}\frac{q_{1,t}}{q_1}
				&=\Omega_{\mathrm d}-(D-d)
				\left[\frac{2F(-I)}{(I+d)(I+D)}
				+\frac{1-\gamma}{4}\right]
				=\varpi_1(D),\\
				\operatorname{Im}\frac{q_{2,t}}{q_2}
				&=\Omega_{\mathrm d}+(D-d)
				\left[\frac{2F(I)}{(I-d)(I-D)}
				+\frac{1-\gamma}{4}\right]
				=\varpi_2(D),
			\end{aligned}
		\end{equation*}
		where $\varpi_j$'s are defined in
		Eq.~\eqref{eq:phase-velocity-functions}.
		Evaluating Eq.~\eqref{eq:homoclinic-carrier-solution}
		at $t=0$, we obtain
		$q_j(0)=r_{j0}\mathrm e^{\mathrm i\Phi_{j0}}$ $(j=1,2)$.
		By Theorem~\ref{thm:double-root-homoclinic-dynamics},
		$D$ satisfies Eq.~\eqref{eq:D-second-order-direct}
		with the initial data $(D_0,D_{0,t})$ and
		$|D(t)|<I$ for all $t\in\mathbb R$.
		Thus, Theorem~\ref{thm:global-complex-reconstruction}
		implies that $q_1$ and $q_2$ give the unique global
		solution of the reduced system.
		Since $D(t)\to d$ as $t\to\pm\infty$,
		Eq.~\eqref{eq:homoclinic-carrier-intensities} gives
		Eq.~\eqref{eq:homoclinic-carrier-asymptotic-intensities}.
		
		Furthermore, the reduction in
		Sec.~\ref{subsec:carrier-reduction} implies that
		the fields $Q_j$ defined in
		Eq.~\eqref{eq:reconstructed-laboratory-fields_3}
		satisfy Eq.~\eqref{eq:lab-system}.
	\end{proof}
	Fig.~\ref{fig:case4-intensities} demonstrates a time-localized dark soliton solution of Eq.~\eqref{eq:lab-system}.
	$P_4$ has a double root $d=3$ and two simple roots $e_\pm=\pm4$.
	The initial value $D_0=14/5$ selects the left homoclinic branch,
	with $D(\mathbb R)=[-4,3)$.
	The background intensities approach the values $4$ and $1$,
	respectively, at an exponential rate as $t\to\pm\infty$.
	Fig.~\ref{fig:case4-comparison} compares the analytical
	intensities from Eq.~\eqref{eq:homoclinic-carrier-solution}
	with the numerical solution of Eq.~\eqref{eq:carrier-ode}
	for the same initial data, showing close agreement over the
	time interval shown.
	
	\subsubsection{Time-localized dark algebraic soliton solutions}
	\label{subsec:triple-root-algebraic-separatrix}	
	Suppose that $P_4$ has a real triple root $d$ and a distinct
	real simple root $e$, so that
	\begin{equation}
		\label{eq:triple-root-factorization}
		P_4(\eta)=-\frac{(1-\gamma)^2}{4}(\eta-d)^3(\eta-e).
	\end{equation}
	If $D_0=d$, we obtain the plane-wave solution
	discussed in Sec.~\ref{subsubsec:multiple-roots-relative-equilibria}.
	Compatible initial data $(D_0,D_{0,t})$ with
	$D_0\in[\min\{d,e\},\max\{d,e\}]\setminus\{d\}$
	generate time-localized dark algebraic soliton solutions homoclinic to $(d,0)$.

	The corresponding phase trajectory is
	\[
	\Gamma_{\mathrm{tr}}
	=\bigl\{(\eta,p)\in\mathbb R^2:
	\eta\in[\min\{d,e\},\max\{d,e\}]\setminus\{d\},\;
	p^2=P_4(\eta)\bigr\}.
	\]
	For $(D_0,D_{0,t})\in\Gamma_{\mathrm{tr}}$, we define
	\begin{equation}
		\label{eq:triple-root-coordinate}
		\xi_0=-\frac{2D_{0,t}}{|1-\gamma|(D_0-d)^2},
		\qquad
		\xi(t)=\xi_0+\frac{|1-\gamma|(e-d)}{4}\,t.
	\end{equation}
	
	\begin{theorem}
		\label{thm:triple-root-scalar-dynamics}
		Under the above assumptions, the unique global
		real-analytic solution of
		Eq.~\eqref{eq:D-second-order-direct}
		with initial data $(D_0,D_{0,t})\in\Gamma_{\mathrm{tr}}$ is
		\begin{equation}
			\label{eq:triple-root-algebraic-separatrix}
			D(t)=\frac{e+d\xi(t)^2}{1+\xi(t)^2}.
		\end{equation}
		Its range is $D(\mathbb R)=[\min\{d,e\},\max\{d,e\}]\setminus\{d\}$.
		The orbit is homoclinic to $(d,0)$:
		\begin{equation}
			\label{eq:triple-root-homoclinic-limits}
			\lim_{t\to\pm\infty}(D(t),D_t(t))=(d,0).
		\end{equation}
		Moreover,
		\begin{equation}
			\label{eq:triple-root-algebraic-rate}
			|D(t)-d|
			\sim\frac{16}{(1-\gamma)^2|e-d|\,t^2},
			\qquad t\to\pm\infty.
		\end{equation}
	\end{theorem}	
	\begin{proof}
		Since $1+\xi(t)^2>0$,
		Eq.~\eqref{eq:triple-root-algebraic-separatrix}
		defines a real-analytic function on $\mathbb R$.
		Evaluating Eq.~\eqref{eq:triple-root-algebraic-separatrix}
		at $t=0$ and using Eq.~\eqref{eq:triple-root-coordinate}
		and $D_{0,t}^2=P_4(D_0)$, we obtain $D(0)=D_0$.
		Differentiating
		Eq.~\eqref{eq:triple-root-algebraic-separatrix},
		we derive
		\begin{equation}
			\label{eq:triple-root-scalar-derivative}
			D_t
			=-\frac{|1-\gamma|(e-d)^2\xi}{2(1+\xi^2)^2}
			=-\frac{|1-\gamma|}{2}(D-d)^2\xi.
		\end{equation}
		Evaluating this identity at $t=0$ and using
		Eq.~\eqref{eq:triple-root-coordinate}
		and $D(0)=D_0$, we obtain $D_t(0)=D_{0,t}$.
		By direct substitution, it is verified that $D_t^2=P_4(D)$.
		Differentiating this identity wherever $D_t\neq0$,
		we obtain $D_{tt}=\tfrac12P_{4,D}(D)$.
		By continuity,  this equality across the isolated
		zero of $D_t$ is extended to all of $\mathbb R$.
		Uniqueness for the second-order initial-value problem
		therefore shows that
		Eq.~\eqref{eq:triple-root-algebraic-separatrix}
		gives the unique global solution with the prescribed
		initial data.
		
		Considering that $\xi(\mathbb R)=\mathbb R$, the stated
		range can be derived from Eq.~\eqref{eq:triple-root-algebraic-separatrix}.
		Based on Eqs.~\eqref{eq:triple-root-algebraic-separatrix}
		and~\eqref{eq:triple-root-scalar-derivative}, we obtain
		\[
		(D(t),D_t(t))\to(d,0)\qquad \text{as } t\to\pm\infty.
		\]
		Thus the orbit is homoclinic to $(d,0)$.
		
		Finally, Eq.~\eqref{eq:triple-root-coordinate} gives
		\[
		\frac{\xi(t)}{t}\to\frac{|1-\gamma|(e-d)}4
		\qquad\text{as }t\to\pm\infty.
		\]
		With Eq.~\eqref{eq:triple-root-algebraic-separatrix},
		we therefore obtain
		\[
		t^2|D(t)-d|
		=\frac{|e-d|}{t^{-2}+(\xi(t)/t)^2}
		\to\frac{16}{(1-\gamma)^2|e-d|},
		\]
		which proves Eq.~\eqref{eq:triple-root-algebraic-rate}.
	\end{proof}
	For the reconstruction of the homoclinic solution
	in Theorem~\ref{thm:triple-root-scalar-dynamics},  let $D$ be the solution in
	Eq.~\eqref{eq:triple-root-algebraic-separatrix}
	with $\xi_0$ and $\xi(t)$ defined by
	Eq.~\eqref{eq:triple-root-coordinate}.
	We evaluate
	Eqs.~\eqref{eq:quartic-polynomial}
	and~\eqref{eq:triple-root-factorization} at $D=\pm I$
	to obtain
	\begin{subequations}
		\label{eq:triple-root-endpoint-identities}
		\begin{align}
			64F(-I)^2&=(1-\gamma)^2(I+d)^3(I+e),\\
			64F(I)^2&=(1-\gamma)^2(I-d)^3(I-e). 
		\end{align}
	\end{subequations}
	Thus $F(-I)F(I)\neq0$ because $[\min\{d,e\},\max\{d,e\}]\subset(-I,I)$.
	
	\begin{theorem}
		\label{thm:triple-root-carrier-ivp}
		Suppose that the factorization in Eq.~\eqref{eq:triple-root-factorization} holds,
		with $(D_0,D_{0,t})\in\Gamma_{\mathrm{tr}}$ and \(|D(t)|<I\).
		Then the unique global solution $(q_1,q_2)$ of
		Eq.~\eqref{eq:carrier-ode} with initial data
		\eqref{eq:initial-complex-data} is given by
		\begin{subequations}
			\label{eq:triple-root-carrier-solution}
			\begin{align}
				q_1(t)
				={}&r_{10}\mathrm e^{\mathrm i(\Phi_{10}
					+\Omega_{\mathrm d}t)}
				\frac{
					\sqrt{I+e}
					+\mathrm i\varepsilon_1\sqrt{I+d}\,\xi(t)}
				{1+\mathrm i\varepsilon_0\xi(t)}
				\frac{1+\mathrm i\varepsilon_0\xi_0}
				{\sqrt{I+e}
					+\mathrm i\varepsilon_1\sqrt{I+d}\,\xi_0},
				\\[2mm]
				q_2(t)
				={}&r_{20}\mathrm e^{\mathrm i(\Phi_{20}
					+\Omega_{\mathrm d}t)}
				\frac{
					\sqrt{I-e}
					+\mathrm i\varepsilon_2\sqrt{I-d}\,\xi(t)}
				{1-\mathrm i\varepsilon_0\xi(t)}
				\frac{1-\mathrm i\varepsilon_0\xi_0}
				{\sqrt{I-e}
					+\mathrm i\varepsilon_2\sqrt{I-d}\,\xi_0},
			\end{align}
		\end{subequations}
		where $\Omega_{\mathrm d}$ is defined in
		Eq.~\eqref{eq:multiple-root-common-frequency} and 
			\begin{equation}
			\label{eq:triple-root-signs}
			\varepsilon_0=\operatorname{sgn}(1-\gamma),\qquad
			\varepsilon_1=-\operatorname{sgn}F(-I),\qquad
			\varepsilon_2=\operatorname{sgn}F(I).
		\end{equation}
		The intensity deviations are $O(|t|^{-2})$
		as $t\to\pm\infty$ and 
		\begin{equation}
			\label{eq:triple-root-asymptotic-intensities}
			\lim_{t\to\pm\infty}|q_1(t)|^2=\frac{I+d}{2},
			\qquad
			\lim_{t\to\pm\infty}|q_2(t)|^2=\frac{I-d}{2}.
		\end{equation}
		Consequently,
		\begin{equation}
			\label{eq:reconstructed-laboratory-fields_4}
			Q_j(x,t)=q_j(t)\mathrm e^{\mathrm iax},
			\qquad j=1,2,
		\end{equation}
		gives a global solution for
		Eq.~\eqref{eq:lab-system}.
	\end{theorem}
	\begin{proof}
		Since $\xi$ is real analytic on $\mathbb R$ and
		$I\pm d,I\pm e>0$, all linear factors in
		Eq.~\eqref{eq:triple-root-carrier-solution}
		are nonzero for real $t$.
		Thus Eq.~\eqref{eq:triple-root-carrier-solution}
		defines global real-analytic functions
		$q_1$ and $q_2$ on $\mathbb R$.
		Using Eq.~\eqref{eq:triple-root-algebraic-separatrix}
		and the initial relations
		$r_{10}^2=(I+D_0)/2$ and $r_{20}^2=(I-D_0)/2$,
		we obtain
		\begin{equation}
			\label{eq:triple-root-carrier-intensities}
			|q_1(t)|^2=\frac{I+D(t)}{2},\qquad
			|q_2(t)|^2=\frac{I-D(t)}{2}.
		\end{equation}
		
		To verify the phase derivatives, the identity
		\[
		\operatorname{Im}
		\frac{\mathrm i\varepsilon B\xi_t}
		{A+\mathrm i\varepsilon B\xi}
		=\frac{\varepsilon AB\xi_t}{A^2+B^2\xi^2},
		\qquad A,B>0,\quad\varepsilon\in\{-1,1\},
		\]
		is used, where $\xi_t=|1-\gamma|(e-d)/4$.
		Applying this identity to
		Eq.~\eqref{eq:triple-root-carrier-solution}
		and using Eqs.~\eqref{eq:triple-root-algebraic-separatrix},
		\eqref{eq:triple-root-signs} and
		\eqref{eq:triple-root-endpoint-identities},
		we obtain
		\begin{equation*}
			\label{eq:triple-root-profile-phase-identities}
			\begin{aligned}
				\operatorname{Im}\frac{q_{1,t}}{q_1}
				&=\Omega_{\mathrm d}-(D-d)
				\left[\frac{2F(-I)}{(I+d)(I+D)}
				+\frac{1-\gamma}{4}\right]
				=\varpi_1(D),\\
				\operatorname{Im}\frac{q_{2,t}}{q_2}
				&=\Omega_{\mathrm d}+(D-d)
				\left[\frac{2F(I)}{(I-d)(I-D)}
				+\frac{1-\gamma}{4}\right]
				=\varpi_2(D),
			\end{aligned}
		\end{equation*}
		where $\varpi_j$'s are defined in
		Eq.~\eqref{eq:phase-velocity-functions}.
		Evaluating Eq.~\eqref{eq:triple-root-carrier-solution}
		at $t=0$, we have
		$q_j(0)=r_{j0}\mathrm e^{\mathrm i\Phi_{j0}}$ $(j=1,2)$.
		By Theorem~\ref{thm:triple-root-scalar-dynamics},
		$D$ satisfies both scalar equations with the scalar initial data $(D_0,D_{0,t})$ and takes values in
		$[\min\{d,e\},\max\{d,e\}]\subset(-I,I)$. 
		Thus Theorem~\ref{thm:global-complex-reconstruction} implies that $q_1$ and $q_2$ give the unique global solution of the reduced system.
		With Eq.~\eqref{eq:triple-root-carrier-intensities}
		and the scalar asymptotics in
		Eq.~\eqref{eq:triple-root-algebraic-rate}, 
		Eq.~\eqref{eq:triple-root-asymptotic-intensities}
		with the stated rate is obtained.
	
		Finally, the reduction in
		Sec.~\ref{subsec:carrier-reduction} implies that
		the fields $Q_j$ defined in
		Eq.~\eqref{eq:reconstructed-laboratory-fields_4}
		satisfy Eq.~\eqref{eq:lab-system}.
	\end{proof}
	
\begin{figure}[H]
		\centering
		\begin{minipage}[b]{0.495\linewidth}
			\centering
			\includegraphics[width=\linewidth]{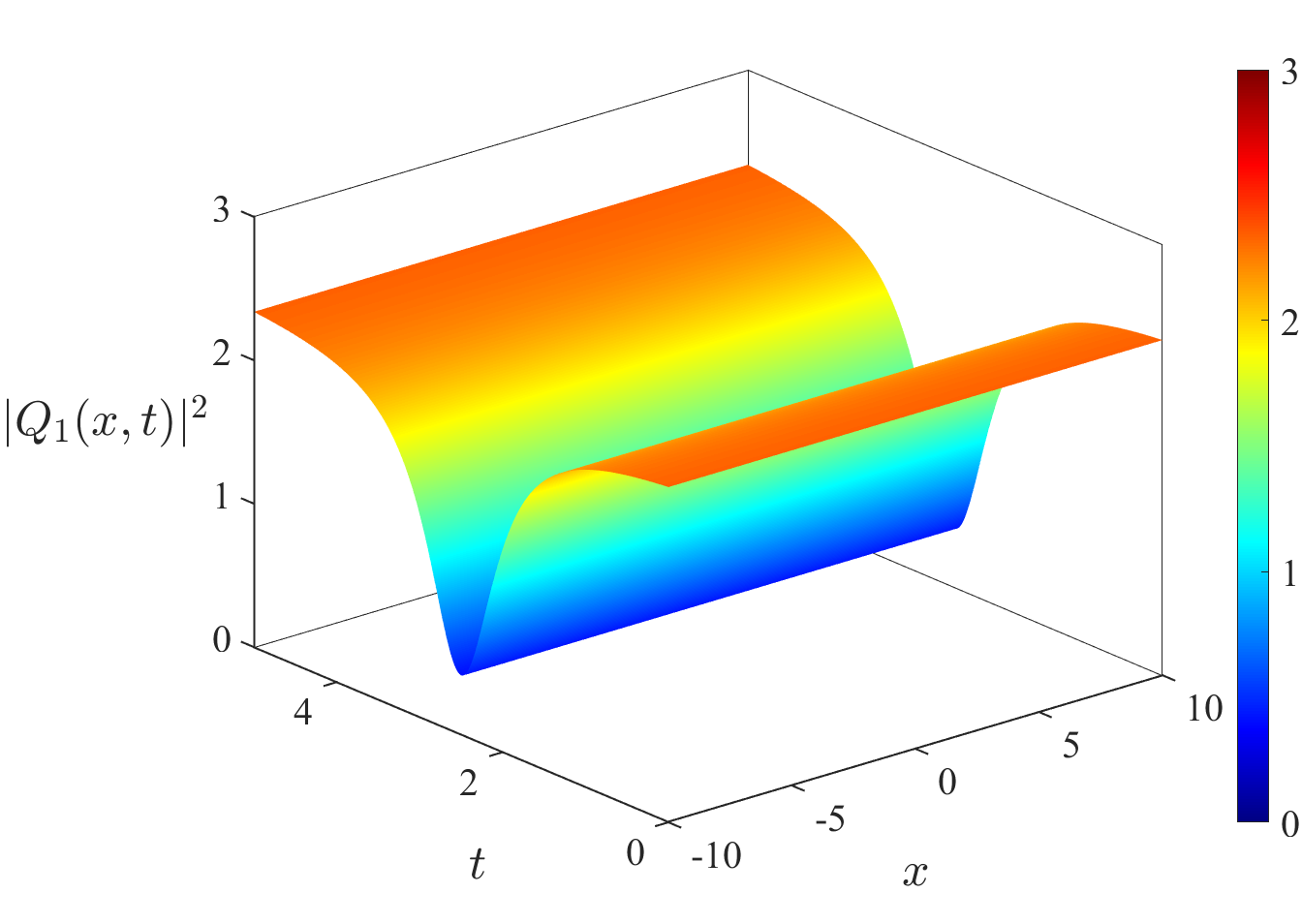}
		\end{minipage}
		\hfill
		\begin{minipage}[b]{0.495\linewidth}
			\centering
			\includegraphics[width=\linewidth]{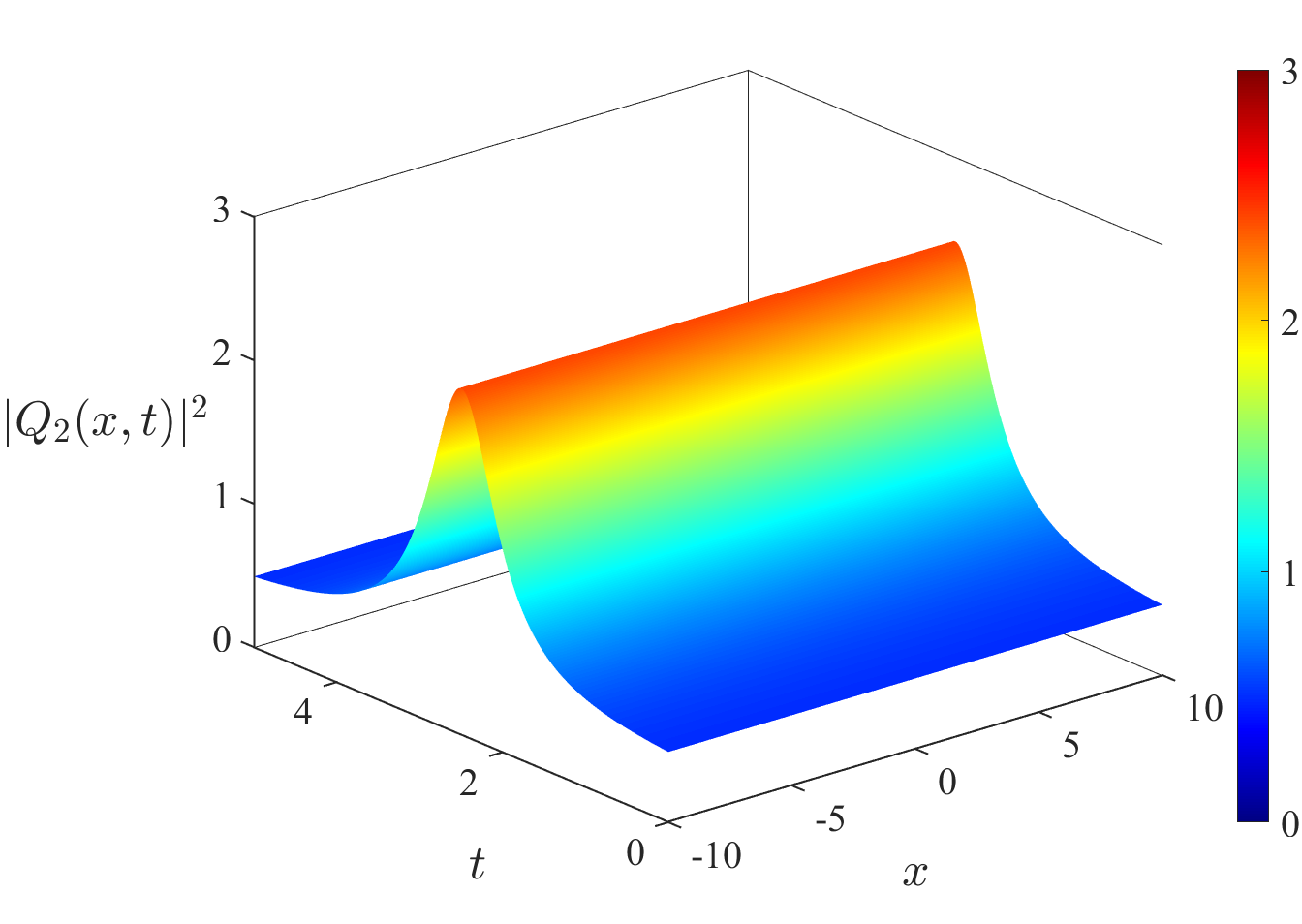}
		\end{minipage}
		\caption{
		The time-localized dark algebraic soliton solution obtained from Eq.~\eqref{eq:triple-root-carrier-solution}. The initial data are
		$Q_1(x,0)=\sqrt{\sqrt{2}+12/13}\,\mathrm e^{\mathrm iax}$ and
		$Q_2(x,0)=\sqrt{\sqrt{2}-12/13}\,
		\mathrm e^{\mathrm i\arctan(5/181)}\mathrm e^{\mathrm iax}$,
			with $a=1$ and $\gamma=3$.
		}
		\label{fig:case5-intensities}
	\end{figure}

\begin{figure}[H]
		\centering
		\includegraphics[width=0.85\linewidth,height=6cm]{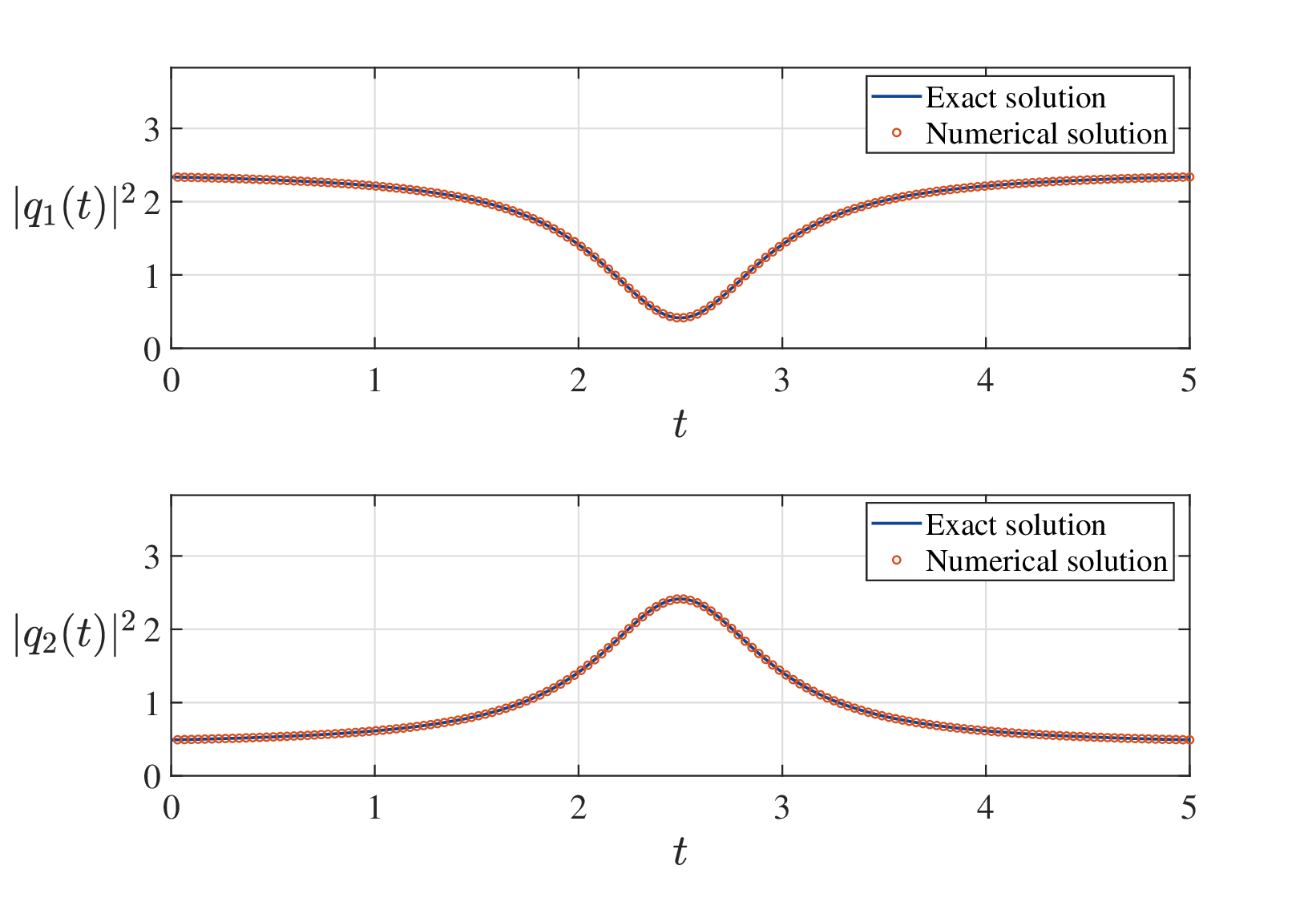}
		\caption{
			Comparison of exact and numerical intensities using the same parameters and initial data as in Fig.~\ref{fig:case5-intensities}.
			Solid curves show the exact intensities obtained from Eq.~\eqref{eq:triple-root-carrier-solution}, and open circles show the numerical intensities obtained by integrating Eq.~\eqref{eq:carrier-ode}.
		}
		\label{fig:case5-comparison}
	\end{figure}

	Fig.~\ref{fig:case5-intensities} shows a time-localized dark algebraic soliton solution of Eq.~\eqref{eq:lab-system}, where
	$P_4$ has a triple root $d=2$ and a simple root $e=-2$, and 
	the initial data satisfy $D_0=24/13$.
	The solitons of two components approach the background values
	$\sqrt{2}+1$ and $\sqrt{2}-1$,
	respectively, with deviations of order $O(|t|^{-2})$
	as $t\to\pm\infty$.
	Fig.~\ref{fig:case5-comparison} compares the analytical
	intensities from Eq.~\eqref{eq:triple-root-carrier-solution}
	with the numerical solution of Eq.~\eqref{eq:carrier-ode}
	for the same initial data, showing close agreement over the time interval shown.

	\section{Dynamics reconstruction when $D=\pm I$}
	\label{sec:boundary-contacts}
	The reconstruction results in
	Secs.~\ref{sec:real-admissibility}
	and~\ref{sec:degenerate-dynamics}
	require both component amplitudes to remain bounded away from zero, and 
	we now allow either component to vanish and reconstruct
	the complex fields through such zeros.
	This extension applies to all regimes considered in those sections:
	the nondegenerate elliptic regime, the quadratic regime
	and multiple-root configurations.

	\subsection{Dynamics near the boundary $D=\pm I$}
	\label{subsec:boundary-scalar-contacts}
	Let $D$ be a global real-analytic solution of
	Eqs.~\eqref{eq:quartic-first-integral}
	and~\eqref{eq:D-second-order-direct}
	with the scalar initial data $(D_0,D_{0,t})$ and
	$D(\mathbb R)\subset[-I,I]$, and
	suppose that $D(t_*)=I$ for certain $t_*$.
	Eqs.~\eqref{eq:quartic-polynomial} and
	\eqref{eq:quartic-first-integral} give $D_t(t_*)^2=-16F(I)^2$,
	and hence $F(I)=0$ and $D_t(t_*)=0$. Evaluating Eq.~\eqref{eq:D-second-order-direct} at $t=t_*$, we obtain $D_{tt}(t_*)=-4 I$.
	Taylor expansion at $t=t_*$ gives
	\begin{equation*}
		\label{eq:boundary-local-expansion}
		D(t)=I-2 I(t-t_*)^2
		+o\bigl((t-t_*)^2\bigr),
		\qquad t\to t_*.
	\end{equation*}
	Thus $D(t)$ lies strictly inside $(-I,I)$
	on both sides of $t_*$ for $t$ sufficiently close
	to $t_*$, so the boundary contact time is isolated. A similar analysis also holds for $D(t_*)=-I$.
	
	\subsection{Reconstruction and global continuation of the complex fields}
	\label{subsec:boundary-local-reconstruction}
	\label{subsec:boundary-global-reconstruction}	
	The fields are reconstructed by integrating the phase derivative
	of a nonvanishing component and recovering the other component algebraically.
	
	If $r_{10}>0$, we define
	\begin{subequations}
		\label{eq:boundary-chart-one}
		\begin{align}
			q_1(t)
			&=
			r_{10}\sqrt{\frac{I+D(t)}{I+D_0}}\,
			\exp\!\left[
			\mathrm i\Phi_{10}
			+\mathrm i\int_0^t
			\varpi_1(D(\tau))\,\mathrm d\tau
			\right],\\
			q_2(t)
			&=
			\frac{F(D(t))-\mathrm iD_t(t)/4}
			{\overline{q_1(t)}},
		\end{align}
	\end{subequations}
	on the maximal open interval containing $0$ where $D>-I$.
	Eqs.~\eqref{eq:boundary-chart-one} remain regular at $D=I$, where $q_2=0$.
	Similarly, if $r_{20}>0$, we define
	\begin{subequations}
		\label{eq:boundary-chart-two}
		\begin{align}
			q_2(t)
			&=
			r_{20}\sqrt{\frac{I-D(t)}{I-D_0}}\,
			\exp\!\left[
			\mathrm i\Phi_{20}
			+\mathrm i\int_0^t
			\varpi_2(D(\tau))\,\mathrm d\tau
			\right],\\
			q_1(t)
			&=
			\frac{F(D(t))+\mathrm iD_t(t)/4}
			{\overline{q_2(t)}},
		\end{align}
	\end{subequations}
	on the maximal open interval containing $0$ where $D<I$.
	Eqs.~\eqref{eq:boundary-chart-two} remain regular at $D=-I$, where $q_1=0$.
	
	\begin{theorem}
		\label{thm:boundary-global-reconstruction}
		Under the above assumptions, the unique global
		real-analytic solution of Eq.~\eqref{eq:carrier-ode}
		with the initial data is given
		locally by Eq.~\eqref{eq:boundary-chart-one}
		when $r_{10}>0$, or by
		Eq.~\eqref{eq:boundary-chart-two}
		when $r_{20}>0$. The representations in Eqs.~\eqref{eq:boundary-chart-one}
		and~\eqref{eq:boundary-chart-two} agree on overlapping intervals.
		By choosing a nonvanishing component and using its value
		at a new reference time as initial data,
		we can use the same reconstruction formulas to extend the solution
		through every amplitude zero.
		
		Consequently, the fields
		\[
		Q_j(x,t)=q_j(t)\mathrm e^{\mathrm iax},
		\qquad j=1,2,
		\]
		give a global solution of Eq.~\eqref{eq:lab-system}.
	\end{theorem}
	\begin{proof}
		We first establish a global solution of the reduced system and
		then identify the local reconstruction formulas
		with its restrictions.
		The initial data determine a unique local
		real-analytic solution $(\widehat q_1,\widehat q_2)$
		of Eq.~\eqref{eq:carrier-ode}.
		Eq.~\eqref{eq:total-intensity} keeps this solution bounded,
		so the continuation theorem extends it uniquely
		to all of $\mathbb R$.
		
		Setting $\widetilde D=|\widehat q_1|^2-|\widehat q_2|^2$, we obtain
		$\widetilde D_t
		=-4\operatorname{Im}(\overline{\widehat q_1}\widehat q_2)$
		and
		$\widetilde D_{tt}
		=\frac12P_{4,D}(\widetilde D)$
		by Eqs.~\eqref{eq:carrier-ode}
		and~\eqref{eq:HtoC-invariant}.
		By Eq.~\eqref{eq:scalar-data-from-complex-data},
		$\widetilde D$ and $D$ have the same initial data. 
		Uniqueness for the second-order initial-value problem
		therefore gives $\widetilde D=D$ on $\mathbb R$.
		Using Eq.~\eqref{eq:total-intensity}, we obtain
		$|\widehat q_1|^2=(I+D)/2$ and
		$|\widehat q_2|^2=(I-D)/2$.
		Moreover, Eq.~\eqref{eq:HtoC-invariant}
		and the formula $\widetilde D_t
		=-4\operatorname{Im}(\overline{\widehat q_1}\widehat q_2)$
		give
		\begin{equation}
			\label{eq:boundary-carrier-product}
			\overline{\widehat q_1}\widehat q_2
			=F(D)-\frac{\mathrm i}{4}D_t.
		\end{equation}
		
		We now prove that the local reconstruction formulas
		coincide with $(\widehat q_1,\widehat q_2)$
		on their respective intervals of validity.
		Suppose that $r_{10}>0$. Then
		on the maximal open interval containing $0$ where
		$D>-I$, Eq.~\eqref{eq:boundary-chart-one} gives
		\[
		|q_1|^2=|\widehat q_1|^2=\frac{I+D}{2}>0.
		\]
		Using Eqs.~\eqref{eq:carrier-ode}
		and~\eqref{eq:boundary-carrier-product}, we derive
		$\operatorname{Im}
		(\widehat q_{1,t}/\widehat q_1)=\varpi_1(D)$.
		The component $q_1$ defined in
		Eq.~\eqref{eq:boundary-chart-one}
		has the same phase derivative.
		Since $q_1$ and $\widehat q_1$ have the same amplitude,
		phase derivative and initial value
		$r_{10}\mathrm e^{\mathrm i\Phi_{10}}$,
		we prove that $q_1=\widehat q_1$
		throughout this interval.
		Using Eqs.~\eqref{eq:boundary-chart-one}
		and~\eqref{eq:boundary-carrier-product}, we then obtain
		\[
		q_2
		=\frac{F(D)-\mathrm iD_t/4}{\overline{q_1}}
		=\frac{F(D)-\mathrm iD_t/4}{\overline{\widehat q_1}}
		=\widehat q_2.
		\]
		Similarly, for $r_{20}>0$, the fields defined by
		Eq.~\eqref{eq:boundary-chart-two} coincide with
		$(\widehat q_1,\widehat q_2)$ on their interval of validity.
		
		We next explain how to continue the reconstruction
		through a zero of the component used for phase integration.
		Suppose that Eq.~\eqref{eq:boundary-chart-one}  is employed
		and  a zero $\widehat q_1(t_*)=0$ is encountered.
		Then $|\widehat q_2(t_*)|^2=I>0$, so
		$\widehat q_2$ remains nonzero near $t_*$.
		We select a nearby time $s$ within the current
		interval of validity and switch  to
		Eq.~\eqref{eq:boundary-chart-two}, replacing the
		 lower integration limit $0$,
		the scalar initial value $D_0$, and the initial factor
		$r_{20}\mathrm e^{\mathrm i\Phi_{20}}$ with
		$s$, $D(s)$ and the already reconstructed value
		$q_2(s)$, respectively.
		The new formula is valid through $t_*$
		and, by the preceding argument, represents
		the same solution $(\widehat q_1,\widehat q_2)$.
		If $\widehat q_2$ vanishes while 
		Eq.~\eqref{eq:boundary-chart-two} is used, a switch to
		Eq.~\eqref{eq:boundary-chart-one} is performed in the same way.
		Repeating this procedure extends the local reconstruction
		to all real times.
		
		Finally, substituting $q_1,q_2$ into
		Eq.~\eqref{eq:carrier-ansatz} yields the solutions
		for Eq.~\eqref{eq:lab-system}.
	\end{proof}
	
	To illustrate an example of reconstruction of Theorem~\ref{thm:boundary-global-reconstruction}, we consider time-localized
	dark algebraic solitons for which the simple root $e$ of $P_4$
	lies at one of the boundary points, $e=I$.	The remaining cases can be treated in the same way, so we omit
	the details.
	Comparing coefficients in
	Eqs.~\eqref{eq:quartic-polynomial}
	and~\eqref{eq:triple-root-factorization}
	gives the parameter relations
	\begin{equation*}
		\label{eq:boundary-triple-root-parameters}
		d=-\frac{I}{2},\qquad
		(1-\gamma)^2I^2=\frac{256}{27},\qquad
		a=\frac{(1-\gamma)I}{16},\qquad
		C=-\frac{5(1-\gamma)I^2}{32}.
	\end{equation*}
	For compatible initial data with
	$D_0\in(-I/2,I]$,
	the solution in
	Theorem~\ref{thm:triple-root-scalar-dynamics} becomes
	\begin{equation*}
		\label{eq:boundary-triple-root-scalar}
		D(t)= I
		\frac{1-\xi(t)^2/2}{1+\xi(t)^2},
	\end{equation*}
	where $\xi(t)=\xi_0+\frac{2}{\sqrt3}t$ and $\xi_0=-\frac{3\sqrt3 I D_{0,t}}{2(I+2 D_0)^2}$,
	and the common frequency
	$\Omega_{\mathrm d}$ in
	Eq.~\eqref{eq:multiple-root-common-frequency} reduces to $\Omega_{\mathrm d}=\frac{1+7\gamma}{8}I$.
	Because $q_1$ never vanishes, 
	Eq.~\eqref{eq:boundary-chart-one} applies on $\mathbb R$.
	The corresponding complex fields are
	\begin{subequations}
		\label{eq:boundary-triple-root-plus-fields}
		\begin{align}
			Q_1(x,t)
			&=
			r_{10}\mathrm e^{\mathrm i(ax+\Phi_{10}+\Omega_{\mathrm d}t)}
			\frac{1+\mathrm i\varepsilon_0\xi_0}
			{1+\mathrm i\varepsilon_0\xi_0/2}
			\frac{1+\mathrm i\varepsilon_0\xi(t)/2}
			{1+\mathrm i\varepsilon_0\xi(t)},\\
			Q_2(x,t)
			&=
			r_{10}\mathrm e^{\mathrm i(ax+\Phi_{10}+\Omega_{\mathrm d}t)}
			\frac{1+\mathrm i\varepsilon_0\xi_0}
			{1+\mathrm i\varepsilon_0\xi_0/2}
			\frac{\mathrm i\sqrt3\,\xi(t)}
			{2[1-\mathrm i\varepsilon_0\xi(t)]}.
		\end{align}
	\end{subequations}
	When $\xi(t)$ reaches $0$ at some time $t_*$, we have
	$Q_2(x,t_*)=0$ with $e=I$ for all $x\in\mathbb R$.

\begin{figure}[H]
		\centering
		\begin{subfigure}[b]{0.495\textwidth}
			\centering
			\includegraphics[width=\textwidth]{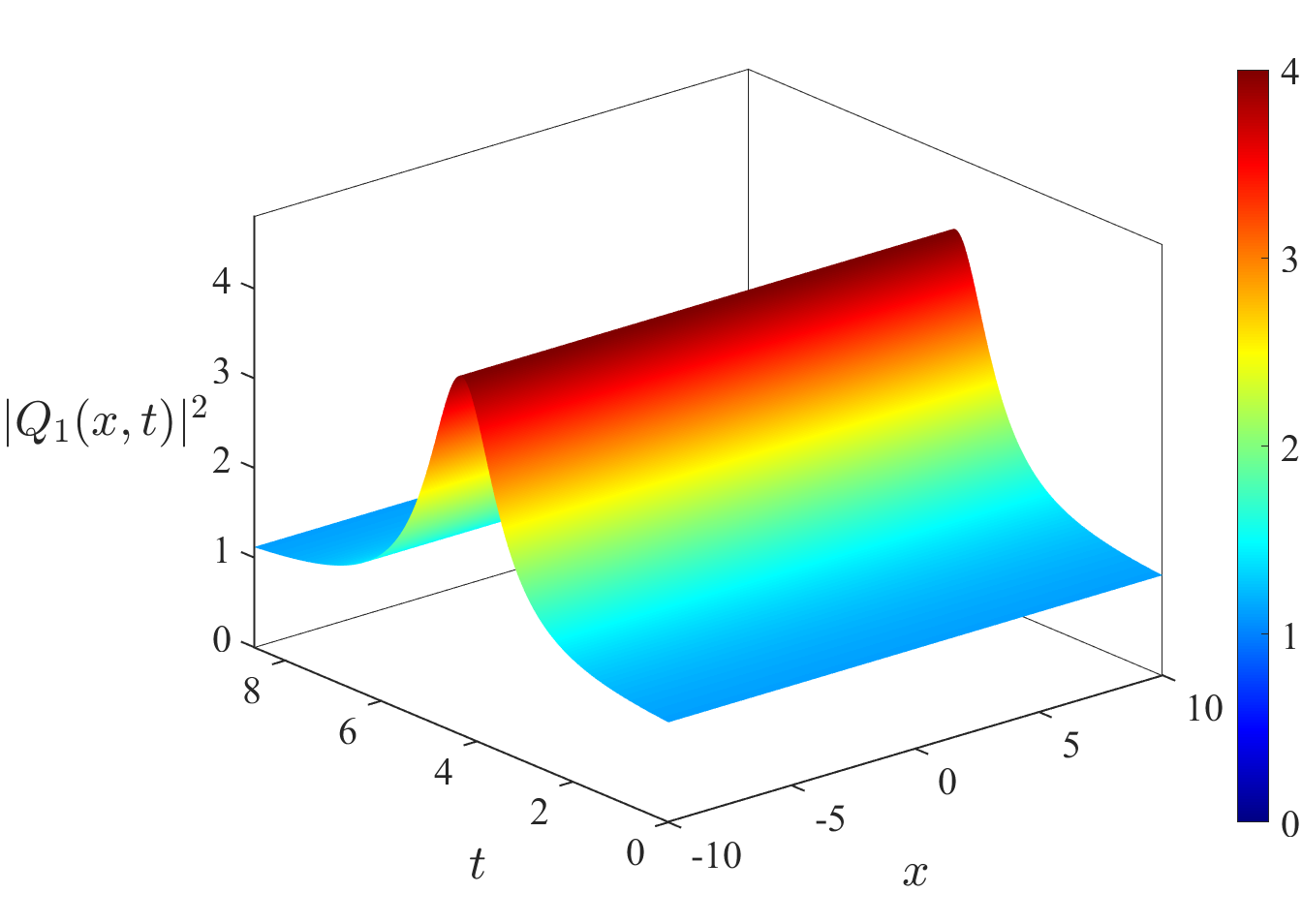}
		\end{subfigure}
		\hfill
		\begin{subfigure}[b]{0.495\textwidth}
			\centering
			\includegraphics[width=\textwidth]{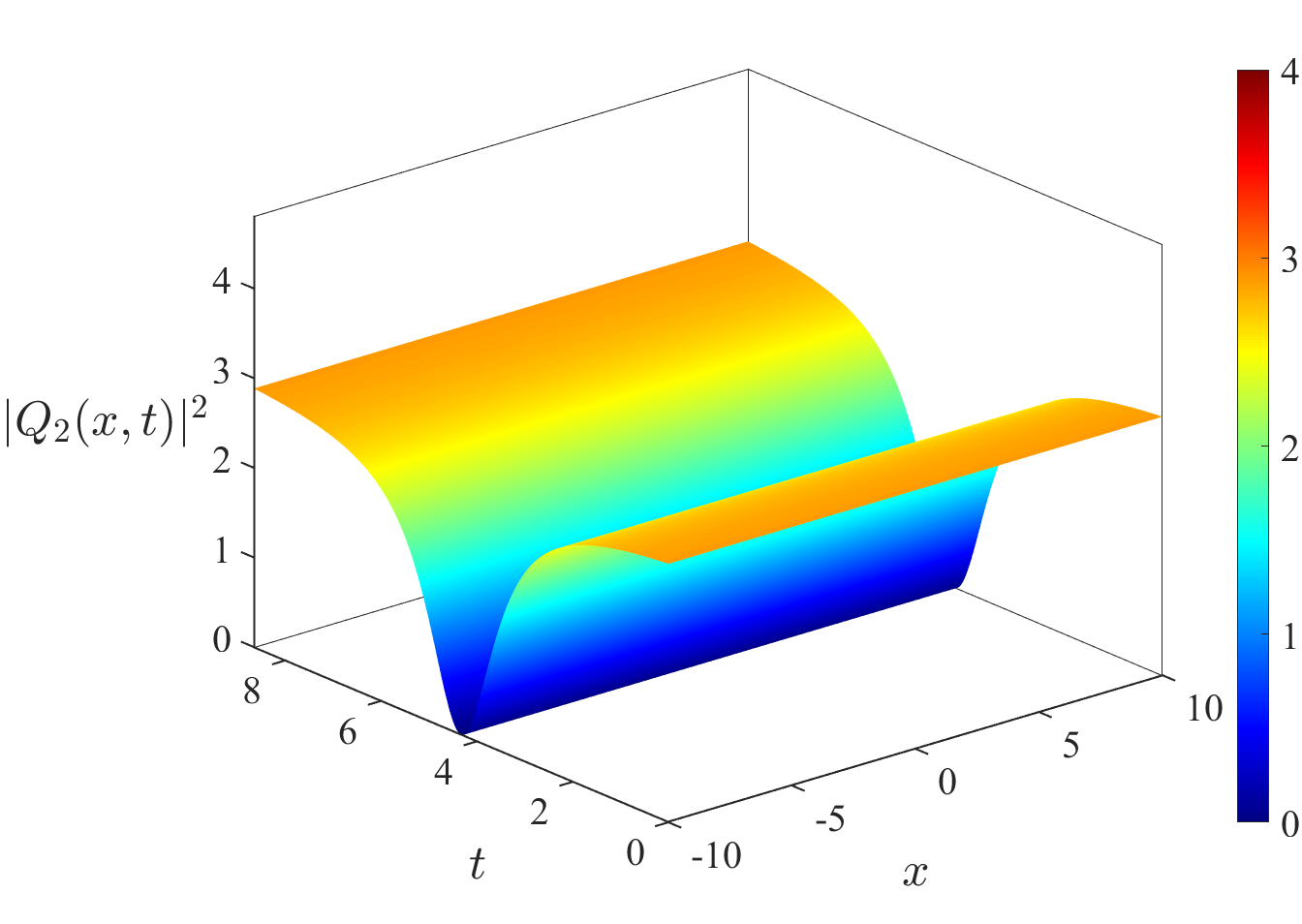}
		\end{subfigure}
		\caption{
		  	A time-localized dark algebraic soliton solution obtained from Eq.~\eqref{eq:boundary-triple-root-plus-fields}. The initial data are
			$q_1(0)=\sqrt{29/26}$ and
			$q_2(0)=\sqrt{75/26}\,
			\mathrm e^{-\mathrm i\arctan(1/70)}$,
			with $a=-1/(3\sqrt3)$ and
			$\gamma=1+4/(3\sqrt3)$.
		}
		\label{fig:boundary-example-surfaces}
	\end{figure}

\begin{figure}[H]
		\centering
		\includegraphics[width=0.85\linewidth,height=6cm]
		{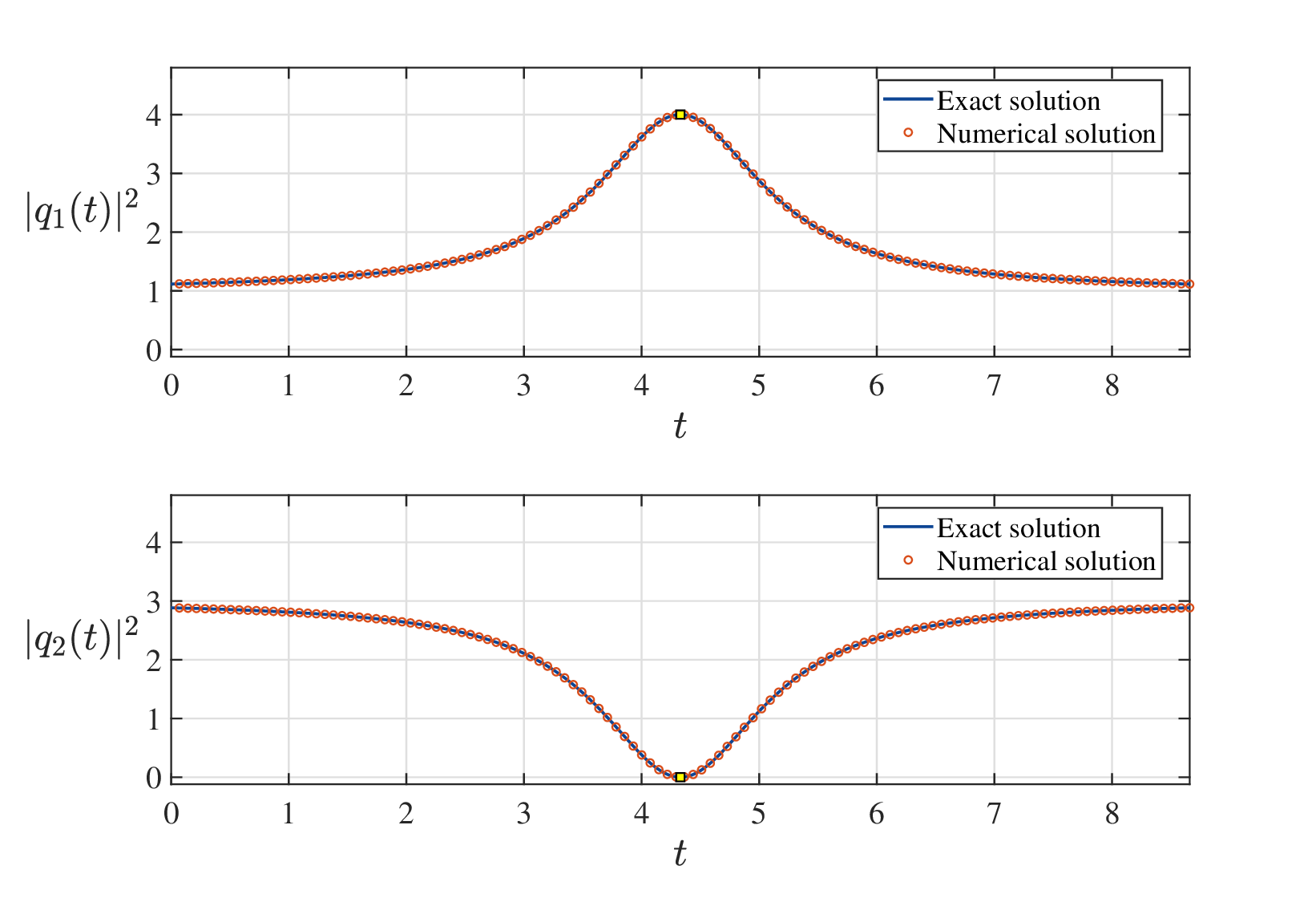}
		\caption{
	  Comparison of exact and numerical intensities using the same parameters and initial data as in Fig.~\ref{fig:boundary-example-surfaces}.
	  Solid curves show the exact intensities obtained from Eq.~\eqref{eq:boundary-triple-root-plus-fields}, and open circles
     show the numerical intensities obtained by integrating Eq.~\eqref{eq:carrier-ode}.
     Yellow squares mark the boundary contact at $t=5\sqrt{3}/2$.
		}
		\label{fig:boundary-example-comparison}
	\end{figure}

	In Fig.~\ref{fig:boundary-example-surfaces}, we present a time-localized
	dark algebraic soliton with the initial value $D_0=-23/13$, and
	$P_4$ has a triple root $d=-2$ and a simple root $e=4=I$.
	At $t=5\sqrt3/2$, the first component reaches the full intensity,
	while the second vanishes.
	The solitons of two components approach the background values $1$ and $3$,
	respectively, with deviations of order $O(|t|^{-2})$
	as $t\to\pm\infty$.
	Fig.~\ref{fig:boundary-example-comparison} compares the
	analytical intensities from
	Eq.~\eqref{eq:boundary-triple-root-plus-fields}
	with the numerical solution of Eq.~\eqref{eq:carrier-ode}
	for the same initial data,
	showing close agreement on both sides of the amplitude zero.

	\section{Zero-wavenumber gain modulational instability}
	\label{sec:zwg-temporal-localization}	
	It was shown in Ref.~\cite{LiuSunMalomedKevrekidis2023} that, for
	$\gamma=0$, the condition for the existence of time-localized
	dark solitons in System~\eqref{eq:lab-system} is consistent with the
	criterion for MI with zero-wavenumber gain. Numerical results suggest that this correspondence extends
	qualitatively to $\gamma\ne0$.
	In this section, we establish a connection between zero-wavenumber-gain MI and time-localized soliton solutions, 
	and further discuss the relationship between zero-wavenumber-gain MI and other solutions.
	
	Consider a plane-wave solution described in
	Section~\ref{subsubsec:multiple-roots-relative-equilibria},
	with constant intensity $D(t)\equiv d\in(-I,I)$,
	where $P_4(d)=P_{4,D}(d)=0$.
	The two nonzero background amplitudes are
	\[
	r_{1,\mathrm d}:=\sqrt{\frac{I+d}{2}},
	\qquad
	r_{2,\mathrm d}:=\sqrt{\frac{I-d}{2}},
	\]
	and its relative phase is $\delta_{\mathrm d}$, so that
	$F(d)=r_{1,\mathrm d}r_{2,\mathrm d}\cos\delta_{\mathrm d}$.
	We define
	\begin{equation}
		\label{eq:homoclinic-zwg-condition}
		\begin{aligned}
			\mathcal K_{\mathrm d}
			&:=2+\frac{r_{1,\mathrm d}^2}{r_{2,\mathrm d}^2}
			+\frac{r_{2,\mathrm d}^2}{r_{1,\mathrm d}^2}
			+4(1-\gamma)r_{1,\mathrm d}r_{2,\mathrm d}
			\cos\delta_{\mathrm d}\\
			&=\frac{4I^2}{I^2-d^2}+4(1-\gamma)F(d).
		\end{aligned}
	\end{equation}
	The zero-wavenumber-gain MI criterion for a plane-wave background given in~\cite{LiuSunMalomedKevrekidis2023} is
	$\mathcal K_{\mathrm d}<0$.
	Since $P_4(d)=P_{4,D}(d)=0$, we have
	\[
	F(d)^2=\frac{I^2-d^2}{4},\qquad
	2a+(1-\gamma)d=-\frac{d}{F(d)}.
	\]
	Differentiating Eq.~\eqref{eq:quartic-polynomial}
	and using these identities, we obtain
	\begin{subequations}
		\label{eq:zwg-quartic-derivatives}
		\begin{align}
			P_{4,DD}(d)
			&=-8-2\bigl[2a+(1-\gamma)d\bigr]^2
			-8(1-\gamma)F(d)=-2\mathcal K_{\mathrm d},
			\label{eq:zwg-quartic-curvature}\\
			P_{4,DDD}(d)
			&=-6(1-\gamma)\bigl[2a+(1-\gamma)d\bigr]=\frac{6(1-\gamma)d}{F(d)}.
			\label{eq:zwg-quartic-third-derivative}
		\end{align}
	\end{subequations}
	
	\begin{theorem}
		\label{thm:exponential-localization-criterion}
		For the plane-wave background specified above, a globally
		defined, exponentially time-localized soliton of the
		form~\eqref{eq:carrier-ansatz} exists if and only if this
		background exhibits zero-wavenumber-gain MI.
	\end{theorem}
	
	\begin{proof}
		Suppose first that $\mathcal K_{\mathrm d}<0$. Then \(\gamma\neq1\).
		Equation~\eqref{eq:zwg-quartic-curvature} gives $P_{4,DD}(d)>0$.
		The exact expansion
		\[
		P_4(d+y)=y^2\left[
		\frac12P_{4,DD}(d)+\frac16P_{4,DDD}(d)y
		-\frac{(1-\gamma)^2}{4}y^2\right]
		\]
		shows that $P_4$ has two simple real roots $e_-<d<e_+$.
		Thus
		\[
		P_4(D)=-\frac{(1-\gamma)^2}{4}(D-d)^2(D-e_-)(D-e_+).
		\]
		Since every real root of $P_4$ belongs to $[-I,I]$, we have
		$-I\leq e_-<d<e_+\leq I$.
		The explicit solutions~\eqref{eq:double-root-homoclinic-solutions}
		and their asymptotics~\eqref{eq:homoclinic-exponential-rate}
		remain valid when $e_-=-I$ or $e_+=I$.
		These solutions satisfy the conditions for exponentially time-localized dark solitons.
		Theorem~\ref{thm:boundary-global-reconstruction}
		allows the soliton solutions to contain amplitude-zero contacts.
		
		Conversely, suppose that such a solitary wave exists.
		Its nonconstant intensity difference satisfies $D_t^2=P_4(D)$
		and approaches $d$ exponentially as $t\to\pm\infty$.
		If $D(t_0)=d$ at some finite time $t_0$, then
		$D_t(t_0)=0$. By uniqueness for Eq.~\eqref{eq:D-second-order-direct}, this would imply
		$D(t)\equiv d$, contradicting the assumption that $D(t)$
		is nonconstant.
		If $d$ had multiplicity greater than two, then
		\[
		\left|\frac{\mathrm d}{\mathrm dt}\log|D(t)-d|\right|
		=\frac{\sqrt{P_4(D(t))}}{|D(t)-d|}\longrightarrow0
		\qquad(t\to+\infty),
		\]
		which is incompatible with exponential decay at a positive rate.
		Thus $d$ is a double root, so $P_{4,DD}(d)\neq0$.
		By Taylor expansion at $d$, we obtain
		\[
		\frac12P_{4,DD}(d)
		=\lim_{t\to+\infty}
		\frac{P_4(D(t))}{(D(t)-d)^2}
		=\lim_{t\to+\infty}
		\frac{D_t(t)^2}{(D(t)-d)^2}\geq0.
		\]
		Hence $P_{4,DD}(d)>0$.
		Equation~\eqref{eq:zwg-quartic-curvature}
		therefore yields $\mathcal K_{\mathrm d}<0$.
	\end{proof}
	
	\begin{theorem}
		\label{thm:algebraic-localization-criterion}
		For the plane-wave background specified above, a globally
		defined, algebraically time-localized soliton of the
		form~\eqref{eq:carrier-ansatz} exists if and only if
		\begin{equation}
			\label{eq:algebraic-localization-condition}
			\mathcal K_{\mathrm d}=0,\qquad d\neq0.
		\end{equation}
		Equivalently, $d$ is a triple root of $P_4$.
	\end{theorem}	
	\begin{proof}
		Using Eqs.~\eqref{eq:zwg-quartic-curvature}
		and~\eqref{eq:zwg-quartic-third-derivative}, we find that
		Eq.~\eqref{eq:algebraic-localization-condition} is equivalent
		to $P_{4,DD}(d)=0$ and $P_{4,DDD}(d)\neq0$.
		Since $P_4(d)=P_{4,D}(d)=0$, this is precisely the condition
		that $d$ be a triple root of $P_4$.
		
		Suppose first that
		Eq.~\eqref{eq:algebraic-localization-condition} holds.
		The exact expansion at $d$ then yields
		\[
		P_4(d+y)=\frac16P_{4,DDD}(d)y^3
		-\frac{(1-\gamma)^2}{4}y^4,
		\]
		and hence
		\[
		P_4(D)
		=-\frac{(1-\gamma)^2}{4}(D-d)^3(D-e),
		\]
		where
		\begin{equation*}
			\label{eq:algebraic-localization-turning-root}
			e=d+\frac{2P_{4,DDD}(d)}{3(1-\gamma)^2}
			=d+\frac{4d}{(1-\gamma)F(d)}\in[-I,I].
		\end{equation*}
		The explicit solution
		\eqref{eq:triple-root-algebraic-separatrix}
		and its asymptotics~\eqref{eq:triple-root-algebraic-rate}
		remain valid when $e=\pm I$.
		Theorem~\ref{thm:boundary-global-reconstruction}
		allows the algebraic soliton solutions to contain amplitude-zero contacts.
		
		Conversely, suppose that such an algebraically
		time-localized solitary wave exists.
		Its nonconstant intensity difference satisfies
		$D_t^2=P_4(D)$ and approaches $d$ algebraically.
		Nonconstant orbits approaching a double root converge
		exponentially, whereas a quadruple root permits only
		plane-wave solutions.
		Consequently, $d$ is a triple root, and the equivalence
		established above gives
		Eq.~\eqref{eq:algebraic-localization-condition}.
	\end{proof}

    The zero-wavenumber-gain MI criterion concerns the linear
    stability of a plane wave~\cite{LiuSunMalomedKevrekidis2023}. 
    Suppose that $P_4(d)=P_{4,D}(d)=0$.  When $\mathcal K_{\mathrm d}<0$,
    whether the solution is an exponentially time-localized
    dark soliton depends on the initial data.
    For fixed $I$ and $C$, if $D_0=d$, the solution remains
    a plane wave, whereas all compatible initial data with
    $D_0\in[e_-,d)\cup(d,e_+]$ generate exponentially
    time-localized dark solitons, as shown in
    Theorem~\ref{thm:double-root-homoclinic-dynamics}.
    A similar conclusion holds when $\mathcal K_{\mathrm d}=0$
    and $d\neq0$. In this case, $D_0=d$ again gives a
    plane-wave solution, whereas all compatible initial data
    with $D_0\in[\min\{d,e\},\max\{d,e\}]\setminus\{d\}$
    generate algebraically time-localized dark solitons,
    as shown in Theorem~\ref{thm:triple-root-scalar-dynamics}.
    When $\mathcal K_{\mathrm d}=d=0$, the polynomial
    $P_4$ has a quadruple root, and only plane-wave solutions
    are possible.

\begin{figure}[H]
		\centering
		\begin{subfigure}[b]{0.495\textwidth}
			\centering
			\includegraphics[width=\textwidth]{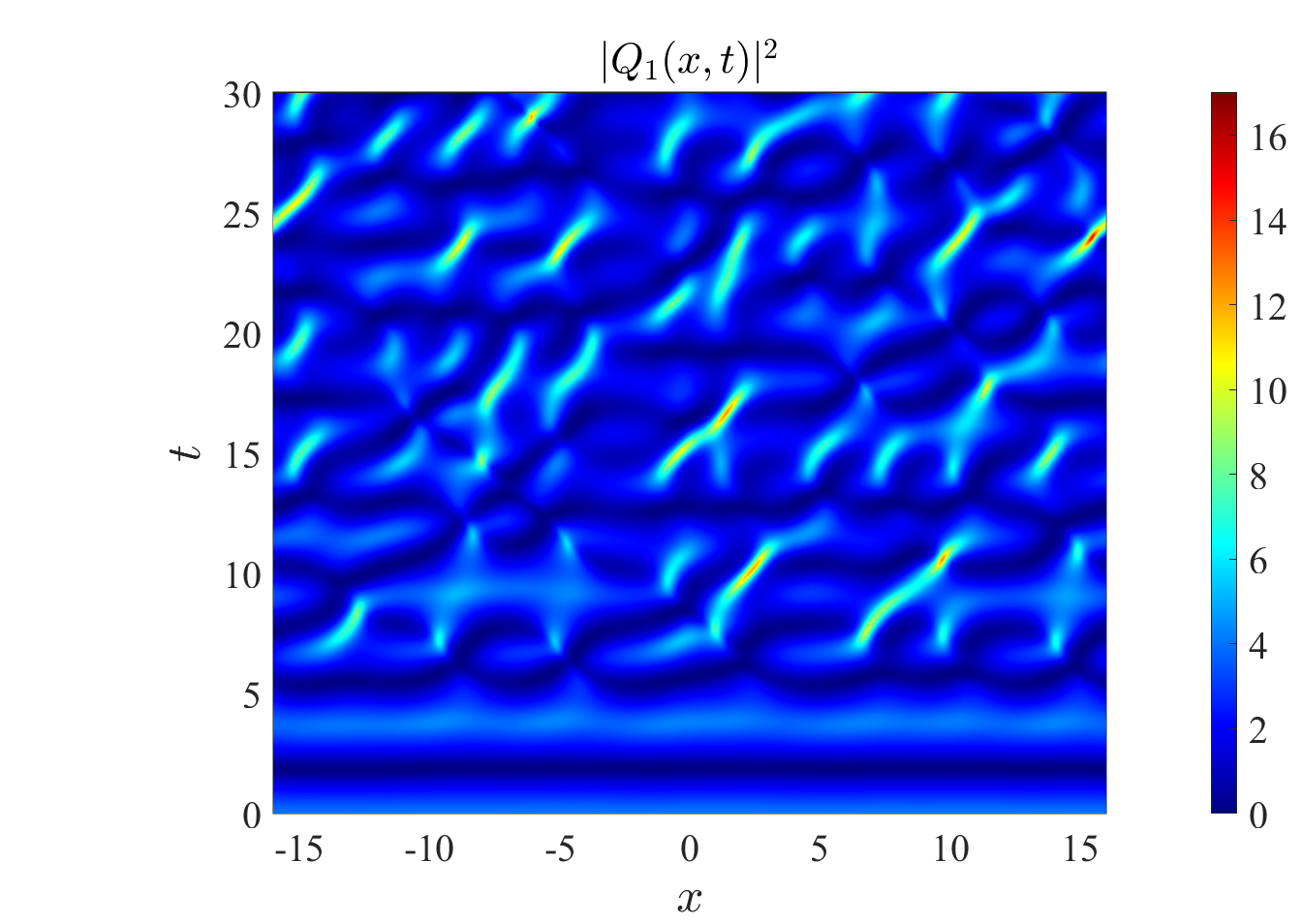}
		\end{subfigure}
		\hfill
		\begin{subfigure}[b]{0.495\textwidth}
			\centering
			\includegraphics[width=\textwidth]{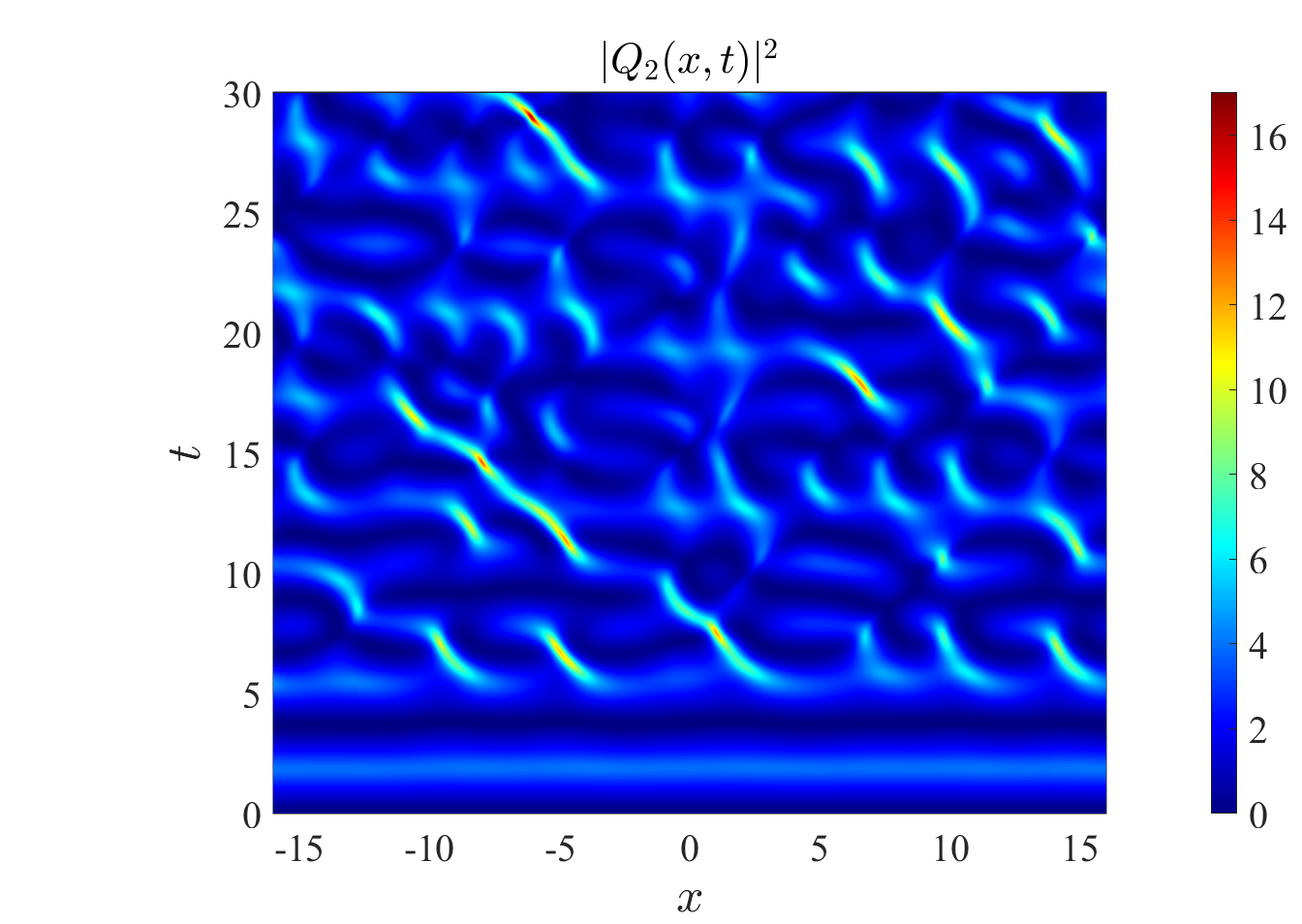}
		\end{subfigure}
		\caption{
			Numerical simulation of a chaotic pattern excited by perturbing a non-plane-wave solution.
			The initial data are
			$Q_1(x,0)=\mathrm e^{\mathrm iax}
			[2+0.01n_1(x)]$ and
			$Q_2(x,0)=\mathrm e^{\mathrm iax}
			[0+0.01n_2(x)]$,
			with $a=-1/(3\sqrt3)$ and $\gamma=0$.
			Here $n_1(x)$ and $n_2(x)$ are Gaussian random perturbations with correlation length $2$.
		}
		\label{fig:perturbed-zero-component-evolution}
	\end{figure}

   Owing to the coherent coupling between the two components
   of System~\eqref{eq:lab-system}, energy can be transferred
   from one component to the other, giving rise to periodic
   oscillations of the component intensities.
   Such oscillations do not require zero-wavenumber-gain MI.
   For example, we further consider the case in which one component
   initially vanishes. 
   For the parameters chosen in
   Fig.~\ref{fig:perturbed-zero-component-evolution},
   the two component intensities oscillate periodically
   in time and remain independent of $x$ in the absence
   of perturbations. When small spatially dependent random
   perturbations are added to the initial data, complex
   spatiotemporal patterns gradually emerge, as shown in
   Fig.~\ref{fig:perturbed-zero-component-evolution}.
   In previous numerical studies~\cite{LiuSunMalomedKevrekidis2023,liu2023rw},
   random perturbations were added to a plane-wave background.
   Here, the unperturbed solution has time-periodic
   intensities, with one component vanishing initially.

	
	\section{Conclusions}
	\label{sec:conclusions}
	
	We have studied a complete classification for the initial-value problem of the generalized massive
	Thirring model~\eqref{eq:lab-system} with self-phase modulation for fields sharing a common spatial phase factor, which describes the interaction of counterpropagating waves near the Bragg resonance of a periodic Kerr medium. 
	Using the conserved total intensity and Hamiltonian, we have reduced the system to a scalar second-order initial-value problem for the intensity difference $D(t)$.
	Based on the classification of the roots of polynomial energy curves,
	for  $|D(t)|<I$, i.e., when both component amplitudes of System~\eqref{eq:lab-system} remain bounded away from zero,
	we have obtained elliptic-function, sinusoidal-function, plane-wave, anharmonic-periodic,  time-localized exponential dark soliton, 
	and time-localized dark algebraic soliton solutions.

	Then,  the reconstruction of all solutions has been extended to solutions whose
	components may vanish by integrating the phase of a nonvanishing component and recovering the other component
	algebraically.  Numerical integration of the reduced system has shown close
	agreement with the analytical  intensities in the
	examples considered.  Our numerical simulations have demonstrated remarkably close agreement between the analytical and numerical solutions.
	Finally, we have discussed the connection between zero-wavenumber-gain MI and the time-localized dark soliton solutions.   
	Our results may help guide the choice of initial amplitudes and relative phase for the excitation and modulation of nonlinear waves in optical experiments.
	
	In the future, we will  investigate the stability of these solutions under spatially dependent perturbations. Understanding
	how self-phase modulation affects their stability would clarify their role in dynamics beyond the class of fields with a common
	spatial phase factor.

	\vspace{5mm}\noindent\textbf{Acknowledgments}\\
	This work has been supported by the Fundamental Research Funds for the Central Universities (Grant Nos. 2024CDJXY018 and 2025CDJ-IAIS YB-003) and the Natural Science Foundation of Chongqing, China (Grant No. CSTB2026NSCQ-GPX1314)\\

\end{document}